\documentclass[aps,prx,twocolumn,superscriptaddress,floatfix,nofootinbib]{revtex4-2}
\usepackage{graphicx}

\usepackage{xcolor,xifthen,xparse}
\usepackage{hyperref}
\usepackage{amsmath, mathtools, physics, amsfonts, amssymb, dsfont, amsthm}
\usepackage{tikz}
\usepackage{orcidlink}
\usetikzlibrary{calc,decorations.pathreplacing,arrows.meta}

\providecommand{\flatgatesize}{0.15}
\providecommand{\flatgateadvance}{0.3}
\def\tqStateWidth{1pt}
\def\tqStateRadius{0.085}
\def\tqStateOffset{0.1}
\def\tqBallRadius{3pt}
\newcommand{\tqFigText}{\footnotesize}

\definecolor{mgcolorfg}{HTML}{120ACF}
\definecolor{mgcolorbg}{HTML}{322AFF}
\colorlet{mgcolorlightbg}{mgcolorfg!35}
\colorlet{lightmgcolorfg}{mgcolorfg!30}
\colorlet{lightmgcolorbg}{mgcolorbg!30}
\definecolor{othergatecolorfg}{HTML}{EA4044}
\definecolor{othergatecolorbg}{HTML}{FF7036}
\definecolor{mainfigurealgcolor}{HTML}{743834}
\definecolor{mainfigureresultcolor}{HTML}{388697}
\definecolor{mainfigurealgcolorbg}{HTML}{F5EAD3}
\definecolor{mainfigurealgcolorfg}{HTML}{E2D0AA}
\definecolor{mainfigureresultcolorbg}{HTML}{D9E5F0}
\definecolor{mainfigureresultcolorfg}{HTML}{B7CADF}
\definecolor{mainfigureimportedcolorbg}{HTML}{F5F5F5}
\definecolor{mainfigureimportedcolorfg}{HTML}{E0E0E0}
\definecolor{mainfiguretoolcolorbg}{HTML}{EBEBEB}
\definecolor{mainfiguretoolcolorfg}{HTML}{9E9E9E}
\definecolor{mainfiguretilesandbg}{HTML}{FBF4E6}
\definecolor{mainfiguretilesandfg}{HTML}{EBDDBF}
\definecolor{mainfiguretileslatebg}{HTML}{E8F0F7}
\definecolor{mainfiguretileslatefg}{HTML}{C7D7E8}

\definecolor{circuitcolorbg}{RGB}{255,255,255}
\definecolor{circuitcolorfg}{RGB}{0,0,0}
\def\circuitlinewidth{1pt}
\def\circuitRoundedCorners{2pt}
\def\circuitlinespacing{0.5}
\def\circuitMultiGateStandardWidth{\circuitlinespacing*2.2}
\def\circuitMultiGateHeight{\circuitlinespacing*0.4}
\NewDocumentCommand\circuitMultiGate{O{\circuitMultiGateStandardWidth} O{circuitcolorbg} O{circuitcolorfg} O{myCenterCoord} m m m m}{
	\ifthenelse{\isempty{#1}}{\def\mywidth{\circuitMultiGateStandardWidth}}{\def\mywidth{#1}}
	\ifthenelse{\isempty{#2}}{\def\mycolorbg{circuitcolorbg}}{\def\mycolorbg{#2}}
	\ifthenelse{\isempty{#3}}{\def\mycolorfg{circuitcolorfg}}{\def\mycolorfg{#3}}
	\ifthenelse{\isempty{#4}}{\def\mynodename{myCenterCoord}}{\def\mynodename{#4}}
	\ifthenelse{\isempty{#5}}{\coordinate (myXCoord) at (circuitTheX);}{\coordinate (myXCoord) at (#5, 0);}
	
	\ifthenelse{#6 > #7}{\def \yUpper{#6*\circuitlinespacing} \def\yLower{#7*\circuitlinespacing}}{\def \yUpper{#7*\circuitlinespacing} \def\yLower{#6*\circuitlinespacing}}
	\coordinate (myLowerCoord) at ($(myXCoord) + (0,\yLower)$);
	\coordinate (myUpperCoord) at ($(myXCoord) + (0,\yUpper)$);
	
	\coordinate (\mynodename) at ($0.5*(myLowerCoord) + 0.5*(myUpperCoord)$);
	
	\draw[line width=\circuitlinewidth, fill=\mycolorbg, draw=\mycolorfg, rounded corners=\circuitRoundedCorners]
		($(myLowerCoord) - 0.5*(\mywidth, \circuitMultiGateHeight)$) 
		rectangle ($(myUpperCoord) + 0.5*(\mywidth, \circuitMultiGateHeight)$) node[midway, \mycolorfg] {#8};
	
}
\NewDocumentCommand\circuitQubitLine{O{} O{} O{circuitcolorfg} m m m}{
	\ifthenelse{\isempty{#1}}{\def\myincommand{}}{\def\myincommand{node[left] {#1}}}
	\ifthenelse{\isempty{#2}}{\def\myoutcommand{}}{\def\myoutcommand{node[right] {#2}}}
	\ifthenelse{\isempty{#3}}{\def\mycolorfg{circuitcolorfg}}{\def\mycolorfg{#3}}
	
	\draw[line width=\circuitlinewidth, \mycolorfg] (#4, #6*\circuitlinespacing) \myincommand -- (#5,#6*\circuitlinespacing) \myoutcommand;
}
\def\flatgatesize{0.15}
\def\flatgateadvance{0.3}
\def\circuitRoundedCorners{1.5pt}

\tikzset{
    tqarrow/.style={-{Stealth[length=6pt, width=5pt]}, line width=1.2pt, black!80},
    tqbrace/.style={line width=0.6pt, decorate, decoration={brace, amplitude=3pt, raise=1pt}},
}

\newcommand{\tqGate}[4]{%
    \pgfmathtruncatemacro\tqqa{-(#2)}%
    \pgfmathtruncatemacro\tqqb{-(#2)-1}%
    \circuitMultiGate[\flatgatesize][#3][#4]{#1}{\tqqa}{\tqqb}{}%
}
\newcommand{\tqMGate}[2]{\tqGate{#1}{#2}{mgcolorbg}{mgcolorfg}}
\newcommand{\tqRGate}[2]{\tqGate{#1}{#2}{othergatecolorbg}{othergatecolorfg}}

\colorlet{tqcondstatefg}{teal!80!black}
\colorlet{tqcondstatebg}{teal!60}
\newcommand{\tqInputState}[4][mgcolor]{%
    \draw[line width=\tqStateWidth, #1fg]
        ({#2-\tqStateOffset}, {-\circuitlinespacing*(#3)}) -- ({#2-\tqStateOffset}, {-\circuitlinespacing*(#4)});
    \foreach \tqp in {#3,...,#4}{%
        \draw[line width=\tqStateWidth, draw=#1fg, fill=#1bg]
            ({#2-\tqStateOffset}, {-\circuitlinespacing*\tqp}) circle[radius=\tqStateRadius];
    }%
}
\newcommand{\tqInputStateGap}[4][mgcolor]{%
    \draw[line width=\tqStateWidth, #1fg, dotted]
        ({#2-\tqStateOffset}, {-\circuitlinespacing*(#3)}) -- ({#2-\tqStateOffset}, {-\circuitlinespacing*(#4)});
}

\newcommand{\tqLines}[4]{%
    \pgfmathtruncatemacro\tqlast{#1-1}%
    \foreach \tqp in {0,...,\tqlast}{%
        \circuitQubitLine{#2-\tqStateOffset}{#3}{-\tqp}%
        \ifnum#4=2 \fill[circuitcolorfg] ({#2-\tqStateOffset}, -\circuitlinespacing*\tqp) circle[radius=\tqBallRadius];\fi
    }%
    \ifnum#4=1 \tqInputState{#2}{0}{\tqlast}\fi
}

\def\tqBrickworkGapAfter{0}
\def\tqBrickworkGap{0}
\def\tqBrickworkFirstR{1}
\newcommand{\tqBrickwork}[4]{%
    \pgfmathtruncatemacro\tqnb{#1-1}%
    \foreach \tqt in {1,...,#2}{%
        \foreach \tql in {1,...,\tqnb}{%
            \pgfmathtruncatemacro\tqpar{mod(\tqt+\tql,2)}%
            \ifnum\tqpar=0
                \pgfmathsetmacro\tqx{#3+(\tqt-1)*\flatgateadvance+(\tqt>\tqBrickworkGapAfter)*\tqBrickworkGap}%
                \pgfmathtruncatemacro\tqq{\tql-1}%
                \pgfmathtruncatemacro\tqbc{\tql-\tqt-#1+1+#2}%
                \pgfmathtruncatemacro\tqres{(\tql==1)*(1-(\tqt==1)*(1-\tqBrickworkFirstR))}%
                \ifnum#4=4
                    \ifnum\tqbc<0
                        \ifnum\tqres=1 \tqGate{\tqx}{\tqq}{lightothergatecolorbg}{lightothergatecolorfg}%
                        \else \tqGate{\tqx}{\tqq}{lightmgcolorbg}{lightmgcolorfg}\fi
                    \else
                        \ifnum\tqres=1 \tqRGate{\tqx}{\tqq}\else \tqMGate{\tqx}{\tqq}\fi
                    \fi
                \else\ifnum\tql>\tqt
                    \ifcase#4
                        \tqMGate{\tqx}{\tqq}%
                    \or \tqMGate{\tqx}{\tqq}%
                    \or \tqGate{\tqx}{\tqq}{lightmgcolorbg}{lightmgcolorfg}%
                    \fi
                \else
                    \ifnum#4>0
                        \ifnum\tqres=1 \tqRGate{\tqx}{\tqq}\else \tqMGate{\tqx}{\tqq}\fi
                    \else
                        \tqMGate{\tqx}{\tqq}%
                    \fi
                \fi\fi
            \fi
        }%
    }%
}

\newcommand{\tqRSF}[2]{%
    \pgfmathtruncatemacro\tqnd{(#1-2)/2}%
    \foreach \tqk in {0,...,\tqnd}{%
        \pgfmathtruncatemacro\tqlen{#1-2-2*\tqk}%
        \foreach \tqj in {0,...,\tqlen}{%
            \pgfmathtruncatemacro\tqq{2*\tqk+\tqj}%
            \tqMGate{#2+\tqj*\flatgateadvance}{\tqq}%
        }%
    }%
}

\colorlet{tqspreadbg}{othergatecolorfg!15}

\newcommand{\tqCausalRegion}[4]{%
    \fill[#4, rounded corners=1.5pt]
        ({#2-0.5*\flatgateadvance}, 0.2) -- (#3, 0.2) -- (#3, {-\circuitlinespacing*#1-0.2})
        \foreach \tqt in {#1,...,2}{
            -- ({#2+(\tqt-1.5)*\flatgateadvance}, {-\circuitlinespacing*\tqt-0.2})
            -- ({#2+(\tqt-1.5)*\flatgateadvance}, {-\circuitlinespacing*(\tqt-1)-0.2})
        }
        -- ({#2-0.5*\flatgateadvance}, {-\circuitlinespacing-0.2}) -- cycle;
}

\newcommand\tqBox[5]{
    \draw[draw=#3, line width=1.5pt, fill=#4, rounded corners=8pt,
            path picture =
                {\node[anchor=north west, align=left, xshift=0pt, yshift=-1pt] at (path picture bounding box.north west)
                    {#5};} ]
        #1 rectangle #2;
}

\colorlet{tqiconframe}{black!70}
\colorlet{lightothergatecolorfg}{othergatecolorfg!35}
\colorlet{lightothergatecolorbg}{othergatecolorbg!35}

\newcommand{\tqAtom}[3][0.8pt]{%
    \pgfmathsetmacro\tqatomr{#3}%
    \foreach \tqang in {0,60,120}{%
        \draw[line width=#1, mgcolorfg, rotate around={\tqang:#2}] #2 ellipse[x radius=\tqatomr, y radius=0.36*\tqatomr];
    }%
    \fill[othergatecolorfg] #2 circle[radius=0.16*\tqatomr];
}

\newcommand{\tqQuantumComputer}[3][1]{%
    \pgfmathsetmacro\tqw{#2/2}%
    \pgfmathsetmacro\tqh{#3}%
    \pgfmathsetmacro\tqyc{(0.3+\tqh-0.09)/2}%
    \pgfmathsetmacro\tqhh{(\tqh-0.39)/2}%
    \fill[tqiconframe, rounded corners=0.5pt] ({-0.72*\tqw}, 0) rectangle ({-0.48*\tqw}, 0.1);
    \fill[tqiconframe, rounded corners=0.5pt] ({0.48*\tqw}, 0) rectangle ({0.72*\tqw}, 0.1);
    \fill[tqiconframe, rounded corners=2pt] (-\tqw, 0.06) rectangle (\tqw, \tqh);
    \fill[top color=white, bottom color=mainfigureresultcolor!30, rounded corners=1pt]
        ({-\tqw+0.09}, 0.3) rectangle ({\tqw-0.09}, {\tqh-0.09});
    \foreach \tqy in {0.13, 0.19, 0.25}{%
        \draw[line width=0.7pt, black!35] ({-\tqw+0.12}, \tqy) -- ({-0.15*\tqw}, \tqy);
    }%
    \foreach \tqi/\tqc in {0/othergatecolorfg, 1/mgcolorfg, 2/green!60!black}{%
        \fill[\tqc!80!white] ({\tqw-0.15-0.13*\tqi}, 0.19) circle[radius=0.035];
    }%
    \ifnum#1=1
        \tqAtom{(0, \tqyc)}{0.75*\tqhh}
    \else
        \pgfmathsetmacro\tqr{0.45*\tqhh}%
        \foreach \tqax/\tqay in {-2.5/-1, 0/-1, 2.5/-1, -1.25/1, 1.25/1}{%
            \tqAtom[0.6pt]{({\tqax*\tqr}, {\tqyc+\tqay*\tqr})}{\tqr}
        }%
    \fi
}

\newcommand{\tqLaptopFrame}[1]{%
    \pgfmathsetmacro\tqw{#1/2}%
    \draw[line width=1pt, tqiconframe, fill=tqiconframe, rounded corners=2pt]
        ({-0.82*\tqw}, 0.28) rectangle ({0.82*\tqw}, {0.28+1.05*\tqw});
    \fill[top color=white, bottom color=mgcolorfg!12]
        ({-0.72*\tqw}, 0.37) rectangle ({0.72*\tqw}, {0.19+1.05*\tqw});
    \coordinate (tqscreen) at (0, {0.28+0.525*\tqw});
    \coordinate (tqscreeneast) at ({0.82*\tqw}, {0.28+0.525*\tqw});
    \draw[line width=1pt, tqiconframe, fill=black!12, rounded corners=1pt, line join=round]
        (-\tqw, 0) -- (\tqw, 0) -- ({0.82*\tqw}, 0.28) -- ({-0.82*\tqw}, 0.28) -- cycle;
    \foreach \tqy/\tqf in {0.07/0.78, 0.14/0.72, 0.21/0.66}{%
        \draw[line width=0.9pt, black!45, dash pattern=on 2pt off 1.2pt]
            ({-\tqf*\tqw}, \tqy) -- ({\tqf*\tqw}, \tqy);
    }%
}

\newcommand{\tqMeasure}[3][1]{%
    \draw[line width=#1*0.8pt, fill=white, rounded corners=#1*1pt] ({#2-0.17}, {#3-0.15}) rectangle ({#2+0.17}, {#3+0.15});
    \draw[line width=#1*0.6pt] ({#2-0.11}, {#3-0.07}) arc[start angle=180, end angle=0, radius=0.11];
    \draw[line width=#1*0.6pt, -{Latex[length=#1*2.5pt, width=#1*2pt]}] (#2, {#3-0.07}) -- ++(55:0.2);
}

\colorlet{tqgaussblockbg}{mgcolorbg!22}
\colorlet{tqgaussblockfaintbg}{mgcolorbg!8}
\colorlet{tqgaussblockfaintfg}{mgcolorfg!40}
\colorlet{tqresblockbg}{othergatecolorbg!28}
\colorlet{tqresmarginbg}{othergatecolorbg!12}
\colorlet{tqresregionfg}{othergatecolorfg!75}
\newcommand{\tqBlock}[7]{%
    \draw[line width=\circuitlinewidth, fill=#5, draw=#6, rounded corners=\circuitRoundedCorners]
        ({\circuitlinespacing*(#2)-0.2}, {#1-0.5*(#4)}) rectangle ({\circuitlinespacing*(#3)+0.2}, {#1+0.5*(#4)});
    \node[inner sep=0pt] at ({0.5*\circuitlinespacing*(#2+#3)}, #1) {\tqFigText #7};
}

\colorlet{tqresblockfaintbg}{othergatecolorbg!10}

\newcommand{\tqImpurity}[2]{%
    \draw[line width=0.8pt, draw=othergatecolorfg, fill=othergatecolorbg!40] ({#1}, {#2}) circle[radius=0.065];
}

\colorlet{tqfreebg}{mgcolorbg!12}
\colorlet{tqimpbg}{tqspreadbg}%
\colorlet{tqfreefaintbg}{mgcolorbg!5}
\colorlet{tqimpfaintbg}{othergatecolorfg!8}
\def\tqSiteRadius{0.1}
\newcommand{\tqSite}[3]{%
    \ifcase#3
        \draw[line width=1pt, draw=mgcolorfg, fill=white] ({#1}, {#2}) circle[radius=\tqSiteRadius];%
    \or \draw[line width=1pt, draw=othergatecolorfg, fill=othergatecolorbg!40] ({#1}, {#2}) circle[radius=\tqSiteRadius];%
    \or \draw[line width=1pt, draw=lightmgcolorfg, fill=white] ({#1}, {#2}) circle[radius=\tqSiteRadius];%
    \fi
}

\tikzset{tqfaintline/.style={line width=\circuitlinewidth, black, draw opacity=0.12}}
\NewDocumentCommand{\tqEvoBox}{O{tqgaussblockbg} O{mgcolorfg} m m m m m}{%
    \begin{scope}
        \clip[rounded corners=\circuitRoundedCorners] (#3, #4) rectangle (#5, #6);
        \fill[#1] (#3, #4) rectangle (#5, #6);
        #7
    \end{scope}
    \draw[line width=\circuitlinewidth, draw=#2, rounded corners=\circuitRoundedCorners] (#3, #4) rectangle (#5, #6);
}
\def\tqSiteSpacing{0.5}
\tikzset{tqoutsideline/.style={line width=\circuitlinewidth, black, draw opacity=0.25}}

\newcommand{\tqFaintSiteLines}[4]{%
    \foreach \tqp in {#1,...,#2}{\draw[tqfaintline] (\tqSiteSpacing*\tqp, #3) -- (\tqSiteSpacing*\tqp, #4);}%
}
\tikzset{
    tqhopbond/.style={line width=1.2pt, mgcolorfg},
    tqhopbondfaint/.style={line width=1.2pt, lightmgcolorfg},
    tqimpbond/.style={line width=3pt, othergatecolorfg},
}

\tikzset{tqboxlabel/.style={inner xsep=0pt, inner ysep=1pt}}
\newcommand{\tqBoxLabel}[5][tqgaussblockbg]{%
    \node[tqboxlabel] (tqboxlabelnode) at ({0.5*(#2)+0.5*(#3)}, #4) {\phantom{\tqFigText #5}};
    \fill[#1] ({#2}, 0 |- tqboxlabelnode.south) rectangle ({#3}, 0 |- tqboxlabelnode.north);
    \node[tqboxlabel] at ({0.5*(#2)+0.5*(#3)}, #4) {\tqFigText #5};
}

\newcommand{\tqImpHalo}[4]{\fill[tqspreadbg, rounded corners=2pt] (#1-0.1, #3-0.1) rectangle (#2+0.1, #4+0.1);}
\NewDocumentCommand{\tqImpBox}{o m m m m m m}{%
    \tqEvoBox{#2}{#4}{#3}{#5}{%
        \fill[tqspreadbg] (#2, #4) -- (0.4, #4) -- (#7, #5) -- (#2, #5) -- cycle;
        \tqFaintSiteLines{0}{#6}{#4}{#5}
        \IfValueT{#1}{%
            \begin{scope}
                \clip (0.4, #4) -- (2, #4) -- (2, #5) -- (#7, #5) -- cycle;
                \tqBoxLabel{0.6}{1.8}{#4+0.28}{#1}
            \end{scope}
        }%
        \draw[othergatecolorfg, line width=0.8pt] (0.4, #4) -- (#7, #5);
    }%
}

\newcommand{\tqDotsFont}{\normalsize}
\newcommand{\tqManyQubits}[2]{%
    \foreach \tqy in {#2}{\node[inner sep=0pt, font=\tqDotsFont] at (#1, \tqy) {$\cdots$};}%
}

\definecolor{mainfigureexamplecolorfg}{HTML}{DCCBA6}
\definecolor{mainfigureexamplecolorbg}{HTML}{FAF2E2}
\definecolor{mainfigurestandardcolorfg}{HTML}{C4AC7C}
\newcommand{\tqExampleBox}[2]{%
    \draw[line width=1pt, draw=mainfigureexamplecolorfg, fill=mainfigureexamplecolorbg, rounded corners=6pt] #1 rectangle #2;
}

\definecolor{mainfigurestepcolorfg}{HTML}{B3C6DB}
\definecolor{mainfigurestepcolorbg}{HTML}{F5F8FB}
\definecolor{mainfigureflowcolor}{HTML}{93ACC8}
\newcommand{\tqStepBox}[2]{%
    \draw[line width=1pt, draw=mainfigurestepcolorfg, fill=mainfigurestepcolorbg, rounded corners=6pt] #1 rectangle #2;
}
\tikzset{tqflow/.style={line width=5pt, draw=mainfigureflowcolor, -{Triangle[length=9pt, width=13pt]}}}
\tikzset{tqflowsmall/.style={tqflow, line width=3.5pt, -{Triangle[length=6pt, width=9pt]}}}
\tikzset{
    tqbranch/.style={line width=0.8pt, black!25},
    tqleaf/.style={circle, inner sep=0pt, minimum size=4pt, fill=black!20},
    tqsample/.style={tqarrow, line width=1pt, -{Stealth[length=4.5pt, width=4pt]}},
}
\tikzset{
    tqapproxbox/.style={line width=0.7pt, draw=black!55, densely dashed, rounded corners=3pt, fill=white, fill opacity=0.65, draw opacity=1},
    tqclassbox/.style={line width=1pt, draw=mainfigurestepcolorfg, fill=white, rounded corners=4pt},
}
\colorlet{mainfigureflowblockcolor}{mainfigureflowcolor!65}
\def\tqFlowBlockWidth{0.56}
\def\tqFlowBlockHead{0.5}
\def\tqFlowBlockHeadWidth{1.24}
\NewDocumentCommand{\tqFlowBlock}{o m m m m m}{%
    \begin{scope}[shift={(#2, #3)}, rotate=#4]
        \draw[fill=mainfigureflowblockcolor, draw=mainfigureflowcolor, line width=0.8pt, rounded corners=1pt]
            ({0.3*(#5)}, {-0.5*\tqFlowBlockWidth}) -- ({#5-\tqFlowBlockHead}, {-0.5*\tqFlowBlockWidth})
            -- ({#5-\tqFlowBlockHead}, {-0.5*\tqFlowBlockHeadWidth}) -- (#5, 0) -- ({#5-\tqFlowBlockHead}, {0.5*\tqFlowBlockHeadWidth})
            -- ({#5-\tqFlowBlockHead}, {0.5*\tqFlowBlockWidth}) -- (0, {0.5*\tqFlowBlockWidth}) -- (0, {-0.5*\tqFlowBlockWidth}) -- cycle;
        \IfNoValueTF{#1}{%
            \node[inner sep=0pt] at ({0.5*(#5-\tqFlowBlockHead)+0.06}, 0) {\tqFigText #6};
        }{%
            \node[inner sep=0pt] at (#1, 0) {\tqFigText #6};
        }
    \end{scope}
}
\newcommand{\tqTile}[4]{%
    \draw[line width=1pt, draw=#3, fill=#4, rounded corners=6pt] #1 rectangle #2;
}

\newcommand{\tqLegendGates}[5]{%
    \begin{scope}[shift={#1}, rotate=90]
        \foreach \tqo in {0, -0.9}{%
            \begin{scope}[yshift=\tqo cm]
                \circuitQubitLine{-0.22}{0.22}{0}\circuitQubitLine{-0.22}{0.22}{-1}
            \end{scope}
        }
        \tqGate{0}{0}{#2}{#3}
        \begin{scope}[yshift=-0.9cm]\tqGate{0}{0}{#4}{#5}\end{scope}
    \end{scope}
}

\newcommand{\tqDrawDopedCircuit}{%
    \begin{scope}[rotate=90]
        \tqLines{7}{0}{1.7}{1}
        \tqBrickwork{7}{5}{0.25}{0}
        \foreach \tqt/\tqq in {1/4, 2/1, 4/3, 5/0}{%
            \pgfmathsetmacro\tqx{0.25+(\tqt-1)*\flatgateadvance}%
            \tqRGate{\tqx}{\tqq}%
        }
    \end{scope}
}

\newcommand{\tqDrawImpurityModel}{%
    \foreach \tqi in {0,...,8}{\draw[tqhopbond] (0.5*\tqi, 0) -- (0.5*\tqi+0.5, 0);}
    \draw[tqimpbond] (2.0, 0) -- (2.5, 0);
    \foreach \tqi in {0,...,9}{\tqSite{0.5*\tqi}{0}{0}}
    \tqSite{2.0}{0}{1}\tqSite{2.5}{0}{1}%
    \node[anchor=north, inner sep=1pt] at (2.25, -0.17) {\tqFigText $H_{\mathrm{imp}}$};
    \node[anchor=south, inner sep=1pt] at (0.75, 0.15) {\tqFigText $H_0$};
}

\newcommand{\tqDrawImpurityTruncated}{%
    \def\tqT{1.9}
    \foreach \tqi in {0, 1, 8, 9}{\draw[tqoutsideline] (0.5*\tqi, 0.1) -- (0.5*\tqi, \tqT+0.15);}
    \foreach \tqi in {2,...,7}{\draw[line width=\circuitlinewidth] (0.5*\tqi, 0.1) -- (0.5*\tqi, \tqT+0.15);}
    \tqEvoBox[tqfreefaintbg][lightmgcolorfg]{-0.2}{0.2}{4.7}{\tqT}{%
        \foreach \tqi in {0, 1, 8, 9}{\draw[tqfaintline] (0.5*\tqi, 0.2) -- (0.5*\tqi, \tqT);}
    }
    \tqEvoBox{0.75}{0.2}{3.75}{\tqT}{%
        \foreach \tqk in {1,...,40}{%
            \pgfmathsetmacro\tqop{1/\tqk}%
            \fill[tqspreadbg, fill opacity=\tqop] ({2.206-0.006*\tqk}, 0.2) -- ({2.294+0.006*\tqk}, 0.2)
                -- ({2.57+0.03*\tqk}, \tqT) -- ({1.93-0.03*\tqk}, \tqT) -- cycle;
        }
        \foreach \tqi in {2,...,7}{\draw[tqfaintline] (0.5*\tqi, 0.2) -- (0.5*\tqi, \tqT);}
        \draw[othergatecolorfg, line width=0.8pt] (1.0, \tqT) -- (2.0, 0.2) (2.5, 0.2) -- (3.5, \tqT);
    }
    \foreach \tqi in {0, 1, 7, 8}{\draw[tqhopbondfaint] (0.5*\tqi, 0) -- (0.5*\tqi+0.5, 0);}
    \foreach \tqi in {2, 3, 5, 6}{\draw[tqhopbond] (0.5*\tqi, 0) -- (0.5*\tqi+0.5, 0);}
    \draw[tqimpbond] (2.0, 0) -- (2.5, 0);
    \foreach \tqi in {0, 1, 8, 9}{\tqSite{0.5*\tqi}{0}{2}}
    \foreach \tqi in {2,...,7}{\tqSite{0.5*\tqi}{0}{0}}
    \tqSite{2.0}{0}{1}\tqSite{2.5}{0}{1}%
    \draw[tqbrace] (3.65, -0.2) -- node[midway, below=3pt] {\tqFigText $A_t$} (0.85, -0.2);
}

\newcommand{\tqDrawStandardCircuit}{%
    \begin{scope}[rotate=90]
        \tqLines{10}{0}{1.7}{1}
        \tqBrickwork{10}{5}{0.25}{1}
    \end{scope}
}
\newcommand{\tqDrawStandardCircuitLabelled}{%
    \tqDrawStandardCircuit
    \draw[tqbrace] (4.6, -0.32) -- node[midway, below=3pt] {\tqFigText $n$} (-0.1, -0.32);
    \draw[tqbrace, decoration={mirror}] (4.75, 0.17) -- node[midway, right=3pt] {\tqFigText $d$} (4.75, 1.53);
}

\newcommand{\tqDrawLightconeCircuit}{%
    \begin{scope}[rotate=90]
        \tqCausalRegion{5}{0.25}{1.75}{tqspreadbg}
        \tqLines{10}{0}{1.7}{1}
        \tqBrickwork{10}{5}{0.25}{2}
        \draw[line width=1.2pt, dash pattern=on 3pt off 2pt] (-0.1, -2.75) -- (1.85, -2.75);
    \end{scope}
    \draw[tqbrace] (2.62, -0.3) -- node[midway, below=3pt] {\tqFigText $A = \{1, \ldots, n'\}$} (-0.1, -0.3);
    \draw[tqbrace] (4.6, -0.3) -- node[midway, below=3pt] {\tqFigText $\bar{A}$} (2.88, -0.3);
}

\newcommand{\tqDrawReducedCircuit}[1]{%
    \pgfmathsetmacro\tqend{0.55+4*\flatgateadvance}%
    \pgfmathsetmacro\tqthird{0.25+2*\flatgateadvance}%
    \begin{scope}[rotate=90]
        \ifnum#1=1
            \tqCausalRegion{5}{0.25}{\tqend+0.05}{tqspreadbg}
        \else
            \tqCausalRegion{3}{\tqthird}{\tqend+0.05}{tqspreadbg}
        \fi
        \tqLines{6}{0}{\tqend}{1}
        \def\tqBrickworkFirstR{#1}%
        \tqBrickwork{6}{5}{0.25}{4}
    \end{scope}
}
\newcommand{\tqMuSelection}{%
    \draw[line width=0.8pt, rounded corners=3pt]
        (0.75, -0.24) -- (1.72, -0.24) -- (1.72, 0.06) -- (0.75, 0.06)
        -- (0.75, 0.41) -- (-0.22, 0.41) -- (-0.22, -0.24) -- cycle;
}
\newcommand{\tqDrawReducedCircuitAfter}{%
    \pgfmathsetmacro\tqend{0.55+4*\flatgateadvance}%
    \pgfmathsetmacro\tqthird{0.25+2*\flatgateadvance}%
    \begin{scope}[rotate=90]
        \foreach \tqp in {0,...,5}{%
            \draw[black!20, line width=0.6pt, dash pattern=on 1.5pt off 1.5pt]
                ({-\tqStateOffset}, {-\circuitlinespacing*\tqp}) -- (\tqend, {-\circuitlinespacing*\tqp});
        }%
        \tqLines{4}{\tqthird-0.25}{\tqend}{1}
        \tqBrickwork{4}{3}{\tqthird}{1}
    \end{scope}
}

\newcommand{\tqDrawLocalObsCircuit}{%
    \pgfmathsetmacro\tqobs{0.4+4*\flatgateadvance}%
    \begin{scope}[rotate=90]
        \foreach \tqp/\tqt in {0/1, 1/2, 2/3, 3/4, 6/4, 7/3, 8/2, 9/1}{%
            \pgfmathsetmacro\tqe{0.25+(\tqt-1)*\flatgateadvance+0.15}%
            \circuitQubitLine{-\tqStateOffset}{\tqe}{-\tqp}%
        }%
        \circuitQubitLine{-\tqStateOffset}{\tqobs}{-4}\circuitQubitLine{-\tqStateOffset}{\tqobs}{-5}
        \tqInputState{0}{0}{9}
        \foreach \tqt in {1,...,5}{%
            \foreach \tql in {1,...,9}{%
                \pgfmathtruncatemacro\tqpar{mod(\tqt+\tql,2)}%
                \pgfmathtruncatemacro\tqcone{abs(\tql-5)+\tqt-5}%
                \ifnum\tqpar=0 \ifnum\tqcone<1
                    \pgfmathsetmacro\tqx{0.25+(\tqt-1)*\flatgateadvance}%
                    \pgfmathtruncatemacro\tqq{\tql-1}%
                    \pgfmathtruncatemacro\tqtri{\tql+\tqt}%
                    \ifnum\tqtri<7
                        \tqGate{\tqx}{\tqq}{lightmgcolorbg}{lightmgcolorfg}%
                    \else
                        \tqMGate{\tqx}{\tqq}%
                    \fi
                \fi\fi
            }%
        }%
        \foreach \tqt/\tql in {1/3, 2/2}{%
            \pgfmathsetmacro\tqx{0.25+(\tqt-1)*\flatgateadvance}%
            \pgfmathtruncatemacro\tqq{\tql-1}%
            \tqGate{\tqx}{\tqq}{lightothergatecolorbg}{lightothergatecolorfg}%
        }%
        \foreach \tqt/\tql in {1/9, 2/6, 4/4}{%
            \pgfmathsetmacro\tqx{0.25+(\tqt-1)*\flatgateadvance}%
            \pgfmathtruncatemacro\tqq{\tql-1}%
            \tqRGate{\tqx}{\tqq}%
        }%
    \end{scope}
    \draw[line width=\circuitlinewidth, fill=white, rounded corners=\circuitRoundedCorners] (1.83, \tqobs) rectangle (2.67, \tqobs+0.28);
    \node[anchor=west, inner sep=2pt] at (2.67, \tqobs+0.16) {\tqFigText $O'$};
    \draw[tqbrace] (1.1, -0.3) -- node[midway, below=3pt] {\tqFigText $m$} (-0.1, -0.3);
}

\newcommand{\tqTaskPictogram}[1]{%
    \foreach \tqx in {0, 0.4, 0.8, 1.2}{%
        \draw[line width=\circuitlinewidth] (\tqx, 0.05) -- (\tqx, 0.33);
        \draw[line width=\circuitlinewidth, dash pattern=on 1pt off 1.5pt] (\tqx, -0.22) -- (\tqx, 0.05);
    }%
    \ifcase#1
        \foreach \tqx/\tqb in {0/0, 0.4/1, 0.8/1, 1.2/0}{%
            \tqMeasure{\tqx}{0.46}
            \node[inner sep=0pt, font=\scriptsize\ttfamily] at (\tqx, 0.84) {\tqb};
        }
    \or
        \foreach \tqx in {0, 0.4, 0.8, 1.2}{\tqMeasure{\tqx}{0.46}}
        \draw[tqbrace] (-0.17, 0.63) -- node[midway, above=5.5pt, inner sep=0pt] {\tqFigText $\mathbb{E}[f]$} (1.37, 0.63);
    \or
        \draw[line width=0.8pt, fill=white, rounded corners=1pt] (0.23, 0.33) rectangle (0.97, 0.63);
        \node[anchor=south, inner sep=0pt] at (0.6, 0.74) {\tqFigText $\langle O' \rangle$};
    \fi
}

\newcommand{\drawOverviewFigure}{
    \begin{scope}[yshift=7.55cm]
    \tqBox{(0,0)}{(16.4,4.3)}{mainfigurealgcolorfg}{mainfigurealgcolorbg}{}
    \node[anchor=north west, inner sep=0pt] at (0.26, 4.2) {\small (a)};

    \tqExampleBox{(0.35,0.8)}{(4.95,3.67)}
    \node at (2.35, 3.36) {\small \textcolor{mgcolorfg}{MG} + \textcolor{othergatecolorfg}{C-phase}};
    \begin{scope}[shift={(0.85,1.2)}]
        \tqDrawDopedCircuit
    \end{scope}
    \tqExampleBox{(10.05,0.8)}{(16.1,3.67)}
    \node[anchor=north, align=center] at (13.37, 3.6) {\small Dynamics of\\\small impurity models};
    \begin{scope}[shift={(11.12,1.75)}]
        \tqDrawImpurityModel
    \end{scope}

    \fill[black!12, rounded corners=6pt] (4.45,0.12) rectangle (10.75,3.97);
    \draw[line width=1.3pt, draw=mainfigurestandardcolorfg, fill=white, rounded corners=6pt] (4.35,0.2) rectangle (10.65,4.05);
    \node at (7.5, 3.6) {\small Edge-doped brickwork circuit};
    \begin{scope}[shift={(5.02,1.3)}]
        \tqDrawStandardCircuitLabelled
    \end{scope}
    \draw[tqflow, line width=3pt, -{Triangle[length=6pt, width=9pt]}, draw=mainfigurestandardcolorfg] (3.3, 3.69) to[out=75, in=180] (4.32, 3.65);
    \draw[tqflow, line width=3pt, -{Triangle[length=6pt, width=9pt]}, draw=mainfigurestandardcolorfg] (11.8, 3.69) to[out=105, in=0] (10.68, 3.65);
    \node[anchor=south, inner sep=0pt] at (3.26, 3.95) {\tiny Refs.~\cite{Jozsa2008matchgates,Brod2011extending,LaMo26}};
    \node[anchor=south, inner sep=0pt] at (11.86, 3.95) {\tiny Ref.~\cite{Lloyd96simulators}};

    \tqStepBox{(17.6,0)}{(22.5,4.3)}
    \node[anchor=north, align=center] at (20.05, 4.18) {\small (b) Reduction according\\\small to operator spreading};
    \begin{scope}[shift={(17.98,1.0)}, scale=0.92]
        \tqDrawImpurityTruncated
    \end{scope}
    \tqFlowBlock{16.12}{2.2}{0}{1.46}{I--III}
    \end{scope}

    \begin{scope}[yshift=2.6cm]
    \tqBox{(4.9,0)}{(22.5,4.55)}{mainfigureresultcolorfg}{mainfigureresultcolorbg}{}
    \tqStepBox{(0,0)}{(4.5,4.55)}
    \tqStepBox{(5.1,0.18)}{(10.7,4.37)}
    \tqStepBox{(11.95,0.18)}{(22.3,4.37)}

    \node[anchor=north, align=center] at (2.25, 4.45) {\small (c) $\exp(m^2)$ overhead\\\small to eliminate $m$ qubits};
    \begin{scope}[shift={(0.27,1.0)}, scale=0.88]
        \def\flatgateadvance{0.4}%
        \def\circuitlinewidth{0.9pt}
        \def\tqStateWidth{0.9pt}
        \def\circuitRoundedCorners{1.3pt}
        \tqDrawLocalObsCircuit
    \end{scope}

    \node[anchor=north, align=center] at (7.9, 4.27) {\small (d) Reduction to light cone\\\small at polynomial overhead};
    \begin{scope}[shift={(5.65,1.25)}]
        \tqDrawLightconeCircuit
    \end{scope}
    \tqFlowBlock{10.72}{2.275}{0}{1.21}{II}

    \node[anchor=north] at (17.12, 4.27) {\small (e) $\exp(j)$ overhead to eliminate $2j$ qubits};
    \begin{scope}[shift={(12.35,1.5)}, scale=0.9]
        \def\flatgateadvance{0.36}%
        \tqDrawReducedCircuit{1}
        \tqMuSelection
    \end{scope}
    \node at (15.6, 2.37) {\tqFigText $=\sum_l c_l$};
    \begin{scope}[shift={(16.55,1.5)}, scale=0.9]
        \def\flatgateadvance{0.36}%
        \tqDrawReducedCircuit{0}
        \tqMuSelection
    \end{scope}
    \draw[tqarrow, line width=1pt] (13.53, 1.27) .. controls (14.15, 0.75) and (16.4, 0.75) .. (17.02, 1.25);
    \node at (15.25, 0.67) {\tqFigText nonconvex mixture};
    \draw[tqarrow, line width=1pt] (19.05, 2.4) -- (19.55, 2.4);
    \begin{scope}[shift={(19.75,1.5)}, scale=0.9]
        \def\flatgateadvance{0.36}%
        \tqDrawReducedCircuitAfter
    \end{scope}
    \end{scope}

    \tqFlowBlock[0.3]{7.9}{7.72}{-90}{0.73}{I}
    \tqFlowBlock{2.25}{8.33}{-90}{1.16}{III}

    \tqBox{(0,0)}{(9.0,2.2)}{mainfigureimportedcolorfg}{mainfigureimportedcolorbg}{}
    \tqLegendGates{(0.45,1.75)}{mgcolorbg}{mgcolorfg}{lightmgcolorbg}{lightmgcolorfg}
    \node[anchor=west] at (2.05, 1.75) {\tqFigText matchgate};
    \tqLegendGates{(4.4,1.75)}{othergatecolorbg}{othergatecolorfg}{lightothergatecolorbg}{lightothergatecolorfg}
    \node[anchor=west] at (6.0, 1.75) {\tqFigText resourceful gate};
    \begin{scope}[shift={(0.4,1.08)}, rotate=90]
        \tqLines{4}{0}{0.3}{1}
    \end{scope}
    \node[anchor=west] at (2.05, 1.13) {\tqFigText arbitrary pure FGS};
    \fill[tqspreadbg, rounded corners=1.5pt] (0.25, 0.33) rectangle (1.95, 0.67);
    \node[anchor=west] at (2.05, 0.5) {\tqFigText spreading of non-Gaussian operators};

    \foreach \tqi/\tqxa/\tqxb/\tqtitle in {0/9.35/12.42/Sampling, 1/12.77/17.64/Expectation values, 2/17.99/22.5/Local observables}{%
        \tqBox{(\tqxa,0)}{(\tqxb,2.2)}{mainfigureimportedcolorfg}{mainfigureimportedcolorbg}{}
        \pgfmathsetmacro\tqxc{0.5*(\tqxa+\tqxb)}%
        \node[inner sep=0pt] at (\tqxc, 1.88) {\small \ifcase\tqi I\or II\or III\fi: \tqtitle};
        \begin{scope}[shift={({\tqxc-0.6}, 0.33)}]
            \tqTaskPictogram{\tqi}
        \end{scope}
    }
}

\newcommand{\qsFullCircuit}{%
    \begin{scope}[rotate=90]
        \tqLines{4}{0}{1.75}{0}
        \tqBrickwork{4}{5}{0.25}{1}
    \end{scope}
    \tqManyQubits{2.0}{0.45, 1.0, 1.55}
    \begin{scope}[xshift=2.5cm, rotate=90]
        \tqLines{4}{0}{1.75}{0}
        \tqBrickwork{4}{5}{0.25}{0}
    \end{scope}
    \begin{scope}[rotate=90]
        \tqInputStateGap{0}{3}{5}\tqInputState{0}{0}{3}\tqInputState{0}{5}{8}
    \end{scope}
    \foreach \tqx in {0, 0.5, 1.0, 1.5, 2.5, 3.0, 3.5, 4.0}{\tqMeasure{\tqx}{1.8}}
}

\newcommand{\qsConeCircuit}{%
    \pgfmathsetmacro\tqtop{0.5+3*\flatgateadvance}%
    \begin{scope}[rotate=90]
        \begingroup
        \colorlet{circuitcolorfg}{black!30}%
        \tqLines{2}{0}{\tqtop}{0}
        \tqGate{0.25}{0}{othergatecolorbg!30}{othergatecolorfg!30}%
        \tqGate{0.25+2*\flatgateadvance}{0}{othergatecolorbg!30}{othergatecolorfg!30}%
        \endgroup
    \end{scope}
    \tqManyQubits{1.0}{0.25+0.5*\flatgateadvance, 0.25+2.5*\flatgateadvance}
    \begin{scope}[xshift=1.5cm, rotate=90]
        \begingroup
        \colorlet{circuitcolorfg}{black!30}%
        \tqLines{5}{0}{\tqtop}{0}
        \endgroup
        \begin{scope}[yshift=-2.5cm]
            \tqLines{3}{0}{\tqtop}{0}
        \end{scope}
        \foreach \tqt in {1,...,4}{%
            \foreach \tql in {1,...,7}{%
                \pgfmathtruncatemacro\tqpar{mod(\tqt+\tql,2)}%
                \pgfmathsetmacro\tqx{0.25+(\tqt-1)*\flatgateadvance}%
                \pgfmathtruncatemacro\tqq{\tql-1}%
                \pgfmathtruncatemacro\tqcone{\tql-\tqt}%
                \ifnum\tqpar=0
                    \ifnum\tqcone>1
                        \tqMGate{\tqx}{\tqq}%
                    \else
                        \tqGate{\tqx}{\tqq}{lightmgcolorbg}{lightmgcolorfg}%
                    \fi
                \fi
            }%
        }%
    \end{scope}
    \begin{scope}[rotate=90]
        \tqInputStateGap{0}{1}{3}\tqInputState{0}{0}{1}\tqInputState{0}{3}{10}
    \end{scope}
}

\newcommand{\qsConeCircuitMeasured}[1]{%
    \qsConeCircuit
    \foreach \tqx in {4.0, 4.5, 5.0}{\tqMeasure[#1]{\tqx}{\tqtop+0.05}}
    \coordinate (tqybits) at (5.17, {\tqtop+0.05});
}

\newcommand{\qsParts}[3]{%
    \tqTile{(#1,#2)}{(#1+7.7,#2+3.8)}{mainfiguretilesandfg}{mainfiguretilesandbg}
    \tqTile{(#3,#2)}{(#3+7.8,#2+3.8)}{mainfiguretileslatefg}{mainfiguretileslatebg}
    \begin{scope}[shift={(#1,#2)}]
        \begin{scope}[shift={(1.35,1.4)}]
            \tqQuantumComputer[5]{1.9}{1.35}
        \end{scope}
        \node[anchor=north, align=center] at (1.35, 1.3) {\tqFigText Large quantum\\[-2pt]\tqFigText computer};
        \begin{scope}[shift={(3.05,0.35)}]
            \qsFullCircuit
            \draw[tqbrace] (-0.15, 2.1) -- node[midway, above=3pt] {\tqFigText $x$} (2.65, 2.1);
            \draw[tqbrace] (2.85, 2.1) -- node[midway, above=3pt] {\tqFigText $y$} (4.15, 2.1);
        \end{scope}
        \node at (3.85, 3.45) {\small $p_\text{out}(x,y)$};
    \end{scope}
    \node at ({#1+8.2}, {#2+3.45}) {\small $=$};
    \begin{scope}[shift={({0.5*(#1+7.7)+0.5*(#3)}, #2)}]
        \begin{scope}[shift={(0,0.55)}]
            \tqLaptopFrame{4.0}
            \begin{scope}[shift={($(tqscreen) - (1.25, 0.52)$)}, scale=0.5]
                \def\circuitlinewidth{0.6pt}
                \def\circuitRoundedCorners{0.8pt}
                \def\tqStateWidth{0.6pt}
                \def\flatgateadvance{0.52}
                \renewcommand{\tqDotsFont}{\scriptsize}
                \qsConeCircuitMeasured{0.6}
            \end{scope}
        \end{scope}
        \node at (0, 0.25) {\tqFigText Classical computer};
        \node at (0, 3.45) {\small $p_\text{out}(y)$};
    \end{scope}
    \node at ({#3-0.6}, {#2+3.45}) {\small $\times$};
    \begin{scope}[shift={(#3,#2)}]
        \node at (3.9, 3.45) {\small $p_\text{out}(x\,|\,y)$};
        \begin{scope}[shift={(1.05,0.35)}]
            \begin{scope}[rotate=90]
                \tqLines{4}{0}{1.75}{0}
                \tqBrickwork{4}{5}{0.25}{1}
            \end{scope}
            \begin{scope}[xshift=2.5cm, rotate=90]
                \tqLines{1}{0}{1.75}{0}
            \end{scope}
            \foreach \tqx in {0, 0.5, 1.0, 1.5, 2.5}{\tqMeasure{\tqx}{1.8}}
            \tqManyQubits{2.0}{0.45, 1.0, 1.55}
            \begin{scope}[rotate=90]
                \tqInputStateGap[tqcondstate]{0}{3}{5}\tqInputState[tqcondstate]{0}{0}{3}\tqInputState[tqcondstate]{0}{5}{5}
            \end{scope}
            \node[anchor=west, inner sep=1pt] at (2.65, 0) {\tqFigText\color{tqcondstatefg} $\ket{\psi_y}$};
            \coordinate (qsxwest) at (-0.12, 0);
            \draw[tqbrace] (-0.15, 2.1) -- node[midway, above=3pt] {\tqFigText $x$} (2.65, 2.1);
        \end{scope}
        \begin{scope}[shift={(6.15,1.4)}]
            \tqQuantumComputer{1.75}{1.35}
        \end{scope}
        \node[anchor=north, align=center] at (6.15, 1.3) {\tqFigText Small quantum\\[-2pt]\tqFigText computer};
    \end{scope}
    \draw[tqarrow, line width=1pt, tqcondstatefg] (tqybits) to[out=0, in=180] node[pos=0.3, anchor=south west, inner sep=1pt] {\tqFigText $y$} ($(qsxwest) - (0.05, 0)$);
}

\NewDocumentCommand{\drawQCSamplingFigure}{s}{%
    \IfBooleanTF{#1}{%
        \tqBox{(0,0)}{(22.5,4.25)}{mainfiguretoolcolorfg}{mainfiguretoolcolorbg}{}
        \qsParts{0.25}{0.2}{14.45}%
    }{%
        \qsParts{0}{0}{14.7}%
    }%
}

\newcommand{\dgLabel}[1]{\raisebox{-0.5pt}{\smash{#1}\vphantom{$G_1$}}}
\newcommand{\dgGBlock}[4]{\tqBlock{#1}{#2}{#3}{0.56}{tqgaussblockbg}{mgcolorfg}{\dgLabel{#4}}}

\newcommand{\dgRBlock}[3]{\tqBlock{#1}{#2}{#2+1}{0.56}{tqresblockbg}{othergatecolorfg}{\dgLabel{#3}}}

\newcommand{\drawDressedGateFigure}{%
    \begin{scope}
    \def\circuitlinespacing{0.4}%
    \tqStepBox{(0, -0.5)}{(10.98, 4.1)}
    \node[anchor=north west, inner sep=0pt] at (0.14, 3.96) {\tqFigText (a)};
    \begin{scope}[shift={(0.9, 0)}]
        \begin{scope}[rotate=90]\tqLines{6}{0}{3.25}{1}\end{scope}
        \dgGBlock{0.55}{0}{5}{$G_0$}
        \dgRBlock{1.65}{0}{$R$}
        \dgGBlock{2.75}{0}{5}{$G_1$}
        \node[anchor=west, inner sep=1pt] at (2.25, -0.1) {\tqFigText $\ket\psi$};
        \draw[tqbrace] (-0.1, 3.35) -- node[midway, above=3pt] {\tqFigText $n$} (2.1, 3.35);
    \end{scope}
    \node at (3.5, 1.65) {$=$};
    \begin{scope}[shift={(4.1, 0)}]
        \fill[tqspreadbg, rounded corners=2pt] (-0.3, 0.97) rectangle (2.3, 3.13);
        \begin{scope}[rotate=90]\tqLines{6}{0}{3.25}{1}\end{scope}
        \dgGBlock{0.55}{0}{5}{$G_1 G_0$}
        \dgGBlock{1.35}{0}{5}{$G_1^\dagger$}
        \dgRBlock{2.05}{0}{$R$}
        \dgGBlock{2.75}{0}{5}{$G_1$}
    \end{scope}
    \node at (6.85, 1.75) {$\approx$};
    \node at (6.85, 1.35) {\tqFigText $\eta_{n'}$};
    \begin{scope}[shift={(7.5, 0)}]
        \fill[tqspreadbg, rounded corners=2pt] (-0.3, 0.97) rectangle (1.1, 3.13);
        \begin{scope}[rotate=90]\tqLines{6}{0}{3.25}{1}\end{scope}
        \dgGBlock{0.55}{0}{5}{$G_1 G_0$}
        \dgGBlock{1.35}{0}{2}{$G_1'^\dagger$}
        \dgRBlock{2.05}{0}{$R$}
        \dgGBlock{2.75}{0}{2}{$G_1'$}
        \draw[tqbrace] (-0.1, 3.35) -- node[midway, above=3pt] {\tqFigText $n'$} (0.9, 3.35);
        \draw[tqbrace, decoration={mirror}] (2.3, 0.97) -- node[midway, right=6pt, inner sep=1pt] {\tqFigText $U_\text{nG}$} (2.3, 3.13);
        \draw[tqbrace, decoration={mirror}] (2.3, 0.25) -- node[midway, right=6pt, inner sep=1pt] {\tqFigText $U_\text{G}$} (2.3, 0.85);
    \end{scope}
    \end{scope}

    \begin{scope}[shift={(0, -3.85)}]
    \def\circuitlinespacing{0.4}%
    \tqStepBox{(0, -0.35)}{(4.2, 3.15)}
    \node[anchor=north west, inner sep=0pt] at (0.14, 3.01) {\tqFigText (b)};
    \begin{scope}[shift={(1.5, 0)}]
        \begin{scope}[rotate=90]\tqLines{6}{0.1}{1.15}{0}\end{scope}
        \tqBlock{0.625}{0}{5}{0.85}{tqgaussblockbg}{mgcolorfg}{}
        \foreach \dgs in {0, 1}{%
            \foreach \dgt in {0,...,5}{%
                \pgfmathsetmacro\dgd{abs(\dgt-\dgs)}%
                \pgfmathsetmacro\dgw{1.5*exp(-0.55*\dgd)+0.2}%
                \pgfmathsetmacro\dgo{0.9*exp(-0.45*\dgd)+0.1}%
                \draw[line width=\dgw pt, othergatecolorfg, opacity=\dgo, line cap=round]
                    ({0.4*\dgs}, 0.22) to[out=90, in=270] ({0.4*\dgt}, 1.03);
            }%
        }
        \node[inner sep=1pt] at (1.95, 0.45) {\tqFigText $G_1$};
        \tqImpurity{0}{0}\tqImpurity{0.4}{0}
        \node[anchor=east, inner sep=1pt] at (-0.15, 0) {\tqFigText $\textcolor{othergatecolorfg}{\gamma_k}$};
        \foreach \dgh [count=\dgi from 0] in {0.9, 0.45, 0.17, 0.07, 0.03, 0.015}{%
            \ifnum\dgi<3
                \draw[line width=0.8pt, draw=othergatecolorfg, fill=othergatecolorbg]
                    ({0.4*\dgi-0.13}, 1.3) rectangle ({0.4*\dgi+0.13}, {1.3+\dgh});
            \else
                \draw[line width=0.8pt, draw=lightothergatecolorfg, fill=lightothergatecolorbg]
                    ({0.4*\dgi-0.13}, 1.3) rectangle ({0.4*\dgi+0.13}, {1.3+\dgh});
            \fi
        }
        \draw[line width=0.8pt] (-0.25, 1.3) -- (2.25, 1.3);
        \draw[line width=1.2pt, dash pattern=on 3pt off 2pt] (1.0, 1.2) -- (1.0, 2.5);
        \draw[tqbrace] (-0.1, 2.35) -- node[midway, above=3pt] {\tqFigText $n'$} (0.9, 2.35);
        \node[inner sep=1pt] at (1.6, 1.75) {\tqFigText $\eta_{n'}$};
        \draw[line width=0.8pt, -{Stealth[length=4pt, width=3.5pt]}] (-0.25, 1.3) -- (-0.25, 2.3);
        \node[rotate=90, inner sep=1pt] at (-0.55, 1.8) {\tqFigText weight};
    \end{scope}
    \end{scope}

    \begin{scope}[shift={(0, -3.85)}]
    \def\circuitlinespacing{0.4}%
    \tqStepBox{(4.4, -0.35)}{(10.98, 3.15)}
    \node[anchor=north west, inner sep=0pt] at (4.54, 3.01) {\tqFigText (c)};
    \begin{scope}[shift={(5.35, 0.2)}]
        \begin{scope}[rotate=90]\tqLines{6}{0}{1.2}{1}\end{scope}
        \dgGBlock{0.55}{0}{5}{$G_1 G_0$}
        \foreach \dgx/\dgb in {1.2/0, 1.6/1, 2.0/1}{%
            \tqMeasure{\dgx}{1.3}
            \node[inner sep=0pt, text=tqcondstatefg] at (\dgx, 1.75) {\tqFigText\ttfamily \dgb};
        }
        \node[anchor=east, inner sep=1pt] at (-0.2, -0.1) {\tqFigText $\ket\psi$};
        \coordinate (dgbits) at (2.25, 1.75);
        \foreach \dgx in {0, 0.4, 0.8}{%
            \draw[line width=\circuitlinewidth, dash pattern=on 1pt off 2pt] (\dgx, 1.25) -- (\dgx, 1.6);
        }
        \begin{scope}[shift={(1.0, 2.05)}, scale=0.45]\tqLaptopFrame{1.8}\end{scope}
    \end{scope}
    \begin{scope}[shift={(8.7, 0.15)}]
        \fill[tqspreadbg, rounded corners=2pt] (-0.3, 0.17) rectangle (1.1, 2.33);
        \begin{scope}[rotate=90]\tqLines{3}{0}{2.45}{0}\tqInputState[tqcondstate]{0}{0}{2}\end{scope}
        \dgGBlock{0.55}{0}{2}{$G_1'^\dagger$}
        \dgRBlock{1.25}{0}{$R$}
        \dgGBlock{1.95}{0}{2}{$G_1'$}
        \foreach \dgx in {0, 0.4, 0.8}{\tqMeasure{\dgx}{2.55}}
        \node[anchor=west, inner sep=1pt] at (1.05, 2.55) {\tqFigText $x$};
        \node[anchor=west, inner sep=1pt] at (1.0, -0.1) {\tqFigText\color{tqcondstatefg} $\ket{\psi_y}$};
        \coordinate (dgchain) at (-0.2, -0.1);
        \begin{scope}[shift={(1.72, 0.95)}, scale=0.45]\tqQuantumComputer{1.75}{1.35}\end{scope}
    \end{scope}
    \draw[tqarrow, line width=1pt, tqcondstatefg] (dgbits) to[out=0, in=180] node[pos=0.5, right=1pt, inner sep=1pt] {\tqFigText $y$} (dgchain);
    \end{scope}
}

\newcommand{\aqRSFCircuit}[2]{%
    \begin{scope}
    \def\flatgateadvance{0.35}%
    \ifnum#1=1
        \fill[tqfreebg, rounded corners=2pt]
            (1.82, 0.08) -- (2.72, 0.08) -- (2.72, 1.82) -- (1.82, 1.82) -- (1.82, 1.475)
            -- (1.32, 1.475) -- (1.32, 1.125) -- (0.82, 1.125) -- (0.82, 0.775)
            -- (1.32, 0.775) -- (1.32, 0.425) -- (1.82, 0.425) -- cycle;
    \fi
    \begin{scope}[rotate=90]
        \ifnum#1=1
            \tqLines{6}{0}{3.95}{2}
            \tqRSF{6}{0.25}
            {\def\tqBrickworkGapAfter{2}\def\tqBrickworkGap{0.2}\tqBrickwork{6}{5}{2.1}{1}}
        \else
            \tqLines{4}{0}{3.95}{0}
            \begin{scope}[shift={(0,-2)}]\tqLines{2}{0}{3.95}{2}\end{scope}
            \tqInputState[#2]{0}{0}{3}
            \foreach \aqj/\aqq in {0/4, 1/3, 2/2, 2/4, 3/3, 4/4}{%
                \tqMGate{0.25+\aqj*\flatgateadvance}{\aqq}%
            }
            \foreach \aqt in {1,...,5}{%
                \foreach \aql in {1,...,5}{%
                    \pgfmathtruncatemacro\aqpar{mod(\aqt+\aql,2)}%
                    \pgfmathtruncatemacro\aqskip{(\aqt==1)*(\aql==1)}%
                    \ifnum\aqpar=0 \ifnum\aqskip=0
                        \pgfmathsetmacro\aqx{2.1+(\aqt-1)*\flatgateadvance+(\aqt>2)*0.2}%
                        \pgfmathtruncatemacro\aqq{\aql-1}%
                        \ifnum\aql=1 \tqRGate{\aqx}{\aqq}\else \tqMGate{\aqx}{\aqq}\fi
                    \fi\fi
                }%
            }
        \fi
    \end{scope}
    \ifnum#1=1
        \draw[line width=1pt, draw=#2fg, rounded corners=2.5pt]
            (0.75, -0.36) -- (1.74, -0.36) -- (1.74, 0.425) -- (1.24, 0.425) -- (1.24, 0.775)
            -- (0.74, 0.775) -- (0.74, 2.275) -- (-0.24, 2.275) -- (-0.24, -0.36) -- cycle;
    \fi
    \end{scope}
}

\tikzset{
    aqedge/.style={line width=1.4pt, black!75},
    aqleaf/.style={tqleaf, minimum size=5pt},
}

\newcommand{\drawAlgorithmTwoFigure}{%
    \tqStepBox{(0, 4.9)}{(4.29, 8.0)}
    \tqStepBox{(6.86, 3.3)}{(10.98, 8.0)}
    \tqStepBox{(0, 0)}{(4.29, 4.7)}
    \tqStepBox{(6.86, 0)}{(10.98, 3.1)}
    \draw[tqflowsmall] (4.31, 6.45) -- (6.84, 6.45);
    \node[anchor=south, inner sep=1pt] at (5.575, 6.75) {\tqFigText $\ket\psi$ in RSF};
    \foreach \aqk in {2, 1, -1, -2}{%
        \draw[tqbranch] (6.84, 4.0) -- (5.6, {4.0+0.3*\aqk}) node[tqleaf] {};
    }
    \draw[tqflowsmall] (6.84, 4.0) -- (4.31, 4.0);
    \node[anchor=south, inner sep=1pt] at (5.59, 4.76) {\tqFigText draw $l \sim \tfrac{\abs{c_l}}{\norm{c}_1}$};
    \draw[tqflowsmall] (4.31, 1.55) -- (6.84, 1.55);
    \node[anchor=south, inner sep=1pt] at (5.575, 1.85) {\tqFigText absorb layers};
    \node[anchor=north west, inner sep=0pt] at (0.14, 7.86) {\tqFigText (a)};
    \begin{scope}[shift={(1.755, 5.32)}, scale=0.88]
        \aqPlainCircuit
        \node[anchor=east, inner sep=1pt] at (-0.25, -0.17) {\tqFigText $\ket\psi$};
        \node[anchor=east, inner sep=1pt] at (-0.27, 0.5) {\tqFigText $\textcolor{mgcolorfg}{G}\,\textcolor{othergatecolorfg}{R(\alpha_1)}$};
        \draw[tqbrace] (-0.1, 2.2) -- node[midway, above=3pt] {\tqFigText $n$} (2.6, 2.2);
    \end{scope}
    \node[anchor=north west, inner sep=0pt] at (7.0, 7.86) {\tqFigText (b)};
    \begin{scope}[shift={(7.906, 4.36)}, scale=0.88]
        \aqRSFCircuit{1}{othergatecolor}
        \node[anchor=east, inner sep=1pt] at (-0.32, 0.9) {\tqFigText $\textcolor{othergatecolorfg}{\ket\mu}$};
        \node[anchor=west, inner sep=1pt] at (2.8, 0.95) {\tqFigText $U'$};
    \end{scope}
    \node[anchor=north west, inner sep=1pt] at (7.12, 3.89) {\tqFigText $\textcolor{othergatecolorfg}{\ketbra{\mu}} = \sum_l c_l\, \textcolor{tqcondstatefg}{\ketbra{h_l}}$};
    \node[anchor=north west, inner sep=0pt] at (0.14, 4.56) {\tqFigText (c)};
    \begin{scope}[shift={(1.755, 1.0)}, scale=0.88]
        \aqRSFCircuit{0}{tqcondstate}
        \node[anchor=north] at (0.75, -0.3) {\tqFigText $\textcolor{tqcondstatefg}{\ket{h_l}}$};
        \draw[tqbrace] (-0.42, -0.3) -- node[midway, left=4pt, inner sep=1pt] {\tqFigText $\ket{g_l}$} (-0.42, 2.62);
    \end{scope}
    \node[anchor=north west, inner sep=0pt] at (7.0, 2.96) {\tqFigText (d)};
    \begin{scope}[shift={(7.906, 1.1)}, scale=0.88]
        \aqRemainingCircuit
        \node[anchor=north] at (1.25, -0.3) {\tqFigText $\ket{g_l}$};
        \draw[tqbrace] (-0.1, 1.32) -- node[midway, above=3pt] {\tqFigText $n-2$} (1.6, 1.32);
    \end{scope}

    \begin{scope}[scale=0.9]
    \begin{scope}[shift={(0, -4.6)}]
    \tqStepBox{(0, 0)}{(12.2, 4.4)}
    \node[anchor=north west, inner sep=0pt] at (0.14, 4.26) {\tqFigText (e)};
    \def\aqy{2.5}%
    \aqNode{7}{(1.4, \aqy)}
    \node[anchor=north] at (1.4, \aqy-0.78) {\tqFigText $\ket\psi$};
    \foreach \aqk in {1, 0, -1, -2}{%
        \draw[tqbranch] (2.6, \aqy) -- ($(2.6, \aqy)!0.72!(3.55, {\aqy+0.45*\aqk})$) node[aqleaf] {};
    }
    \draw[aqedge] (2.6, \aqy) -- node[pos=0.5, above left=0pt, inner sep=1pt] {\tqFigText $l_1$} (3.55, \aqy+0.9);
    \aqNode{5}{(4.76, \aqy+0.9)}
    \node[anchor=north] at (4.76, \aqy+0.32) {\tqFigText $\ket{g_{l_1}}$};
    \foreach \aqk in {2, 1, 0, -1}{%
        \draw[tqbranch] (5.95, \aqy+0.9) -- ($(5.95, \aqy+0.9)!0.72!(6.9, {\aqy+0.9+0.45*\aqk})$) node[aqleaf] {};
    }
    \draw[aqedge] (5.95, \aqy+0.9) -- node[pos=0.5, below left=0pt, inner sep=1pt] {\tqFigText $l_2$} (6.9, \aqy);
    \aqNode{3}{(8.11, \aqy)}
    \node[anchor=north] at (8.11, \aqy-0.44) {\tqFigText $\ket{g_{l_1 l_2}}$};
    \draw[tqbrace] (9.25, 1.05) -- (0.25, 1.05);
    \begin{scope}[shift={(2.3, 0.14)}, scale=0.5]\tqLaptopFrame{1.8}\end{scope}
    \node[anchor=west] at (2.95, 0.45) {\tqFigText classical: draw $l_i$, update $w$};
    \draw[tqarrow, line width=1pt] (9.4, \aqy) -- (10.3, \aqy);
    \node[anchor=south] at (10.95, \aqy+0.55) {\tqFigText Alg.~1};
    \begin{scope}[shift={(10.95, \aqy-0.42)}, scale=0.7]\tqQuantumComputer{1.75}{1.35}\end{scope}
    \node[anchor=north] at (10.95, \aqy-0.47) {\tqFigText $n'$ qubits};
    \draw[tqarrow, line width=1pt] (10.95, \aqy-1.1) -- (10.95, \aqy-1.52);
    \node[anchor=north] at (10.95, \aqy-1.56) {\tqFigText $Y = w\, f(z)$};
    \end{scope}
    \end{scope}
}

\def\olSp{0.28}
\def\olObs{0.32}
\def\olObsH{0.13}
\newcommand{\olSetup}{%
    \def\circuitlinespacing{\olSp}\def\flatgatesize{0.11}%
    \def\circuitlinewidth{0.8pt}\def\circuitRoundedCorners{1pt}%
    \def\circuitMultiGateHeight{\circuitlinespacing*0.26}%
    \def\tqStateWidth{0.8pt}\def\tqStateRadius{0.065}\def\tqStateOffset{0.18}%
}
\newcommand{\olObservable}[2]{%
    \draw[line width=0.8pt, fill=white, rounded corners=1pt]
        ({(#1-0.3)*\olSp}, {#2-\olObsH}) rectangle ({(#1+1.3)*\olSp}, {#2+\olObsH});
    \node[anchor=west, inner sep=2pt] at ({(#1+1.3)*\olSp}, {#2}) {\tqFigText $O'$};
}
\tikzset{
    oltime/.style={line width=0.5pt, black!55, densely dashed},
}

\def\olAdv{0.38}
\def\olY{0.36}
\newcommand{\olSetR}[2]{\expandafter\gdef\csname olR-#1-#2\endcsname{}}
\olSetR{1}{5}\olSetR{2}{6}
\olSetR{1}{11}\olSetR{3}{9}\olSetR{4}{6}
\olSetR{3}{1}\olSetR{2}{12}\olSetR{5}{11}
\newcommand{\olConeLeft}{({(1.5-0.35)*\olSp}, {\olY-0.35*\olAdv}) -- ({(1.5+4.45)*\olSp}, {\olY+4.45*\olAdv})}
\newcommand{\olConeRight}{({(11.5+0.35)*\olSp}, {\olY-0.35*\olAdv}) -- ({(11.5-4.45)*\olSp}, {\olY+4.45*\olAdv})}

\def\olWinA{2}
\def\olWinB{8}

\newcommand{\olCircuit}[2]{%
    \begin{scope}
    \olSetup\def\flatgateadvance{\olAdv}%
    \pgfmathsetmacro\olTop{\olY+4*\olAdv+\olObs}%
    #2
    \begin{scope}[rotate=90]
        \ifcase#1
            \foreach \olp in {0,...,13}{%
                \pgfmathsetmacro\olend{\olY+(4.5-(\olp<2))*\olAdv}%
                \draw[tqoutsideline] (-\tqStateOffset, {-\olp*\olSp}) -- (\olend, {-\olp*\olSp});
            }
            \def\olfirst{2}\def\ollast{11}%
        \or \let\olfirst\olWinA\let\ollast\olWinB
        \or \let\olfirst\olWinA\let\ollast\olWinB
        \or \def\olfirst{5}\def\ollast{11}%
        \fi
        \foreach \olp in {\olfirst,...,\ollast}{%
            \pgfmathtruncatemacro\olwin{(#1==1)+(#1==2)}%
            \ifnum\olwin=1
                \pgfmathsetmacro\olend{\olY+2.75*\olAdv+0.05}%
            \else
                \pgfmathtruncatemacro\olj{min(min(\olp-1,12-\olp),5)}%
                \ifnum\olj=5 \let\olend\olTop\else \pgfmathsetmacro\olend{\olY+(\olj-1)*\olAdv}\fi
            \fi
            \pgfmathtruncatemacro\olfaint{(#1==2)*(\olp<5)}%
            \ifnum\olfaint=1
                \draw[tqoutsideline] (-\tqStateOffset, {-\olp*\olSp}) -- (\olend, {-\olp*\olSp});
            \else
                \circuitQubitLine{-\tqStateOffset}{\olend}{-\olp}
            \fi
        }
        \ifcase#1 \tqInputState{0}{0}{13}%
        \or \tqInputStateGap{0}{\olWinA-1.2}{\olWinA}\tqInputStateGap{0}{\olWinB}{\olWinB+1.2}%
            \tqInputState{0}{\olWinA}{\olWinB}%
        \or \begin{scope}[opacity=0.3]
                \tqInputStateGap[tqcondstate]{0}{\olWinA-1.2}{\olWinA}%
                \tqInputState[tqcondstate]{0}{\olWinA}{4}
                \draw[line width=\tqStateWidth, tqcondstatefg] (-\tqStateOffset, {-4*\olSp-\tqStateRadius}) -- (-\tqStateOffset, {-5*\olSp+\tqStateRadius});
            \end{scope}
            \tqInputStateGap[tqcondstate]{0}{\olWinB}{\olWinB+1.2}%
            \tqInputState[tqcondstate]{0}{5}{\olWinB}%
        \or \tqInputState[tqcondstate]{0}{5}{11}%
        \fi
        \foreach \olt in {1,...,5}{%
            \foreach \oll in {1,...,13}{%
                \pgfmathtruncatemacro\olpar{mod(\olt+\oll,2)}%
                \ifnum\olpar=0
                    \pgfmathsetmacro\olx{\olY+(\olt-1)*\olAdv}%
                    \pgfmathtruncatemacro\olq{\oll-1}%
                    \pgfmathtruncatemacro\olcone{(\oll>=\olt+2)*(\oll<=12-\olt)}%
                    \pgfmathtruncatemacro\oltri{(\olt<=3)*(\oll>=\olt+2)*(\oll<=8-\olt)}%
                    \ifcsname olR-\olt-\oll\endcsname \def\olres{1}\else \def\olres{0}\fi
                    \ifcase#1 \pgfmathtruncatemacro\olshow{(1+\olcone)*(1-(\olt==5)*(\oll==1))}%
                    \or \pgfmathtruncatemacro\olshow{2*\oltri}%
                    \or \def\olshow{0}%
                    \or \pgfmathtruncatemacro\olshow{2*\olcone*(1-\oltri)}%
                    \fi
                    \ifcase\olshow
                    \or \ifnum\olres=1 \tqGate{\olx}{\olq}{lightothergatecolorbg}{lightothergatecolorfg}%
                        \else \tqGate{\olx}{\olq}{lightmgcolorbg}{lightmgcolorfg}\fi
                    \or \ifnum\olres=1 \tqRGate{\olx}{\olq}\else \tqMGate{\olx}{\olq}\fi
                    \fi
                \fi
            }%
        }
    \end{scope}
    \ifnum#1=0 \draw[line width=1pt, black!75, line cap=round] \olConeLeft \olConeRight;\fi
    \pgfmathtruncatemacro\olobs{(#1==0)+(#1==3)}%
    \ifnum\olobs=1 \olObservable{6}{\olTop}\fi
    \end{scope}
}

\def\oltStep{0.55}
\def\oltHalf{0.1}
\def\oltY{0.4}
\def\oltN{10}
\def\oltT{4}
\def\oltTm{2}
\def\oltB{6}
\def\oltL{2}
\def\oltGap{1.0}
\def\oltSplit{0.15}

\newcommand{\oltStepGates}[5]{%
    \pgfmathtruncatemacro\olfirst{max(#3,#2)}%
    \pgfmathtruncatemacro\ollast{\oltN-#2}%
    \foreach \olj in {\olfirst,...,\ollast}{%
        \pgfmathsetmacro\olx{(#1)+(#5)*(2*mod(\olj,2)-1)*\oltHalf}%
        \pgfmathtruncatemacro\olq{\olj-1}%
        \pgfmathtruncatemacro\olres{max(1-#4,\olj<=\oltB-#2+1)}%
        \ifnum\olres=1 \tqRGate{\olx}{\olq}\else \tqMGate{\olx}{\olq}\fi
    }%
}
\newcommand{\oltLineEnd}[2]{%
    \pgfmathtruncatemacro\olka{min(#1-1,\oltN-#1+1,\oltT)*(#1-1>=#2)}%
    \pgfmathtruncatemacro\olkb{min(#1,\oltN-#1,\oltT)*(#1>=#2)}%
    \pgfmathsetmacro\olend{max(
        (\olka>0)*((\olka-1)*\oltStep+(\olka>\oltTm)*\oltSplit+(2*mod(#1-1,2)-1)*\oltHalf)-(\olka<1)*10,
        (\olkb>0)*((\olkb-1)*\oltStep+(\olkb>\oltTm)*\oltSplit+(2*mod(#1,2)-1)*\oltHalf)-(\olkb<1)*10)}%
}

\def\oltEdge{0.42}
\def\oltU{0.48}
\newcommand{\oltLo}{\oltY-\oltU*\oltStep}
\newcommand{\oltHi}{\oltY+(\oltTm-1+\oltU)*\oltStep}
\newcommand{\oltBaseL}{(-\oltEdge-\oltU)*\olSp}
\newcommand{\oltBaseR}{(\oltB-1+\oltEdge+\oltU)*\olSp}
\newcommand{\oltTopL}{(\oltTm-1-\oltEdge+\oltU)*\olSp}
\newcommand{\oltTopR}{(\oltB-\oltTm+\oltEdge-\oltU)*\olSp}
\newcommand{\oltTriBase}{(\oltB-\oltL-1+\oltEdge+\oltU)*\olSp}
\newcommand{\oltTriTop}{(\oltB-\oltL-\oltTm+\oltEdge-\oltU)*\olSp}
\newcommand{\oltKept}{(2-\oltEdge)*\olSp}
\newcommand{\oltTrapezoid}[2]{%
    \ifcase\numexpr2*#1+#2\relax
        ({2.5*\olSp}, {\oltLo}) -- ({\oltBaseR}, {\oltLo}) -- ({\oltTopR}, {\oltHi})
        -- ({\oltTopL}, {\oltHi}) -- ({\oltBaseL}, {\oltLo}) -- cycle
    \or ({2.5*\olSp}, {\oltLo}) -- ({\oltTopR}, {\oltLo}) -- ({\oltBaseR}, {\oltHi})
        -- ({\oltBaseL}, {\oltHi}) -- ({\oltTopL}, {\oltLo}) -- cycle
    \or ({3*\olSp}, {\oltLo}) -- ({\oltBaseR}, {\oltLo}) -- ({\oltTopR}, {\oltHi})
        -- ({\oltKept}, {\oltHi}) -- ({\oltKept}, {\oltLo}) -- cycle
    \or ({3*\olSp}, {\oltLo}) -- ({\oltTopR}, {\oltLo}) -- ({\oltBaseR}, {\oltHi})
        -- ({\oltKept}, {\oltHi}) -- ({\oltKept}, {\oltLo}) -- cycle
    \fi
}
\newcommand{\oltTriangleEdge}[1]{%
    \ifnum#1=0 ({\oltTriBase}, {\oltLo}) -- ({\oltTriTop}, {\oltHi})%
    \else ({\oltTriTop}, {\oltLo}) -- ({\oltTriBase}, {\oltHi})\fi
}
\newcommand{\oltShade}[2]{%
    \fill[tqresmarginbg, rounded corners=2pt] \oltTrapezoid{#1}{#2};
    \begin{scope}
        \clip[rounded corners=2pt] \oltTrapezoid{#1}{#2};
        \fill[tqresblockbg] (-1, {\oltLo}) -- \oltTriangleEdge{#2} -- (-1, {\oltHi}) -- cycle;
        \draw[line width=0.7pt, tqresregionfg, densely dashed] \oltTriangleEdge{#2};
    \end{scope}
    \draw[line width=0.7pt, tqresregionfg, rounded corners=2pt] \oltTrapezoid{#1}{#2};
}

\newcommand{\oltCircuit}[1]{%
    \begin{scope}
    \olSetup\def\flatgateadvance{\oltStep}%
    \ifnum#1=3 \def\olfirstq{3}\else \def\olfirstq{1}\fi
    \pgfmathsetmacro\olup{\oltTm*\oltStep+\oltGap}%
    \ifnum#1=1
        \pgfmathsetmacro\olbase{\oltY}%
    \else
        \pgfmathsetmacro\olbase{\oltY+\olup+\oltTm*\oltStep+\oltSplit}%
    \fi
    \pgfmathsetmacro\oltop{\olbase+(\oltT-1)*\oltStep+\oltSplit+\oltHalf+\olObs}%
    \pgfmathsetmacro\olstate{\oltY+\olup-\oltU*\oltStep-0.36}%
    \ifcase#1
    \or \oltShade{0}{0}
    \or \draw[tqapproxbox] (-0.42, {\oltLo+\olup-0.1}) rectangle ({9*\olSp+0.26}, {\oltHi+\olup+\oltTm*\oltStep+\oltSplit+0.1});
        \oltShade{0}{0}
        \begin{scope}[shift={(0, \olup)}]\oltShade{0}{1}\end{scope}
        \begin{scope}[shift={(0, {\olup+\oltTm*\oltStep+\oltSplit})}]\oltShade{0}{0}\end{scope}
    \or \draw[tqapproxbox] ({2*\olSp-0.42}, {\oltLo+\olup-0.1}) rectangle ({9*\olSp+0.26}, {\oltHi+\olup+\oltTm*\oltStep+\oltSplit+0.1});
        \begin{scope}[shift={(0, \olup)}]\oltShade{1}{1}\end{scope}
        \begin{scope}[shift={(0, {\olup+\oltTm*\oltStep+\oltSplit})}]\oltShade{1}{0}\end{scope}
    \fi
    \begin{scope}[rotate=90]
        \foreach \olp in {\olfirstq,...,\oltN}{%
            \pgfmathtruncatemacro\olq{\olp-1}%
            \pgfmathtruncatemacro\olobs{(2*\olp==\oltN)+(2*\olp==\oltN+2)}%
            \ifnum\olobs=1
                \let\olend\oltop
            \else
                \oltLineEnd{\olp}{\olfirstq}%
                \pgfmathsetmacro\olend{\olbase+\olend}%
            \fi
            \ifnum#1=3
                \circuitQubitLine{\olstate}{\olend}{-\olq}
            \else
                \circuitQubitLine{-\tqStateOffset}{\olend}{-\olq}
            \fi
        }
        \ifnum#1=3
            \begin{scope}[opacity=0.3]
                \tqInputState[tqcondstate]{\olstate+\tqStateOffset}{0}{1}
                \draw[line width=\tqStateWidth, tqcondstatefg] (\olstate, {-\olSp-\tqStateRadius}) -- (\olstate, {-2*\olSp+\tqStateRadius});
            \end{scope}
            \tqInputState[tqcondstate]{\olstate+\tqStateOffset}{2}{9}
        \else
            \tqInputState{0}{0}{9}
        \fi
        \ifnum#1=2
            \foreach \olk in {1,...,\oltTm}{%
                \oltStepGates{\oltY+(\olk-1)*\oltStep}{\olk}{1}{1}{1}
            }
        \fi
        \ifnum#1>1
            \foreach \olk in {1,...,\oltTm}{%
                \oltStepGates{\oltY+\olup+(\oltTm-\olk)*\oltStep}{\olk}{\olfirstq}{1}{-1}
            }
        \fi
        \foreach \olk in {1,...,\oltT}{%
            \oltStepGates{\olbase+(\olk-1)*\oltStep+(\olk>\oltTm)*\oltSplit}{\olk}{\olfirstq}{0}{1}
        }
    \end{scope}
    \olObservable{4}{\oltop}
    \end{scope}
}
\NewDocumentCommand{\oltBlockBrace}{s O{0} m m m m}{%
    \IfBooleanTF{#1}{%
        \draw[tqbrace, decoration={mirror}] ({9*\olSp+0.36}, {\oltY+(#3-1-\oltU)*\oltStep+#5*\oltGap+#2+0.02})
            -- node[midway, right=5pt, inner sep=1pt] {\tqFigText #6} ({9*\olSp+0.36}, {\oltY+(#4-1+\oltU)*\oltStep+#5*\oltGap+#2-0.02});
    }{%
        \draw[tqbrace] (-0.56, {\oltY+(#3-1-\oltU)*\oltStep+#5*\oltGap+#2+0.02})
            -- node[midway, left=5pt, inner sep=1pt] {\tqFigText #6} (-0.56, {\oltY+(#4-1+\oltU)*\oltStep+#5*\oltGap+#2-0.02});
    }%
}
\newcommand{\oltLegendGate}[2]{%
    \begin{scope}[shift={#1}]
        \olSetup
        \begin{scope}[rotate=90]
            \ifnum#2=1 \tqRGate{0}{0}\else \tqMGate{0}{0}\fi
        \end{scope}
    \end{scope}
}

\newcommand{\drawLocalObservableFigure}{%
    \olPanel{0}{\olRowHi}{4.3}{\olTopY}{a}
    \olPanel{0}{\olBot}{7.09}{\olRowLo}{b}
    \olPanel{4.54}{\olRowHi}{7.09}{\olTopY}{c}
    \olPanel{7.33}{\olBot}{22.5}{\olTopY}{d}
    \draw[tqflowsmall] (1.59, {\olRowHi-0.02}) -- (1.59, {\olRowLo+0.02});
    \draw[tqflowsmall] (5.9, {\olRowLo+0.02}) -- (5.9, {\olRowHi-0.02});
    \begin{scope}[shift={(0.33, {\olRowHi+0.9})}]
        \olCircuit{0}{\fill[tqresblockbg, rounded corners=2pt] \olTriangle;}
        \node[anchor=north, inner sep=1pt] at ({10*\olSp}, -0.36) {\tqFigText $\ket\psi$};
        \draw[tqbrace] ({7.1*\olSp}, -0.27) -- node[midway, below=3pt] {\tqFigText $2m$} ({1.9*\olSp}, -0.27);
    \end{scope}
    \begin{scope}[shift={(0.33, 0.5)}]
        \olCircuit{1}{\fill[tqresblockbg, rounded corners=2pt] \olTriangle;}
        \node[anchor=east, inner sep=2pt, fill=tqresblockbg, rounded corners=2pt] at ({1.6*\olSp}, {\olY+0.9*\olAdv}) {\tqFigText $U_\Delta$};
        \olWindowBraces
    \end{scope}
    \begin{scope}[shift={(4.16, 0.5)}]
        \olCircuit{2}{\fill[tqresmarginbg, rounded corners=2pt] \olTriangle;
            \draw[line width=0.7pt, tqresregionfg, densely dashed, rounded corners=2pt] \olTriangle;}
        \olWindowBraces
    \end{scope}
    \foreach \olk in {-2, -1, 1, 2}{%
        \draw[tqbranch] (3.2, 1.45) -- (3.7, {1.45+0.19*\olk}) node[tqleaf] {};
    }
    \draw[tqsample] (3.2, 1.45) -- (4.3, 1.45);
    \node[anchor=north, inner sep=0pt] at (3.66, 0.98) {\tqFigText $l \sim \tfrac{\abs{c_l}}{\norm{c}_1}$};
    \node[anchor=base, inner sep=0pt] at (1.73, -0.8) {\tqFigText $U_\Delta|\psi\rangle\!\langle\psi|U_\Delta^\dagger$};
    \node[anchor=base, inner sep=0pt] at (3.72, -0.8) {\tqFigText $= \sum_l c_l$};
    \node[anchor=base, inner sep=0pt] at (5.56, -0.8) {\tqFigText $\textcolor{tqcondstatefg}{|g_l\rangle\!\langle g_l|}$};
    \begin{scope}[shift={(3.72, {\olRowHi+0.9})}]
        \olCircuit{3}{}
        \draw[tqbrace] ({11.1*\olSp}, -0.27) -- node[midway, below=3pt] {\tqFigText $n'$} ({4.9*\olSp}, -0.27);
        \node[anchor=west, inner sep=1pt] at ({9.6*\olSp}, {\olY+1.9*\olAdv}) {\tqFigText $U'_\text{L}$};
    \end{scope}
    \begin{scope}[shift={(6.63, 4.93)}, scale=0.4]\tqQuantumComputer{1.75}{1.35}\end{scope}
    \begin{scope}[shift={(0, -0.3)}]
    \pgfmathsetmacro\olfirstup{2*\oltTm*\oltStep+\oltGap+\oltSplit}
    \pgfmathsetmacro\olmid{\oltY+\oltTm*\oltStep+\oltGap+(\oltTm-0.5)*\oltStep+0.5*\oltSplit}
    \pgfmathsetmacro\olstate{\oltY+\oltTm*\oltStep+\oltGap-\oltU*\oltStep-0.36}
    \pgfmathsetmacro\ollow{\oltY+(\oltTm-1)*\oltStep+\oltHalf+0.15}
    \begin{scope}[shift={(8.95, \olfirstup)}]
        \oltCircuit{1}
        \draw[tqbrace] ({3.1*\olSp}, -0.27) -- ({-0.1*\olSp}, -0.27);
        \draw[tqbrace] ({5.1*\olSp}, -0.27) -- ({3.9*\olSp}, -0.27);
        \node[anchor=base, inner sep=0pt] at ({1.5*\olSp}, -0.83) {\tqFigText $2m$};
        \node[anchor=base, inner sep=0pt] at ({4.5*\olSp}, -0.83) {\tqFigText $\ell$};
        \node[anchor=base, inner sep=0pt] at ({8*\olSp}, -0.83) {\tqFigText $\ket\psi$};
        \draw[oltime] (-0.5, {\oltY+(\oltTm-0.5)*\oltStep+0.5*\oltSplit}) -- ({9*\olSp+0.2}, {\oltY+(\oltTm-0.5)*\oltStep+0.5*\oltSplit});
        \node[anchor=east, inner sep=1pt] at (-0.74, {\oltY+(\oltTm-0.5)*\oltStep+0.5*\oltSplit}) {\tqFigText $t_m$};
        \oltBlockBrace{1}{2}{0}{$U_1$}
        \oltBlockBrace[\oltSplit]{3}{4}{0}{$U_2$}
    \end{scope}
    \oltLegendGate{(7.95, 0.3)}{1}
    \node[anchor=west, inner sep=0pt] at (8.42, 0.3) {\tqFigText $e^{-\mathrm{i} h_{j,j+1}\delta t}$};
    \oltLegendGate{(7.95, -0.2)}{0}
    \node[anchor=west, inner sep=0pt] at (8.42, -0.2) {\tqFigText $e^{-\mathrm{i} h^{(0)}_{j,j+1}\delta t}$};
    \node at (12.3, {\olfirstup+\oltY+(\oltTm-0.5)*\oltStep+0.5*\oltSplit}) {\Large $=$};
    \draw[tqclassbox] (12.78, -0.5) rectangle (18.02, {\ollow+0.12});
    \begin{scope}[shift={(14.35, 0)}]
        \oltCircuit{2}
        \node[anchor=west, inner sep=1pt] at ({9*\olSp+0.12}, -0.2) {\tqFigText $\ket\psi$};
        \oltBlockBrace{1}{2}{0}{$U_\text{T}$}
        \oltBlockBrace{3}{4}{1}{$U_\text{T}^\dagger$}
        \oltBlockBrace[\oltSplit]{5}{6}{1}{$U_1$}
        \oltBlockBrace[2*\oltSplit]{7}{8}{1}{$U_2$}
    \end{scope}
    \begin{scope}[shift={(17.47, 0.3)}, scale=0.42]\tqLaptopFrame{1.8}\end{scope}
    \node[anchor=base west, inner sep=0pt] at (12.95, -0.3) {\tqFigText cf.~(b)};
    \node at (17.8, {\olmid+0.08}) {\Large $\approx$};
    \node at (17.8, {\olmid-0.38}) {\tqFigText $\epsilon_\text{edge}$};
    \foreach \olk in {-2, -1, 1, 2}{%
        \draw[tqbranch] (18.04, 0.55) -- (18.36, {0.55+0.16*\olk}) node[tqleaf] {};
    }
    \draw[tqsample, rounded corners=4pt] (18.04, 0.55) -- ({18.2+1.5*\olSp}, 0.55) -- ({18.2+1.5*\olSp}, {\olstate-0.12});
    \node[anchor=base west, inner sep=0pt] at (18.85, 0.4) {\tqFigText $U_\text{T}|\psi\rangle\!\langle\psi|U_\text{T}^\dagger$};
    \node[anchor=base west, inner sep=0pt] at (18.85, -0.05) {\tqFigText $= \sum_l c_l\,\textcolor{tqcondstatefg}{|g_l\rangle\!\langle g_l|}$};
    \begin{scope}[shift={(18.2, 0)}]
        \oltCircuit{3}
        \oltBlockBrace*{3}{4}{1}{$U_\text{T}^{(A)\dagger}$}
        \oltBlockBrace*[\oltSplit]{5}{6}{1}{$U_1^{(A)}$}
        \oltBlockBrace*[2*\oltSplit]{7}{8}{1}{$U_2$}
        \node[anchor=east, inner sep=1pt] at (-0.12, \olstate) {\tqFigText $\textcolor{tqcondstatefg}{\ket{g_l}}$};
        \draw[tqbrace] ({1.1*\olSp}, {\olstate-0.09}) -- ({-0.1*\olSp}, {\olstate-0.09});
        \draw[tqbrace] ({9.1*\olSp}, {\olstate-0.09}) -- ({1.9*\olSp}, {\olstate-0.09});
        \node[anchor=base, inner sep=0pt] at ({0.5*\olSp}, {\olstate-0.56}) {\tqFigText $m$};
        \node[anchor=base, inner sep=0pt] at ({5.5*\olSp}, {\olstate-0.56}) {\tqFigText $n'$};
    \end{scope}
    \begin{scope}[shift={(21.5, 1.28)}, scale=0.58]\tqQuantumComputer{1.75}{1.35}\end{scope}
    \end{scope}
}

\NewDocumentCommand{\teImpBox}{o m m m m}{%
    \IfValueTF{#1}%
        {\tqImpBox[\hspace{4pt}#1]{#2}{#3}{#4}{#4+1}{#5}{1.0}}%
        {\tqImpBox{#2}{#3}{#4}{#4+1}{#5}{1.0}}%
}

\def\tew{1.03}
\newcommand{\teFanBox}[3]{%
    \ifnum#1=0 \def\tex{1.85}\def\tel{4}\else \def\tex{1.05}\def\tel{2}\fi
    \pgfmathsetmacro\telo{min(#2,#3)}\pgfmathsetmacro\tehi{max(#2,#3)}%
    \tqEvoBox{-0.25}{\telo}{\tex}{\tehi}{%
        \foreach \tek in {8,...,1}{%
            \pgfmathsetmacro\tef{0.75+0.75*\tek/8}%
            \fill[tqspreadbg, fill opacity=0.22] (-0.25, #2) -- (0.4, #2) -- (\tef, #3) -- (-0.25, #3) -- cycle;
            \pgfmathparse{#1==1 && \tef>\tew}%
            \ifnum\pgfmathresult=1
                \fill[tqspreadbg, fill opacity=0.22] (\tew, {#2+(#3-#2)*(\tew-0.4)/(\tef-0.4)}) -- (\tew, #3) -- ({2*\tew-\tef}, #3) -- cycle;
            \fi
        }%
        \fill[tqspreadbg] (-0.25, #2) -- (0.4, #2) -- (0.75, #3) -- (-0.25, #3) -- cycle;
        \tqFaintSiteLines{0}{\tel}{\telo}{\tehi}
        \draw[othergatecolorfg, line width=0.8pt] (0.4, #2) -- (0.75, #3);
    }%
}

\newcommand{\drawTruncatedEvolutionFigure}{%
    \begin{scope}[shift={(0, 4.1)}]
        \tqStepBox{(0, -0.5)}{(10.98, 4.8)}
        \node[anchor=north west, inner sep=0pt] at (0.14, 4.66) {\tqFigText (a)};
        \begin{scope}[shift={(1.2, 0)}]\teUnitariesPanel\end{scope}
    \end{scope}
    \begin{scope}
        \tqStepBox{(0, -0.9)}{(5.43, 3.4)}
        \node[anchor=north west, inner sep=0pt] at (0.14, 3.26) {\tqFigText (b)};
        \begin{scope}[shift={(0.7, -0.1)}]\teErrorPanel\end{scope}
    \end{scope}
    \begin{scope}[shift={(5.63, 0)}]
        \tqStepBox{(0, -0.9)}{(5.35, 3.4)}
        \node[anchor=north west, inner sep=0pt] at (0.14, 3.26) {\tqFigText (c)};
        \begin{scope}[shift={(0.9, 0.08)}]\teAlgorithmPanel\end{scope}
    \end{scope}
}

\newcommand{\drawLightConeProtocolFigure}{%
    \begin{scope}[shift={(0, 7.7)}]
        \tqStepBox{(0, -1.6)}{(10.98, 3.9)}
        \node[anchor=north west, inner sep=0pt] at (0.14, 3.76) {\tqFigText (a)};
        \begin{scope}[shift={(1.7, 0.08)}]\lpRegionsPanel\end{scope}
    \end{scope}
    \begin{scope}
        \tqStepBox{(0, -0.9)}{(10.98, 5.9)}
        \node[anchor=north west, inner sep=0pt] at (0.14, 5.76) {\tqFigText (b)};
        \begin{scope}[shift={(1.7, 0)}]\lpProtocolPanel\end{scope}
    \end{scope}
}

\NewDocumentCommand{\ttImpBox}{o m m m m m}{%
    \tqImpHalo{-0.25}{#2}{#3}{#4}%
    \IfValueTF{#1}%
        {\tqImpBox[#1]{-0.25}{#2}{#3}{#4}{#5}{#6}}%
        {\tqImpBox{-0.25}{#2}{#3}{#4}{#5}{#6}}%
}

\makeatletter
\providecommand{\ttTruncFigRef}{%
    \@ifundefined{hyperref}{Fig.~\ref{fig:truncated_evolution}}%
        {\hyperref[fig:truncated_evolution]{Fig.~\ref*{fig:truncated_evolution}}}%
}
\makeatother

\newcommand{\drawTradingEarlyTimeFigure}{%
    \def\tqSiteSpacing{0.4}%
    \tqStepBox{(-1.12, -0.55)}{(9.86, 3.16)}
    \draw[tqbrace] (-0.42, 0.27) -- node[midway, left=4pt, inner sep=1pt] {\tqFigText $t_1$} (-0.42, 1.23);
    \draw[tqbrace] (-0.42, 1.67) -- node[midway, left=4pt, inner sep=1pt] {\tqFigText $t_2$} (-0.42, 2.63);
    \tqSiteLines{0}{4}{2.85}
    \ttImpBox[\hspace{4pt}$e^{-\mathrm{i}Ht}$]{1.85}{0.25}{2.65}{4}{1.6}
    \tqImpSites{4}
    \node[anchor=west, inner sep=1pt] at (1.84, -0.05) {\tqFigText $\ket{\psi(0)}$};
    \node at (2.49, 1.55) {$\approx$};
    \node at (2.49, 1.15) {\tqFigText $\epsilon$};
    \draw[tqclassbox] (3.08, -0.32) rectangle (6.53, 1.36);
    \draw[tqapproxbox] (3.03, 1.47) rectangle (5.57, 2.93);
    \begin{scope}[shift={(3.5, 0)}]
        \tqSiteLines{0}{4}{2.85}
        \ttProductFormula
        \ttImpBox[\hspace{2pt}$e^{-\mathrm{i}Ht_2}$]{1.85}{1.65}{2.65}{4}{1.0}
        \tqImpSites{4}
        \node[anchor=west, inner sep=1pt] at (1.84, -0.05) {\tqFigText $\ket{\psi(0)}$};
    \end{scope}
    \begin{scope}[shift={(5.9, 0.42)}, scale=0.45]\tqLaptopFrame{1.8}\end{scope}
    \node at (6.25, 2.45) {$\approx$};
    \node at (6.25, 2.08) {\tqFigText $\epsilon$};
    \node at (6.25, 1.72) {\tqFigText \ttTruncFigRef};
    \foreach \ttk in {-2, -1, 1, 2}{%
        \draw[tqbranch] (6.55, 0.52) -- (6.89, {0.52+0.15*\ttk}) node[tqleaf] {};
    }
    \draw[tqsample, rounded corners=4pt] (6.55, 0.52) -- (7.8, 0.52) -- (7.8, 1.1);
    \node[anchor=west, inner sep=1pt, text=tqcondstatefg] at (7.92, 0.78) {\tqFigText $\ket{g}$};
    \node[anchor=west, inner sep=1pt] at (6.7, -0.13) {\tqFigText statistical error $\epsilon$};
    \draw[tqapproxbox] (6.93, 1.47) rectangle (8.67, 2.93);
    \begin{scope}[shift={(7.4, 1.25)}]
        \tqSiteLines{0}{2}{1.6}
        \ttImpBox{1.05}{0.4}{1.4}{2}{1.0}
        \tqImpSites{2}
        \node[anchor=west, inner sep=1pt, text=tqcondstatefg] at (0.96, -0.03) {\tqFigText $\ket{\psi_y'}$};
    \end{scope}
    \begin{scope}[shift={(9.25, 1.85)}, scale=0.45]\tqQuantumComputer{1.75}{1.35}\end{scope}
}

\newcommand{\drawRSFFigure}{%
    \node[anchor=north west, inner sep=0pt] at (0, 4.75) {\tqFigText (a)};
    \begin{scope}[shift={(1.35, 0.35)}]
        \rsfMaximalCircuit
        \node[anchor=east, inner sep=1pt] at (-0.25, -0.17) {\tqFigText $\ket{b}$};
        \node[anchor=east, inner sep=1pt] at (-0.16, 0.27) {\tqFigText $U_{12}$};
        \node[anchor=east, inner sep=1pt] (rsfB) at (-0.3, 0.72) {\tqFigText $U_{23}$};
        \draw[line width=0.5pt] (rsfB.east) -- (0.39, 0.62);
        \node[anchor=north, inner sep=1pt] (rsfC) at (1.25, -0.38) {\tqFigText $U_{34}$};
        \draw[line width=0.5pt] (rsfC.north) -- (1.25, 0.17);
        \node[anchor=west, inner sep=1pt] at (3.8, 1.3) {\tqFigText $\textcolor{mgcolorfg}{U'}$};
        \draw[tqbrace] (-0.1, 2.85) -- node[midway, above=3pt] {\tqFigText $n$} (3.6, 2.85);
    \end{scope}
    \node[anchor=north west, inner sep=0pt] at (6.0, 4.75) {\tqFigText (b)};
    \begin{scope}[shift={(7.3, 0.35)}]
        \rsfDopedCircuit{2}
        \node[anchor=east, inner sep=1pt] at (-0.25, -0.17) {\tqFigText $\ket\psi$};
        \draw[tqbrace] (-0.1, 4.2) -- node[midway, above=3pt] {\tqFigText $n$} (2.6, 4.2);
        \draw[tqbrace] (2.85, 4.0) -- node[midway, right=4pt] {\tqFigText $d$} (2.85, 0.1);
    \end{scope}
}

\newcommand{\rsfmMark}[2]{%
    \fill[tqgaussblockbg, rounded corners=2pt]
        ({0.5*(#2)-0.19}, {#1-0.16}) rectangle ({0.5*(#2)+0.69}, {#1+0.16});
}
\newcommand{\rsfmSwap}[2]{%
    \draw[line width=0.6pt, draw=mgcolorfg, fill=tqgaussblockbg, rounded corners=1.5pt]
        ({0.5*(#2)-0.1}, {#1-0.15}) rectangle ({0.5*(#2)+0.6}, {#1+0.15});
    \draw[line width=\circuitlinewidth] ({0.5*(#2)}, {#1-0.15}) -- ({0.5*(#2)+0.5}, {#1+0.15});
    \draw[line width=\circuitlinewidth] ({0.5*(#2)+0.5}, {#1-0.15}) -- ({0.5*(#2)}, {#1+0.15});
}

\newcommand{\rsfmPanel}[1]{%
    \begin{scope}
    \def\flatgateadvance{0.35}%
    \ifnum#1=2 \rsfmMark{0.25}{0}\fi
    \ifnum#1=3 \foreach \rsfq in {1,2,3}{\rsfmMark{0.25+\rsfq*\flatgateadvance}{\rsfq}}\fi
    \begin{scope}[rotate=90]
        \ifnum#1<3
            \tqLines{5}{0}{2.4}{2}
            \tqRSF{5}{0.25}
        \else
            \ifnum#1=5 \else
                \tqLines{1}{0}{2.4}{0}
                \tqInputState[tqcondstate]{0}{0}{0}
            \fi
            \begin{scope}[shift={(0,-0.5)}]\tqLines{4}{0}{2.4}{2}\end{scope}
        \fi
        \ifnum#1=3
            \foreach \rsfq in {1,2,3}{\tqMGate{0.25+\rsfq*\flatgateadvance}{\rsfq}}
            \tqMGate{0.25}{2}
            \tqMGate{0.25+\flatgateadvance}{3}
        \fi
        \ifnum#1>3
            \begin{scope}[shift={(0,-0.5)}]\tqRSF{4}{0.25}\end{scope}
        \fi
    \end{scope}
    \ifnum#1=0 \tqMeasure{1.0}{2.55}\fi
    \ifnum#1=1 \rsfmSwap{1.75}{1}\rsfmSwap{2.1}{0}\tqMeasure{0}{2.55}\fi
    \ifnum#1=2 \tqMeasure{0}{2.55}\fi
    \ifnum#1=6 \rsfmSwap{1.75}{0}\rsfmSwap{2.1}{1}\fi
    \end{scope}
}

\newcommand{\drawRSFMeasurementFigure}{%
    \foreach \rsfi/\rsfl in {0/a, 1/b, 2/c, 3/d}{%
        \begin{scope}[shift={({0.25+2.85*\rsfi}, 4.6)}]
            \rsfmPanel{\rsfi}
            \node[anchor=south, inner sep=0pt] at (1.0, 2.9) {\tqFigText (\rsfl)};
        \end{scope}
    }
    \foreach \rsfi in {1,2,3}{%
        \draw[tqarrow] ({0.25+2.85*\rsfi-0.68}, 5.55) -- ({0.25+2.85*\rsfi-0.17}, 5.55);
    }
    \node[anchor=north, inner sep=1pt] at (1.25, 4.33) {\tqFigText $q$};
    \node[inner sep=1pt] at (4.8, 6.7) {\tqFigText $\textcolor{mgcolorfg}{F}$};
    \node[anchor=north, inner sep=1pt] at (8.8, 4.33) {\tqFigText $\textcolor{tqcondstatefg}{\ket{z}}$};
    \draw[tqarrow, rounded corners=3pt] (9.8, 4.18) -- (9.8, 3.6) -- (5.45, 3.6) -- (5.45, 3.08);
    \begin{scope}[shift={(4.45, 0.55)}]
        \rsfmPanel{4}
        \node[anchor=south east, inner sep=0pt] at (0.75, 2.55) {\tqFigText (e)};
        \node[anchor=north, inner sep=1pt] at (0, -0.27) {\tqFigText $\textcolor{tqcondstatefg}{\ket{z}}$};
    \end{scope}
    \begin{scope}[shift={(0.55, 0.55)}]
        \rsfmPanel{5}
        \node[anchor=south, inner sep=0pt] at (1.25, 2.55) {\tqFigText (f)};
    \end{scope}
    \begin{scope}[shift={(8.35, 0.55)}]
        \rsfmPanel{6}
        \node[anchor=south, inner sep=0pt] at (1.0, 2.55) {\tqFigText (g)};
        \node[anchor=north, inner sep=1pt] at (0, -0.27) {\tqFigText $\textcolor{tqcondstatefg}{\ket{z}}$};
        \node[inner sep=1pt] at (1.75, 2.1) {\tqFigText $\textcolor{mgcolorfg}{F^\dagger}$};
    \end{scope}
    \draw[tqarrow] (4.1, 1.5) -- node[midway, above=1pt] {\tqFigText remove} (2.95, 1.5);
    \draw[tqarrow] (6.8, 1.5) -- node[midway, above=1pt] {\tqFigText keep} (7.95, 1.5);
}

\newif\iffigdraft
\figdraftfalse
\iffigdraft
\newcommand{\figdraftbox}[3]{%
    \node[inner sep=0pt, outer sep=0pt, minimum width=#2, minimum height=#3, fill=black!6, text=black!55, font=\small] {figure draft mode: #1};%
}
\renewcommand{\drawOverviewFigure}{\figdraftbox{overview}{500.84pt}{264.49pt}}
\RenewDocumentCommand{\drawQCSamplingFigure}{s}{%
    \IfBooleanTF{#1}%
        {\figdraftbox{quantum-classical sampling}{500.84pt}{95.82pt}}%
        {\figdraftbox{quantum-classical sampling}{501.61pt}{86.17pt}}%
}
\renewcommand{\drawRSFFigure}{\figdraftbox{standard forms}{240.40pt}{123.83pt}}
\renewcommand{\drawDressedGateFigure}{\figdraftbox{dressed gate}{244.68pt}{185.20pt}}
\renewcommand{\drawAlgorithmTwoFigure}{\figdraftbox{Algorithm 2}{244.68pt}{270.42pt}}
\renewcommand{\drawLocalObservableFigure}{\figdraftbox{local observable}{500.34pt}{155.91pt}}
\renewcommand{\drawTruncatedEvolutionFigure}{\figdraftbox{truncated evolution}{244.68pt}{218.89pt}}
\renewcommand{\drawLightConeProtocolFigure}{\figdraftbox{light-cone protocol}{244.68pt}{278.41pt}}
\renewcommand{\drawTradingEarlyTimeFigure}{\figdraftbox{early-time trading}{244.68pt}{83.34pt}}
\renewcommand{\drawRSFMeasurementFigure}{\figdraftbox{RSF measurement}{241.07pt}{178.63pt}}
\fi

\hypersetup{colorlinks=true,citecolor=blue,linkcolor=blue,urlcolor=blue}

\DeclareRobustCommand{\panel}[1]{\textbf{(#1)}}
\DeclareRobustCommand{\panelrange}[2]{\textbf{(#1)--(#2)}}

\NewDocumentCommand{\majo}{O{} g}{ {#1\gamma} \IfValueT{#2}{_{#2}} }

\newcommand{\id}{\mathds{1}}

\def\ii{\mathrm{i}}
\def\ee{e}

\newcommand{\quantReg}{A}
\newcommand{\clasReg}{\bar{A}}

\NewDocumentCommand{\resgate}{O{} d()}{ \ensuremath{R_{#1}\IfValueT{#2}{(#2)}} }

\NewDocumentCommand{\Gafter}{O{}}{ \ensuremath{G_{\geq #1}} }

\NewDocumentCommand{\dresgate}{O{} e{^}}{ \ensuremath{D^{\IfValueT{#2}{#2}}_{#1}} }

\NewDocumentCommand{\truncgate}{O{} e{^}}{ \ensuremath{D^{\prime\IfValueT{#2}{#2}}_{#1}} }

\newcommand{\sbvec}[1]{\hat{e}_{#1}}

\NewDocumentCommand{\orth}{O{}}{ \ensuremath{Q_{#1}} }

\DeclarePairedDelimiterXPP{\opnorm}[1]{}{\lVert}{\rVert}{_{\mathrm{op}}}{#1}

\newcommand{\Himp}{H_{\rm imp}}
\newcommand{\dHimp}{\tilde{H}_{\rm imp}}
\newcommand{\dHimpA}{\tilde{H}^{(\quantReg)}_{\rm imp}}
\newcommand{\dHimpAt}{\tilde{H}^{(\quantReg_t)}_{\rm imp}}

\NewDocumentCommand{\corrLRfor}{O{}}{ \ensuremath{\ell_{\rm f}\!\left(#1\right)} }
\NewDocumentCommand{\corrLRback}{O{}}{ \ensuremath{\ell_{\rm b}\!\left(#1\right)} }
\newcommand{\epsLRfor}{\epsilon_{\rm f}}
\newcommand{\epsLRback}{\epsilon_{\rm b}}

\newcommand{\trot}{\delta t}

\newcommand{\robustness}{\mathcal{R}}

\newcommand{\enclogical}{\mathbf{L}}

\theoremstyle{plain}
\newtheorem{theorem}{Theorem}
\newtheorem{lemma}{Lemma}

\theoremstyle{definition}
\newtheorem{algo}{Algorithm}

\begin{document}

\title{Trading qubit count for runtime in fermionic quantum computation and simulation}

\author{Marc Langer\,\orcidlink{0009-0008-4515-7171}}
\thanks{These authors contributed equally to this work.}
\author{Shachar Fraenkel\,\orcidlink{0000-0001-6438-841X}} 
\thanks{These authors contributed equally to this work.}
\author{Frank Pollmann\,\orcidlink{0000-0003-0320-9304}} 
\author{Barbara Kraus\,\orcidlink{0000-0001-7246-6385}} 
\affiliation{Technical University of Munich, TUM School of Natural Sciences, Physics Department, 85748 Garching, Germany}
\affiliation{Munich Center for Quantum Science and Technology (MCQST), Schellingstr.~4, 80799 M{\"u}nchen, Germany}

\date{December 24, 2026}

\begin{abstract}
    Quantum computation and many-body simulation are limited by the number of qubits available in current quantum devices, making it highly desirable to reduce the number of qubits that quantum algorithms require. In this work, we consider circuits of matchgates (equivalent to non-interacting fermionic evolutions) supplemented with non-Gaussian gates acting on the first two qubits, which constitute a universal model of quantum computation. We propose two methods that remove qubits from such circuits (i.e., reduce their width) with the help of efficient classical processing. The first method identifies and removes all qubits that the non-Gaussianity does not reach under operator spreading. The second method, which is utilized to determine expectation values, eliminates $k$ further qubits at a sampling overhead controlled by the robustness of non-Gaussianity. This overhead is at most exponential in $k$. For local observables, this method extends to circuits with non-Gaussian gates acting anywhere, at an overhead at most exponential in $k^2$. Both methods can be adapted, with a rigorously bounded approximation error, to digital and analog quantum simulation of quench dynamics under fermionic Hamiltonians with an interacting impurity. 
    Our scheme trades fermionic non-Gaussianity for runtime, in analogy to the trading of magic in Pauli-based computation, to extend the effective simulation scale reachable by near-term quantum devices.
\end{abstract}

\maketitle

\section{Introduction}

The prospect of a fault-tolerant large-scale quantum computer holds great promise for scientific progress, especially in simulating quantum many-body physics well beyond the capacity of classical hardware~\cite{Altman2021simulators,Daley2022advantage}. Yet even at the frontier of quantum hardware, current platforms are still limited in the number of logical qubits they can reliably store and manipulate~\cite{Google2025threshold,Bluvstein2026architecture,Dasu2026iceberg}. Significant engineering efforts are expected to be necessary in order to scale up these platforms to the point where they decisively outperform their classical counterparts~\cite{Eisert2026advantage}.

This sobering fact has inspired schemes in which a small quantum computer, assisted by classical processing, simulates a larger quantum computer. Circuit knitting techniques, for instance, cut a quantum circuit into circuits of smaller width and classically combine the computations on these smaller circuits~\cite{Peng2020circuits,Mitarai2021virtual,Piveteau2024knitting}. The sampling overhead is governed by the entanglement across the cuts, and is typically exponential in their number~\cite{Piveteau2024knitting}. For a computation compiled as a Clifford circuit doped with $T$ gates, Bravyi, Smith, and Smolin introduced Pauli-based computation (PBC), which maps the circuit to a sequence of adaptive Pauli measurements on qubits prepared in magic states, with as many qubits as there are $T$ gates in the original circuit~\cite{BrSm16}. They furthermore showed that any number of these qubits can be removed at an overhead that is exponential only in the number of removed qubits. In both schemes, a quantum computational resource (entanglement or magic) is ``traded'' for runtime. So far, no such trading protocol has been known for matchgate circuits~\cite{Valiant2002circuits,Terhal2002fermions} doped with non-Gaussian gates~\cite{Jozsa2008matchgates,Brod2011extending}, in which the relevant resource is fermionic non-Gaussianity, even though this universal circuit class provides a natural architecture for simulating interacting fermionic many-body systems.

\begin{figure*}
    \centering
    \begin{tikzpicture}[scale=0.78]
        \drawOverviewFigure
    \end{tikzpicture}
    \caption{Overview of our qubit-reduction scheme. \panel{a}~An edge-doped brickwork circuit acts on a pure fermionic Gaussian state (FGS); all gates are matchgates (MGs), except for resourceful gates on the first two qubits. Universal circuits of MGs and controlled-phase gates~\cite{Jozsa2008matchgates,Brod2011extending,LaMo26} (Sec.~\ref{subsec:prelim_standard_forms}) and the Trotterized dynamics~\cite{Lloyd96simulators} of impurity models (Sec.~\ref{subsec:trading_early_time}) can be cast into this form. Wide arrows: width reductions for the tasks I--III (bottom right). \panel{d}~Starting from the edge-doped brickwork circuit, the qubits $\clasReg$ outside the light cone of the resourceful gates can be sampled classically (task~I, Sec.~\ref{sec:width_reduction_sampling}; see Fig.~\ref{fig:qc_sampling}); only the qubits in $\quantReg$ remain on the quantum device. \panel{e}~For task~II (Sec.~\ref{sec:width_reduction_expectation}), the state after the first resourceful gate (outlined) is a nonconvex mixture of pure FGSs. In each term, the non-Gaussian operators no longer reach the last two qubits. Hence, the width can be reduced further. Alternatively, each resourceful gate can be decomposed into a linear combination of MGs (App.~\ref{app:unitary_decomposition}). \panel{c}~For task~III (Sec.~\ref{sec:width_reduction_local}) with resourceful gates anywhere, only gates in the backward light cone of the observable $O'$ contribute; eliminating the lightly colored gates removes $m$ qubits at an overhead at most exponential in $m^2$. \panel{b}~For impurity models $H_0 + \Himp$ (Sec.~\ref{sec:continuous_time_simulation}), the continuous-time evolution is restricted, at a controlled error, to a region $\quantReg_t$ reached by the interaction operator $\Himp$ as it spreads under $H_0$.}
    \label{fig:overview}
\end{figure*}
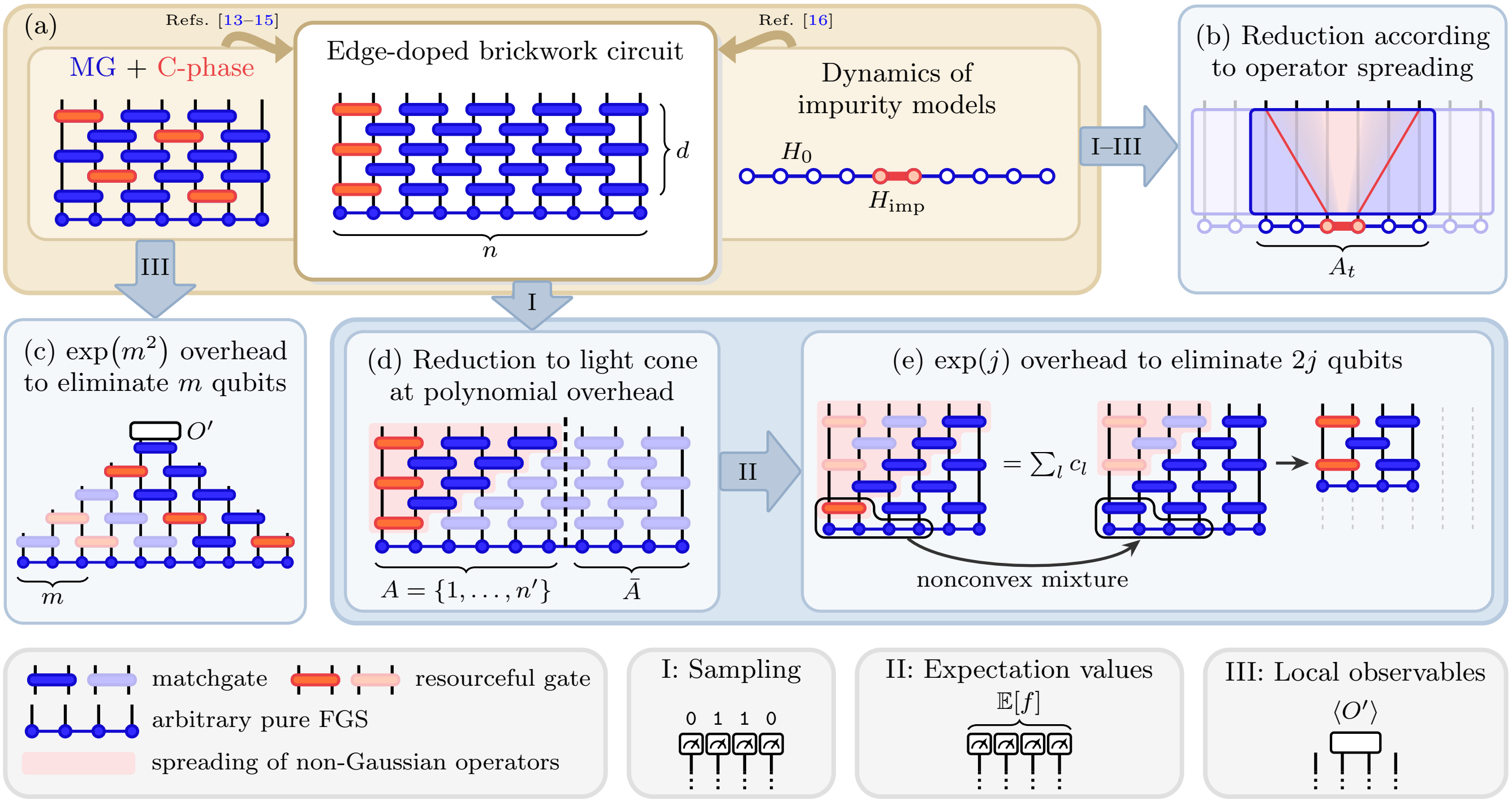

In this paper, we formulate such a trading protocol. We consider brickwork circuits with Gaussian input states, where the gates that act on the first two qubits are non-Gaussian (e.g., SWAP or controlled-phase gates), while all other gates are matchgates, i.e., they implement free-fermionic evolution under the Jordan--Wigner mapping of qubits to fermionic modes (Fig.~\ref{fig:overview}). This constitutes a universal computation model, since any doped matchgate circuit can be brought to this form, with a depth that is generally linear in the number of qubits and the number of non-Gaussian gates \cite{LaMo26}. As in PBC, the circuit width required in this model is tied to the number of resourceful gates: qubits outside the causal light cone of these gates can be simulated classically at a polynomial cost. We show that the remaining width can be reduced further, at the cost of increasing the overall number of circuit runs by a factor that is exponential in the number of eliminated qubits. 

We go beyond the analogy with PBC by demonstrating that the classically efficient part of the width reduction is governed by a physical structure, namely by the operator spreading of the non-Gaussian gates when evolving under the Gaussian part of the circuit. As a consequence, further qubits can be efficiently eliminated with a controlled error if non-Gaussianity spreads more slowly than the causal light cone of the brickwork circuit. This is the case, e.g., for Trotterized dynamics with a small time step or whenever operators spread sub-ballistically.

Motivated by the observation that operator spreading is a property of the dynamics rather than of its circuit representation, we extend the width-reduction procedure to the quantum simulation of continuous-time dynamics. A natural simulation target is given by fermionic impurity Hamiltonians, in which interactions are restricted to a small number of adjacent modes. These models are foundational to condensed matter physics~\cite{Anderson1961localized}, as they capture prominent phenomena such as the Kondo effect~\cite{Kondo1964resistance,Hewson1993kondo} and the Anderson orthogonality catastrophe~\cite{Anderson1967ortho}, and underlie self-consistent computational methods such as dynamical mean-field theory~\cite{Georges1992hubbard,Georges1996dmft,Kotliar2006dmft}. While equilibrium properties of these models admit efficient classical simulation~\cite{Bravyi2017impurity,Arunachalam2026impurity,Jiang2026impurity}, simulating their real-time dynamics is generally a hard problem for a classical computer~\cite{Arunachalam2026impurity,Jiang2026impurity}, rendering it an appealing objective for the demonstration of quantum advantage.

For such models, we show that the quench dynamics from a Gaussian initial state can be simulated, within a rigorously bounded error, by evolving a certain region around the impurity with a truncated Hamiltonian, while the rest of the system is treated classically. This makes the scheme suitable for analog quantum simulators, and substantially reduces the size of the device necessary for simulating early-time dynamics. The approach does not depend on the spatial dimension or on a particular fermion-to-qubit encoding, thus encompassing also platforms with native fermionic modes~\cite{GonzalezCuadra2023fermionic,Bojovic2026collisional}.

The paper is organized as follows. Section~\ref{sec:summary} summarizes our main results, and Sec.~\ref{sec:preliminaries} provides the necessary background. In Sec.~\ref{sec:fewer_qubits}, we present the two methods that reduce the width of a doped matchgate circuit for different types of computational tasks.
In Sec.~\ref{sec:continuous_time_simulation}, we extend these methods to continuous-time dynamics of impurity models. Section~\ref{sec:numerics} contains numerical examples of the width reduction, and Sec.~\ref{sec:conclusions} states our conclusions.

\section{Summary of results}\label{sec:summary}

\begin{figure*}
    \centering
    \begin{tikzpicture}[scale=0.78]
        \drawQCSamplingFigure
    \end{tikzpicture}
    \caption{Using a small quantum computer assisted by a classical computer to sample from the output distribution of a large quantum computer. For an edge-doped circuit (left), a classical computer samples the outcomes $y$ outside the light cone of the resourceful gates, using only the input FGS and the MGs in the backward light cone of this measurement (center), and computes the conditional FGS $\ket{\psi_y}$. A small quantum computer prepares $\ket{\psi_y}$, applies the remaining gates, and samples the outcomes $x$ on the remaining qubits (right).}
    \label{fig:qc_sampling}
\end{figure*}
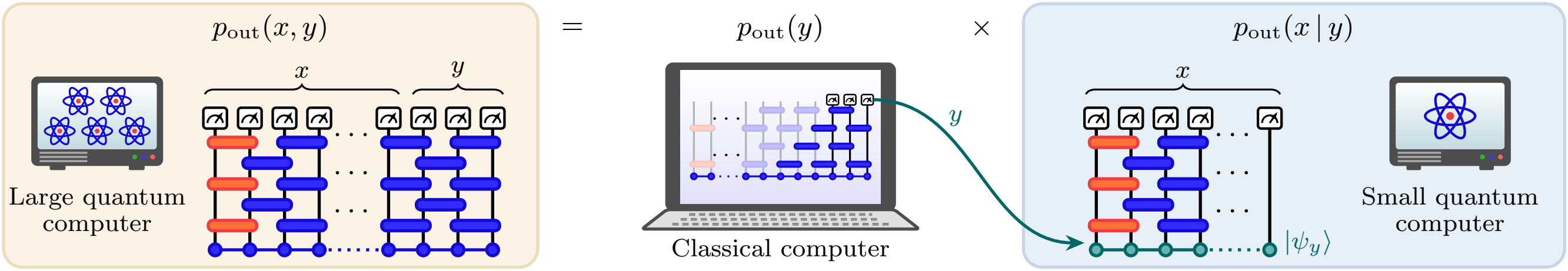

    In this section, we summarize our results. We consider circuits of matchgates that are supplemented with resourceful gates, which together are universal for quantum computation~\cite{Brod2011extending}. Physically, the matchgates describe the evolution of free fermions, and the resourceful gates describe their interactions. A brickwork circuit of width $n$ and depth $d$ is applied to a fermionic Gaussian state and followed by a measurement in the computational basis. If all resourceful gates act on the first two qubits, we call the circuit an \emph{edge-doped brickwork circuit} (EDBC). EDBCs arise in two ways (Fig.~\ref{fig:overview}a). Any circuit of matchgates and resourceful gates can be compiled into an EDBC~\cite{LaMo26}. Moreover, the evolution of a local fermionic quantum impurity model takes this form when it is approximated by a product formula (Trotterization)~\cite{Lloyd96simulators}. The Hamiltonian $H_0 + \Himp$ of such a model consists of a free-fermion part $H_0$ and an impurity term $\Himp$, which describes interactions in a small region.

    We ask how many qubits a quantum device requires for such a computation or simulation, and at what cost this number can be reduced further. We address three tasks (Fig.~\ref{fig:overview}, bottom right): (I) sampling from the output distribution, and estimating expectation values of (II) global and (III) local observables. Our answer rests on two ideas: the non-Gaussianity created by the resourceful gates spreads at a finite speed, and it can be traded for runtime. Our two reduction methods build on these ideas (Figs.~\ref{fig:overview}d and~\ref{fig:overview}e). They are applicable to both discrete-time and continuous-time dynamics.

    The first reduction method addresses task~I, i.e., sampling from EDBCs. In an EDBC of depth $d$, the resourceful gates can influence only the first $d+1$ qubits (Fig.~\ref{fig:overview}d). We refer to the part of the circuit that they can influence as their \emph{light cone}. Outside the light cone, all gates are matchgates and can be applied first. The state is then still Gaussian, and a classical computer can thus efficiently sample the outcomes of the qubits $d+2,\ldots,n$ (Fig.~\ref{fig:qc_sampling}, center). The conditional state of the first $d+1$ qubits is again Gaussian and can likewise be computed efficiently. The quantum device prepares this state, applies the gates of the light cone, and measures (Fig.~\ref{fig:qc_sampling}, right). The samples follow the output distribution of the full circuit exactly, so that $d+1$ qubits suffice (Sec.~\ref{sec:width_reduction_sampling}). The first reduction method thus reduces every wider EDBC to a \emph{square EDBC}, i.e., one of depth $d$ and width $d+1$.

    The light cone, however, may provide only a loose upper bound on how far the non-Gaussianity created by a resourceful gate $\resgate$ spreads. To see how far it actually spreads, we move $\resgate$ to the end of the circuit, past the product $G$ of all matchgates that follow it. There, $\resgate$ acts as $G \resgate G^\dagger$, which may be concentrated on a region much smaller than the light cone. For such a region $\quantReg$, we approximate each $G \resgate G^\dagger$ by $G' \resgate G'^\dagger$, where $G'$ is a Gaussian unitary acting on $\quantReg$ alone. The quantum device then requires only the qubits of $\quantReg$, at an error in the output distribution that we bound efficiently [Eq.~\eqref{eq:dressed_gate_truncation}]. We evaluate this bound numerically for three models (Sec.~\ref{sec:numerics}): Trotterized dynamics in which $H_0$ describes hopping on a chain with and without disorder, and random matchgate circuits. In all three, the region that suffices for a fixed error is smaller than the light cone of the circuit.

    So far, we considered circuits, i.e., evolution in discrete time. We show that the first reduction method carries over to the continuous-time evolution of a Gaussian state under $H_0 + \Himp$ (Sec.~\ref{sec:continuous_time_simulation}). The role of $G \resgate G^\dagger$ is now played by $\Himp$ conjugated by the free evolution. The approximation simply amounts to restricting $H_0$ to a region $\quantReg_t$ around the impurity (Fig.~\ref{fig:overview}b), at a rigorously bounded error [Eq.~\eqref{eq:trunc_error_bound}]. The quantum device thus realizes the same Hamiltonian on fewer fermionic modes. This suits analog quantum simulators that can prepare Gaussian states. The scheme works in any spatial dimension and applies also to platforms with native fermionic modes. Since $H_0$ is local, operators spread with at most a finite velocity $v$ (Sec.~\ref{subsec:LR_bounds}). Thus, $\quantReg_t$ extends from the impurity by a distance that grows at most linearly with the evolution time $t$.

    We now turn to our second reduction method. In a square EDBC, the non-Gaussianity generally reaches all qubits. To reduce the width further, the resourceful gates themselves can be eliminated. We write the state after the first resourceful gate as a nonconvex mixture of pure fermionic Gaussian states, i.e., as a mixture with possibly negative weights (Fig.~\ref{fig:overview}e). In each term, this gate is eliminated and the remaining circuit is two layers shorter, so that the first reduction method removes two further qubits. Expectation values are then estimated by sampling the terms of the mixture~\cite{Pashayan2015quasiprob}. The method thus addresses task~II. It introduces no systematic error, but requires more runs for a given statistical accuracy. The increase is set by the \emph{robustness of non-Gaussianity} of the state (cf.\ the robustness of entanglement~\cite{ViTa99}), which we compute exactly. Furthermore, we show that eliminating a resourceful gate increases the number of runs by a factor of at most $9$. The closer the gate is to a matchgate, the smaller this factor (Theorem~\ref{thm:robustness_trading}).

    Repeating this step $j$ times reduces a square EDBC of width $n$ to one of width $n-2j$ (Fig.~\ref{fig:overview}e), at the cost of at most $9^j$ times as many runs. This is analogous to Pauli-based computation~\cite{BrSm16}: both are universal models of quantum computation in which the width can be reduced at the cost of runtime (see App.~\ref{app:pbc_comparison}). The factor of at most $9$ per gate can be lowered to $4$ if the resourceful gate itself is decomposed into Gaussian unitaries~\cite{Dias2026decompositions}. The computation is then no longer a square EDBC, since the quantum device has to prepare superpositions of two Gaussian states controlled by an ancillary qubit (App.~\ref{app:unitary_decomposition}).

    We show that the second reduction method is also applicable to Trotterized dynamics. Eliminating all resourceful gates within an initial time window increases the number of runs by a factor that is at most exponential in the duration of this window, and independent of the circuit depth. The early part of the evolution can thus be treated classically, and the quantum simulator then represents a smaller region for a shorter time (Sec.~\ref{subsec:trading_early_time}).

    For the estimation of local expectation values (task~III), both methods allow for further reductions. Here, only the \emph{backward light cone} of the observable contributes, i.e., the part of the evolution that can influence it. In continuous time, this holds up to a controlled error for a light cone set by the velocity $v$. For an impurity model, the first reduction method restricts the simulation further, to the intersection of this light cone with the region reached by the impurity (Sec.~\ref{subsec:reduction_general}). If the initial state is not stationary under $H_0$ (a \emph{global quench}), this requires about $2^D$ times fewer modes in $D$ spatial dimensions than the backward light cone alone. We also identify concrete physical problems in which these reductions are relevant (Sec.~\ref{subsec:concrete_physical_scenarios}).
    
    Finally, the second reduction method also applies if resourceful gates act on any pair of neighboring qubits (Sec.~\ref{sec:width_reduction_local}). Again, only the backward light cone of the observable contributes. We eliminate the resourceful gates at an edge of this light cone, so that the $m$ outermost qubits need not be represented on the quantum device (Fig.~\ref{fig:overview}c). For Trotterized dynamics, an approximate version of this scheme applies to the light cone set by the velocity $v$, at a controlled error. In both cases, the overhead is controlled by the resourceful gates in the eliminated space-time region, whose area grows as $m^2$. It is thus at most exponential in $m^2$.

\section{Preliminaries}\label{sec:preliminaries}

    In this section, we fix our notation and review the concepts used throughout this work. Since matchgate circuits and free-fermionic evolutions are two descriptions of the same dynamics, we present the qubit and the fermionic language side by side. We first review matchgates and Gaussian unitaries (Sec.~\ref{subsec:prelim_gaussian_unitaries}) and fermionic Gaussian states (Sec.~\ref{subsec:prelim_fgs}). We then describe the doped circuits considered in this work together with their light cones (Sec.~\ref{subsec:prelim_doped}) and their standard forms (Sec.~\ref{subsec:prelim_standard_forms}). Next, we address local operator spreading in quantum many-body dynamics (Sec.~\ref{subsec:LR_bounds}). Finally, we summarize Pauli-based computation (Sec.~\ref{subsec:prelim_pbc}). Throughout, $\id$ denotes the identity and $\opnorm{X}$ the operator norm of an operator $X$, i.e., its largest singular value. We measure the distance between two probability distributions $p$ and $p'$ by the total variation distance $\frac12 \sum_z \abs{p(z) - p'(z)}$.

\subsection{Matchgates and Gaussian unitaries}\label{subsec:prelim_gaussian_unitaries}

    We consider $n$ qubits on a line, or equivalently $n$ fermionic modes, and denote by $X_j$, $Y_j$ and $Z_j$ the Pauli operators on qubit $j$. The Jordan--Wigner transformation~\cite{JoWi1928} relates the two descriptions via the $2n$ Majorana operators
    \[ \majo{2j-1} = Z_1 \cdots Z_{j-1} X_j, \qquad \majo{2j} = Z_1 \cdots Z_{j-1} Y_j, \]
    which are Hermitian and satisfy $\{\majo{k}, \majo{l}\} = 2\delta_{kl}\id$. We refer to $\majo{2j-1}$ and $\majo{2j}$ as the Majorana operators of qubit (or mode) $j$. The computational basis is the occupation-number basis: $Z_j = -\ii\majo{2j-1}\majo{2j}$ has the eigenvalue $+1$ ($-1$) if mode $j$ is empty (occupied).

    A \emph{matchgate} (MG)~\cite{Valiant2002circuits,Terhal2002fermions,Jozsa2008matchgates} is a two-qubit gate of the form $G(A,B) = A \oplus B$, where the unitary $2\times2$ matrices $A$ and $B$ act on the even subspace spanned by $\ket{00}, \ket{11}$ and on the odd subspace spanned by $\ket{01}, \ket{10}$, respectively, and satisfy $\det A = \det B$. A \emph{matchgate circuit} (MGC) is a circuit of MGs that act on neighboring qubits. More generally, we call a unitary $G$ \emph{Gaussian} if it maps Majorana operators to linear combinations of Majorana operators,
    \[ G\majo{k}G^\dagger = \sum_{l=1}^{2n} (\orth[G])_{lk}\,\majo{l}, \]
    where $\orth[G] \in O(2n)$. Here and in the following, $O(k)$ denotes the group of real orthogonal $k\times k$ matrices and $SO(k)$ its subgroup of matrices with determinant $1$. The map $G \mapsto \orth[G]$ is a group homomorphism onto $O(2n)$ and determines $G$ up to a global phase. The MGCs are precisely the Gaussian unitaries with $\orth[G] \in SO(2n)$~\cite{Terhal2002fermions,Jozsa2008matchgates}, each of which can be composed of $\mathcal{O}(n^2)$ MGs~\cite{Kivlichan2018linear,DallaireDemers2019lowdepth,Oszmaniec2022fermion}. In the fermionic language, these are the free evolutions: $\ee^{-\ii H_0 t}$ with a quadratic Hamiltonian $H_0 = (\ii/4) \sum_{k,l} h_{kl}\majo{k}\majo{l}$ and a real antisymmetric matrix $h$ has the orthogonal matrix $\ee^{ht}$. For fermionic modes, which of the gates $\exp(\theta\majo{k}\majo{l})$ are local depends on the connectivity of the system rather than on the Jordan--Wigner ordering.

    The parity of the number of fermions is measured by the operator $Z^{\otimes n} = (-\ii)^n \majo{1}\majo{2}\cdots\majo{2n}$. We call a pure state \emph{fermionic} if it is an eigenstate of $Z^{\otimes n}$, and even (odd) if the eigenvalue is $+1$ ($-1$). A Gaussian unitary $G$ satisfies $G Z^{\otimes n} G^\dagger = \det(\orth[G])\, Z^{\otimes n}$, i.e., it is parity preserving if $\det \orth[G] = 1$ and parity exchanging if $\det \orth[G] = -1$. Every parity-exchanging Gaussian unitary is the product of $X_1 = \majo{1}$ and a parity-preserving one. Some of the Gaussian unitaries that occur in this work are parity exchanging. In this case, $\majo{1}$ can be commuted through the circuit to its input, where it flips the first bit of a computational basis state: conjugation with $\majo{1}$ maps MGs to MGs, and the resourceful gates of Sec.~\ref{subsec:prelim_doped} to resourceful gates. Alternatively, for MGCs one may simply allow the gate $X_1$ in addition to the MGs.

\subsection{Fermionic Gaussian states}\label{subsec:prelim_fgs}

    A pure state is a \emph{fermionic Gaussian state} (FGS) if it is of the form $U\ket{b}$, where $U$ is an MGC and $\ket{b}$ is a computational basis state. Mixed FGSs~\cite{Bravyi2005lagrangian} are the states of the form
    \[ \rho = U \Bigl[\, \bigotimes_{j=1}^{n} \bigl( \chi_j \ketbra{0} + (1-\chi_j) \ketbra{1} \bigr) \Bigr] U^\dagger \]
    with an MGC $U$ and $0 \leq \chi_j \leq 1$. In particular, thermal states of quadratic Hamiltonians are of this form. Any mixed FGS has an eigenbasis of pure FGSs.

    The \emph{covariance matrix} (CM) of a state $\rho$ is the real antisymmetric matrix $\Lambda$ with the entries
    \[ \Lambda_{kl} = \frac{\ii}{2} \Tr\bigl( \rho\, [\majo{k}, \majo{l}] \bigr). \]
    It completely determines an FGS~\cite{Wick1950collision} and transforms as $\Lambda \mapsto \orth[G] \Lambda \orth[G]^\intercal$ under a Gaussian unitary $G$. The reduced state of an FGS on a subset of the modes (for qubits, on an interval) is the FGS whose CM is the corresponding submatrix of $\Lambda$.

    MGCs acting on FGSs can be simulated efficiently on a classical computer~\cite{Valiant2002circuits,Terhal2002fermions,Jozsa2008matchgates}. In particular, the outcomes $y$ of a measurement of a subset of the qubits of a pure FGS in the computational basis can be sampled in polynomial time, and the state of the remaining qubits conditioned on $y$ is again a pure FGS with an efficiently computable description (for instance, its CM~\cite{Bravyi2012disorder}).

\subsection{Doped matchgate circuits and light cones}\label{subsec:prelim_doped}

    On their own, MGCs are classically simulable (Sec.~\ref{subsec:prelim_fgs}) and equivalent in computational power to quantum computations on $\mathcal{O}(\log n)$ qubits~\cite{JoKr10compression}. They become universal for quantum computation when they are supplemented with any parity-preserving two-qubit gate that is not an MG~\cite{Jozsa2008matchgates,Brod2011extending}. We call such gates \emph{resourceful}, and circuits of MGs and resourceful gates doped MGCs. Every parity-preserving two-qubit gate can be written as $M\resgate(\alpha) = \resgate(\alpha)M$~\cite{Brod2011extending}, where $M$ is an MG and
    \begin{equation}\label{eq:def_resource_gate}
        \resgate(\alpha) = \exp(\ii\alpha\, Z \otimes Z), \qquad -\frac\pi4 < \alpha \leq \frac\pi4 .
    \end{equation}
    The gate is resourceful if $\alpha \neq 0$. For instance, $\alpha = \pi/4$ for the controlled-$Z$ (CZ) and the SWAP gates. In the fermionic language, $\resgate(\alpha)$ is an interaction: on the first two qubits, $Z_1 Z_2 = -\majo{1}\majo{2}\majo{3}\majo{4}$ is quartic in the Majorana operators and, up to quadratic terms and a constant, a density-density interaction between the modes $1$ and $2$. 

    We arrange circuits in layers of two-qubit gates that act on disjoint pairs of neighboring qubits, and call the number $n$ of qubits the \emph{width} and the number $d$ of layers the \emph{depth} of the circuit. In a \emph{brickwork} circuit, the gates of the odd layers act on the pairs of qubits $(2j-1, 2j)$ and those of the even layers on the pairs $(2j, 2j+1)$. The (forward) \emph{light cone} of a gate $G$ consists of $G$ and, recursively, of every gate that shares a qubit with a gate of the light cone in an earlier layer (for example, some light cones are illustrated in Fig.~\ref{fig:overview}d). The light cone depends only on the layout of the circuit: in a brickwork circuit, the light cone of a gate on the first two qubits in the first layer comprises the qubits $1, \ldots, \ell+1$ after $\ell$ layers. The \emph{backward light cone} of a gate is defined in the same way, with ``earlier'' replaced by ``later''. For a measurement of some of the qubits, or a local observable that acts on them, the backward light cone consists of the gates that act on these qubits and of their backward light cones.

\subsection{Standard forms}\label{subsec:prelim_standard_forms}

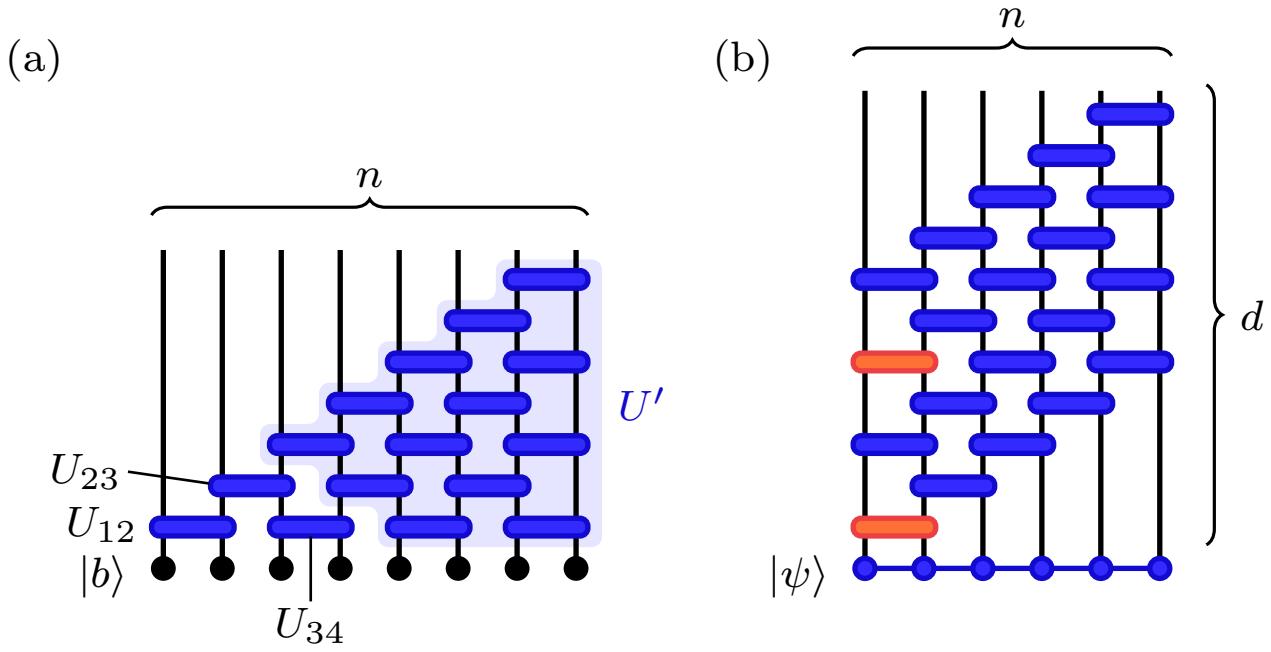
\begin{figure}
        \centering
        \begin{tikzpicture}[scale=0.78]
            \drawRSFFigure
        \end{tikzpicture}
        \caption{Standard forms. \panel{a} Maximal RSF on $n=8$ qubits. The shaded gates form the MGC $U'$, which acts on the qubits $3,\ldots,n$. \panel{b} Generalized RSF for $n=6$ qubits and $k=2$ resourceful gates (red). Each resourceful gate acts on the first two qubits and is followed by two diagonals of MGs. The depth is $d=4k+n-3$.}
        \label{fig:rsf}
    \end{figure}

    We represent pure FGSs by MGCs in \emph{right standard form} (RSF) introduced in Refs.~\cite{MoLa25,LaMo26}: For brevity, we recall here only a special case (called the \emph{maximal} RSF in Refs.~\cite{MoLa25,LaMo26}), in which the circuit is a product $D_1 D_2 \cdots D_{\lfloor n/2 \rfloor}$ of \emph{diagonals}
    \[ D_i = U^{(i)}_{n-1,n} \cdots U^{(i)}_{2i,2i+1}\, U^{(i)}_{2i-1,2i}, \]
    where the MG $U^{(i)}_{q,q+1}$ acts on the qubits $q$ and $q+1$ (see Fig.~\ref{fig:rsf}a). Such a circuit contains $\lfloor n^2/4 \rfloor$ MGs and is part of a brickwork circuit of depth $n-1$. Every pure FGS can be written as $U\ket{b}$, where the MGC $U$ is in RSF and $\ket{b}$ is a computational basis state~\cite{MoLa25}. Moreover, an MG acting on $U\ket{b}$ can be absorbed into the RSF with $\mathcal{O}(n)$ operations~\cite{MoLa25}.

    A circuit on $n$ qubits that comprises MGs and $k$ resourceful gates, applied to a pure FGS, can be compiled into a \emph{generalized RSF}~\cite{LaMo26}: every resourceful gate acts on the first two qubits and is followed by two diagonals of MGs, which start on the qubits $2$ and $1$, respectively, and the first resourceful gate acts on a pure FGS (see Fig.~\ref{fig:rsf}b). Arranged as a brickwork circuit, the generalized RSF has depth $4k+n-3$, with the resourceful gates in the layers $1, 5, \ldots, 4k-3$. Hence every such circuit can be cast into the form considered in this work, in which resourceful gates act only on the first two qubits (see Fig.~\ref{fig:overview}a).

\subsection{Operator spreading and Lieb--Robinson bounds}\label{subsec:LR_bounds}
We review relevant results on operator spreading. For a local Hamiltonian $H$ on a $D$-dimensional lattice, the spreading of initially local operators in the Heisenberg picture is constrained by the \emph{Lieb--Robinson bound}~\cite{LiebRobinson1972,Chen2023LiebRobinson}. Let $O(t)=U(t)^{\dagger}O\,U(t)$ denote an operator $O$ evolved with the unitary evolution operator $U(t)$, and let $O_X$ and $O_Y$ be operators of unit operator norm that are supported on disjoint subsystems $X$ and $Y$ (respectively), where $X$ is local, i.e., it contains $\mathcal{O}(1)$ adjacent lattice sites. Then there exist constants $C,v,\xi>0$ such that
\begin{equation}\label{eq:LR_bound}
    \opnorm{\left[O_X(t),O_Y\right]}\le Ce^{\left(vt-{\rm dist}(X,Y)\right)/\xi},
\end{equation}
where ${\rm dist}(X,Y)$ is the distance between $X$ and $Y$ in units of the lattice spacing\footnote{In the fermionic language, an operator is supported on $X$ if it is a polynomial in the Majorana operators of the modes in $X$. If both operators have odd fermionic parity, the commutator is replaced with the anticommutator.}.
The constants $C$, $v$, and $\xi$ are independent of time and of the system size, and depend on $H$ only through the norm and range of its local terms. For a spin chain with a nearest-neighbor Hamiltonian $H=\sum_j h_{j,j+1}$, where $\opnorm{h_{j,j+1}}\le h$ for all $j$, and for disjoint intervals $X$ and $Y$, Eq.~\eqref{eq:LR_bound} holds with $C=2$, $v=2\ee h$, and $\xi=1$~\cite{ChenLucas2021graph,Chen2021concentration,Chen2023LiebRobinson}.

As a consequence of Eq.~\eqref{eq:LR_bound}, the evolution of a local operator $O_X$ can be approximated by truncating the Hamiltonian to a subsystem $B$ containing $X$~\cite{Barthel2012quasilocality,Kliesch2014LiebRobinson,Haah2023lattice,Chen2023LiebRobinson}. Let $H^{(B)}$ be the truncated Hamiltonian, i.e., $H$ without the local terms whose support is not contained in $B$, and let $O^{(B)}_X(t)$ denote $O_X$ evolved under $H^{(B)}$. Then there exists $c>0$ such that
\begin{equation}\label{eq:LR_truncation}
    \opnorm{O_X(t) - O^{(B)}_X(t)}\le c\min\!\left(|\partial X|,|\partial B|\right)e^{\left(vt-{\rm dist}(X,\bar{B})\right)/\xi},
\end{equation}
with the same $v$ and $\xi$~\cite{Chen2023LiebRobinson}\footnote{Equation~\eqref{eq:LR_truncation} follows from Theorem 3.11 together with the proof of Proposition 4.3 in Ref.~\cite{Chen2023LiebRobinson}.}, where $|\partial X|$ is the number of bonds (i.e., pairs of sites coupled by $H$) that connect $X$ to its complement $\bar{X}$, and similarly for $|\partial B|$.

Hence, for a fixed time $t$, the expectation value $\bra{\psi(t)}O_X\ket{\psi(t)}$, where $\ket{\psi(t)}=U(t)\ket{\psi(0)}$, is obtained up to an error of $\epsilon$ by evolving $\ket{\psi(0)}$ under the Hamiltonian truncated to a subsystem $B_{X,t}\supset X$ with
\begin{equation}\label{eq:LocOp_LR_dist}
     {\rm dist}(X,\bar{B}_{X,t})\ge vt+\xi\log\!\left(\frac{c}{\epsilon}\min\!\left(|\partial X|,|\partial B_{X,t}|\right)\right).
\end{equation}
More generally, for any $0\le\tau\le t$, it suffices to evolve $\ket{\psi(\tau)}$ for the remaining time $t-\tau$ under the Hamiltonian truncated to $B_{X,t-\tau}$. The subsystems $B_{X,t-\tau}$ form a backward light cone in space-time emanating from $X$.

The Lieb--Robinson bound is often not tight. Operator spreading can be quantified more precisely~\cite{vonKeyserlingk2018operator,Nahum2018operator,Khemani2018velocity,Xu2024scrambling}, e.g., by considering the quantity
\[
    {\cal C}_X(r,t)=\sup_{\substack{\opnorm{O_X}=\opnorm{O_Y}=1\\ {\rm dist}(X,Y)\ge r}}\opnorm{\left[O_X(t),O_Y\right]}
\]
for a local subsystem $X$, and defining $r_{\theta}(t)$ to be the largest $r$ for which ${\cal C}_X(r,t)\ge\theta$, with a fixed threshold $0<\theta<2$ (cf.~Ref.~\cite{Xu2024scrambling}).
By Eq.~\eqref{eq:LR_bound}, $r_{\theta}(t)\le vt+\xi\log(C/\theta)$, so that $r_{\theta}$ grows at most linearly with $t$. Operators spread \emph{ballistically}, i.e., $r_{\theta}(t)\propto t$, under translation-invariant free-fermion hopping Hamiltonians~\cite{Lin2018OTOC,Khemani2018velocity,Xu2020scrambling}, and \emph{diffusively}, i.e., $r_{\theta}(t)\propto t^{1/2}$, in random matchgate circuits of depth $t$~\cite{Dias2021diffusive}. For Anderson-localized Hamiltonians~\cite{Anderson1958absence}, $r_{\theta}$ saturates on average at a finite value set by the localization length~\cite{Hamza2012localization,Swingle2017slow,Chapman2018localization}.

Tighter bounds on operator spreading reduce the estimated truncation error for expectation values of local observables, e.g., by yielding a smaller value of $v$ that satisfies Eq.~\eqref{eq:LR_truncation}. For an Anderson-localized chain, to which we return in Sec.~\ref{subsec:trunc_error_bound}, Eq.~\eqref{eq:LR_bound} holds on average over the disorder with $v=0$ and with a constant $\xi_{\rm loc}$, set by the localization length, in place of $\xi$~\cite{Hamza2012localization,Swingle2017slow}. This bound is independent of the system size and thus holds also for $H^{(B)}$. 
Moreover, Duhamel's identity [cf.~Eq.~(4.10) in Ref.~\cite{Chen2023LiebRobinson}] gives
\[
\opnorm{O_X(t) - O^{(B)}_X(t)}\le\int\limits_0^t d\tau\opnorm{[H-H^{(B)},O^{(B)}_X(\tau)]}.
\]
Applying the disorder-averaged form of Eq.~\eqref{eq:LR_bound} to the integrand, we see that the truncation error is upper-bounded,
on average, by an expression proportional to $t\exp(-{\rm dist}(X,\bar{B})/\xi_{\rm loc})$. To satisfy a given error bound, $B_{X,t}$ then needs to grow only logarithmically with $t$.

\subsection{Pauli-based computation}\label{subsec:prelim_pbc}

    We briefly summarize Pauli-based computation (PBC), which has been introduced in Ref.~\cite{BrSm16} as a model of quantum computation, in which qubits can be removed at the expense of an additional runtime overhead. A PBC on $m$ qubits starts from $m$ copies of the single-qubit magic state $\ket{H} = \cos(\pi/8)\ket{0} + \sin(\pi/8)\ket{1}$. It consists of at most $m$ measurements of pairwise commuting Pauli operators, which are adaptive, i.e., chosen depending on the previous outcomes, and of efficient classical processing of the outcomes. In Ref.~\cite{BrSm16}, it is shown that any quantum computation in the circuit model, in particular circuits composed of Clifford and $T$ gates, can be simulated by a PBC. To see this claim, one can use the notion of a \emph{generalized PBC}, which in addition to the above allows one to initialize $n$ additional qubits in a stabilizer state, and apply Clifford gates in between the measurements~\cite{BrSm16,Yoganathan2019clifford}. Using magic state injection~\cite{Bravyi2005magic}, any circuit of Clifford and $m$ $T$ gates on $n$ qubits can thus be understood as a generalized PBC on $m+n$ qubits. In Ref.~\cite{BrSm16}, it is shown that sampling the measurement outcomes of any generalized PBC on $m+n$ qubits with $m$ qubits in the magic state can be simulated by a PBC on $m$ qubits. This reduction of width can be achieved with classical processing that is polynomial in $n$ and $m$, and producing a single sample of the generalized PBC requires a single run of the PBC on $m$ qubits~\cite{BrSm16,Peres2023compilation,Peres2023qudit}.

    If the task is to estimate the expectation value of a function of the measurement outcomes, the width of a PBC can be reduced further at the cost of runtime. To this end, the state of $k$ of the magic states is decomposed as
    \[ \ketbra{H}^{\otimes k} = \sum_i \alpha_i \ketbra{\phi_i} \]
    into stabilizer states $\ket{\phi_i}$ with real, possibly negative coefficients $\alpha_i$, i.e., into a quasiprobability distribution over stabilizer states. By linearity, the expectation value can be estimated by running, for every term, a generalized PBC on $m$ qubits, of which only $m-k$ are initialized in the magic state $\ket{H}$. Each of these can be simulated by a PBC on $m-k$ qubits as described above. Thus, the expectation value can be estimated using only $m-k$ qubits. In Ref.~\cite{BrSm16}, the estimate is obtained by summing over all terms of the decomposition, with a number of runs set by the number of terms. Other approaches~\cite{Peres2023compilation,Peres2023qudit} instead sample the terms according to the quasiprobability distribution, with a number of runs set by the square of the 1-norm $\sum_i \abs{\alpha_i}$~\cite{Howard2017robustness}. For the known decompositions of $\ketbra{H}^{\otimes k}$, the number of runs grows exponentially with $k$ in both approaches~\cite{Howard2017robustness}.

\section{Trading width for runtime in doped matchgate circuits}\label{sec:fewer_qubits}

    In this section, we describe the setting of our width-reduction scheme and the computational tasks it addresses: sampling from the output distribution and estimating expectation values, with a particular emphasis on local observables. We then present the methods by which a classical computer assists a quantum computer of reduced width in these tasks.

    We consider a brickwork circuit of width $n$ and depth $d$ in which all gates are MGs, with the exception of those acting on the first two qubits. Those are parity-preserving resourceful gates of the form $M_i \resgate(\alpha_i)$ with $R$ defined in Eq.~\eqref{eq:def_resource_gate} for some angles $\alpha_i$ and some MGs $M_i$. We take the first layer to act on an odd-even pair of qubits, so that the gates on the first two qubits occur in the odd layers. We call a circuit of this form an \emph{edge-doped brickwork circuit} (EDBC). As input state, we take an arbitrary pure FGS $\ket\psi$, which is specified by a classical description, e.g., its covariance matrix or an MGC preparing it from $\ket{0^n}$. After applying the circuit to the input state, all qubits are measured in the computational ($Z$) basis. Alternatively, an observable is measured.

    Our aim is to simulate such quantum computations on a quantum computer using only $n'<n$ qubits. We distinguish three tasks that are commonly considered in quantum computation. Task~I is to draw bitstring samples $z \in \{0,1\}^n$ from the output probability distribution $p$. Task~II is to estimate the expectation value
    \[ \mathbb{E}_{z\sim p}\bigl[f(z)\bigr] = \sum_{z \in \{0,1\}^n} p(z) f(z) \]
    of an efficiently computable function $f\colon \{0,1\}^n \to [0,1]$ up to additive error $\epsilon$, with failure probability at most $\delta$. For instance, if $f$ takes values in $\{0,1\}$, this expectation value is the probability of the outcome $f(z)=1$. Task~III is to estimate the expectation value of a \emph{local} observable $O = \id \otimes O' \otimes \id$ in the output state of the circuit, again up to additive error $\epsilon$ with failure probability at most $\delta$. Here, $O'$ acts on $\mathcal{O}(1)$ consecutive qubits and $\opnorm{O} \leq 1$.

    The three tasks are related as follows. Solving task~I clearly also solves task~II. Up to an affine rescaling of $f$, task~II covers the estimation of the expectation value of every tensor product of $Z$ and $\id$ operators. Beyond such observables, the expectation value of any Pauli string $P$ can be estimated within the same framework. To this end, one appends an MGC that maps $P$ to a string of $Z$ operators. Doing so is always possible if $P$ commutes with the parity $Z^{\otimes n}$ (cf.\ App.~\ref{sec:extension_measurement}); otherwise the expectation value is~$0$. In general, appending an MGC spoils the width reduction presented below. However, as we show in App.~\ref{sec:extension_measurement}, the MGC can be chosen such that at most one additional qubit is required. In this sense, task~II can be extended to the estimation of expectation values of arbitrary (Pauli) observables, and solving this extended task thus also solves task~III.

    All three tasks can be solved by running the circuit on a quantum computer with $n$ qubits. In the following subsections, we reduce this number. For task~I, the number of qubits that can be removed is determined by how far the non-Gaussianity spreads in the circuit: qubits that are not affected by the non-Gaussianity are removed without error, and qubits that are affected only weakly are removed at a controlled error. This requires only efficient classical processing (Sec.~\ref{sec:width_reduction_sampling}). For task~II, in contrast, the number of further qubits to be removed can be chosen, at the cost of a number of runs that grows at most exponentially with the number of removed qubits (Sec.~\ref{sec:width_reduction_expectation}). For task~III, we exploit the locality of $O'$ and allow for more general circuits, in which resourceful gates may act on any pair of neighboring qubits. Also there, the number of removed qubits can be chosen, at the cost of a larger number of runs (Sec.~\ref{sec:width_reduction_local}).

\subsection{Width reduction for sampling} \label{sec:width_reduction_sampling}

    Suppose now that $n > d+1$. Using a simple argument based on the properties of a light cone, we show that drawing a sample from the measurements (task~I) can be simulated by a quantum computer using only $n' = d+1$ qubits. To this end, we decompose the circuit as \[U = U_\text{nG} U_\text{G},\] where $U_\text{G}$ comprises all the gates outside the forward light cone of the first resourceful gate and $U_\text{nG}$ contains the remaining gates, including all the resourceful gates (see Fig.~\ref{fig:overview}d). Note that by construction, $U_\text{G}$ contains only MGs and $U_\text{nG}$ is supported on the first $n'$ qubits $\quantReg = \{1,\ldots,n'\}$. We denote the set of remaining $n-n'$ qubits by $\clasReg = \{n'+1,\ldots,n\}$. A sample of the measurement outcomes (task~I) can then be drawn using the following algorithm.
    \begin{algo}[Reduction to light cone]\label{alg:lightcone}\leavevmode
    \begin{itemize}
        \item (classically) Compute the FGS $U_\text{G}\ket\psi$ and draw a sample $y \in \{0,1\}^{n-n'}$ from the distribution $p(y)$ of the measurement outcomes on $\clasReg$.
        \item (classically) Compute the conditional state $\ket{\psi_y} = \bra{y}_{\clasReg} U_\text{G}\ket\psi / \sqrt{p(y)}$ on $\quantReg$, which is a pure FGS.
        \item (quantum) On $n'$ qubits, prepare the state $\ket{\psi_y}$, apply $U_\text{nG}$, and measure in the computational basis, obtaining outcome $x \in \{0,1\}^{n'}$.
        \item Output $z = (x, y)$.
    \end{itemize}
    \end{algo}
    Since $U_\text{nG}$ acts trivially on $\clasReg$, the reduced state on $\clasReg$ after the circuit is that of the FGS $U_\text{G}\ket\psi$, and conditioned on $y$, the state on $\quantReg$ is $U_\text{nG}\ket{\psi_y}$. By the chain rule $p(z) = p(x, y) = p(y)\, p(x \vert y)$, the output of Algorithm~\ref{alg:lightcone} is therefore distributed exactly as the measurement outcomes of $U\ket\psi$, while the quantum computer acts on only $n'$ qubits.

    The classical steps of Algorithm~\ref{alg:lightcone} involve only Gaussian operations: they evolve the FGS $\ket\psi$ under the MGC $U_\text{G}$, sample the outcomes $y$, and determine the conditional FGS $\ket{\psi_y}$. Any efficient description of FGSs suffices for these steps, e.g., the CM (see Sec.~\ref{subsec:prelim_fgs}). Since the quantum computer requires a circuit that prepares $\ket{\psi_y}$, it is convenient to represent all FGSs in RSF instead. The classical steps then end with the RSF of $\ket{\psi_y}$, which is itself an MGC that prepares $\ket{\psi_y}$. Relying entirely on this representation requires an algorithm to simulate measurements, which we provide in App.~\ref{sec:rsf_implementation}. The total classical cost per sample is at most $\mathcal{O}(n^3)$, as for the standard methods based on CMs~\cite{Bravyi2012disorder}.

    The light cone used in Algorithm~\ref{alg:lightcone} is fixed by the circuit geometry and grows by one qubit per layer, whereas the non-Gaussianity created by the resourceful gates may spread more slowly, e.g., if the MGs describe localized dynamics such as that of disordered free fermions~\cite{Hamza2012localization,Swingle2017slow,Chapman2018localization} (see Secs.~\ref{subsec:LR_bounds} and~\ref{sec:numerics}). The reduced state outside a region smaller than the light cone can then be Gaussian, exactly or approximately, and applying Algorithm~\ref{alg:lightcone} to this region reduces the width further.

    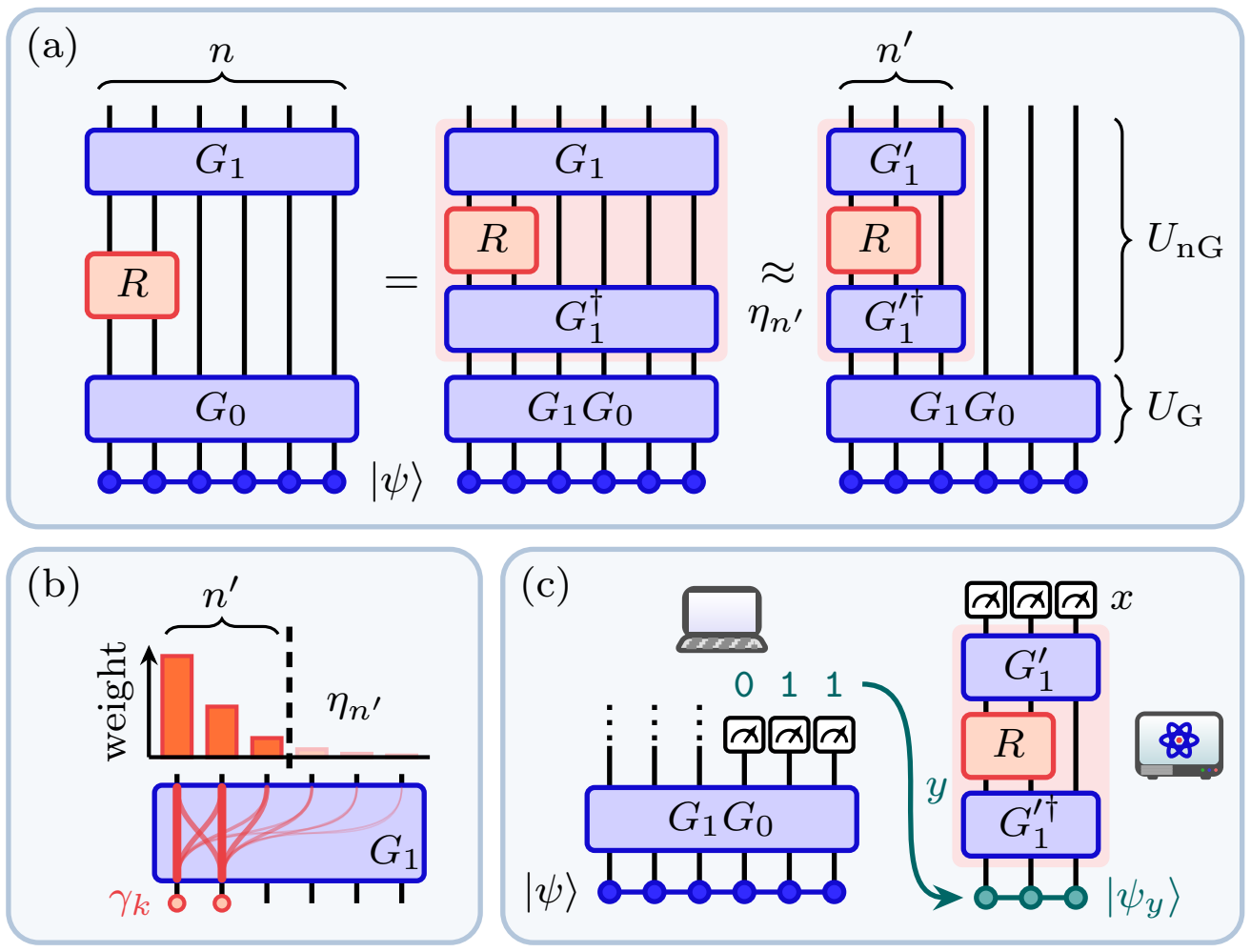
\begin{figure}
        \centering
        \begin{tikzpicture}[scale=0.78]
            \drawDressedGateFigure
        \end{tikzpicture}
        \caption{Truncation of a dressed resourceful gate. \panel{a} The resourceful gate $\resgate(\alpha)$ is dressed with the subsequent Gaussian evolution $G_1$, and the dressed gate (shaded) is approximated by one that acts on $n'$ qubits, with error $\eta_{n'}$ in operator norm (see main text). \panel{b} The evolved Majorana operators $G_1\majo{k}G_1^\dagger$, $k=1,\ldots,4$, have some weight on every qubit (bars, schematic). The weight outside the first $n'$ qubits sets $\eta_{n'}$. \panel{c} Algorithm~\ref{alg:lightcone} with $U_\text{G} = G_1G_0$ and $U_\text{nG} = G_1'\resgate(\alpha)G_1'^\dagger$: the outcomes $y$ on the last $n-n'$ qubits are sampled classically, and the quantum computer applies the truncated dressed gate to the conditional state $\ket{\psi_y}$ on the first $n'$ qubits.}
        \label{fig:dressed_gate}
    \end{figure}

    As a simple illustration, consider an evolution $G_1\resgate(\alpha)G_0$, where $G_1$ and $G_0$ are Gaussian unitaries, given for instance by MGCs, sandwiching a single resourceful gate. We dress the resourceful gate with the subsequent Gaussian evolution (Fig.~\ref{fig:dressed_gate}a), i.e., we write
    \[ G_1\resgate(\alpha)G_0 = \bigl(G_1\resgate(\alpha)G_1^\dagger\bigr)\, G_1G_0. \]
    The dressed gate depends on $G_1$ only through the evolved Majorana operators $G_1\majo{k}G_1^\dagger$, $k=1,\ldots,4$, on which $\resgate(\alpha)$ acts. How far these operators spread is set by the dynamics that $G_1$ describes, and not by the layout of a circuit that implements it. We treat $G_1G_0$ classically, as $U_\text{G}$ in Algorithm~\ref{alg:lightcone}, and show that for every $n' \geq 2$ the dressed gate can be approximated by $G_1'\resgate(\alpha)G_1'^\dagger$ with a Gaussian unitary $G_1'$ acting only on the first $n'$ qubits (see below and App.~\ref{sec:dressed_gate_truncation_app}), such that
    \begin{equation}\label{eq:dressed_gate_truncation}
    \begin{split}
        &\opnorm*{G_1\resgate(\alpha)G_1^\dagger - G_1'\resgate(\alpha)G_1'^\dagger} \\
        &\qquad\qquad \leq \eta_{n'} := \sqrt{2}\,\abs{\sin\alpha} \sum_{k=1}^{4} \Bigl( \sum_{l=2n'+1}^{2n} (\orth[G_1])_{lk}^2 \Bigr)^{1/2} .
    \end{split}
    \end{equation}
    The inner sum is the \emph{weight} of the evolved Majorana operator $G_1\majo{k}G_1^\dagger = \sum_l (\orth[G_1])_{lk}\majo{l}$ outside the first $n'$ qubits, i.e., the sum of its squared coefficients on the Majorana operators of the remaining qubits (Fig.~\ref{fig:dressed_gate}b). It vanishes if the first $n'$ qubits contain the light cone of the resourceful gate. Running Algorithm~\ref{alg:lightcone} with $U_\text{G} = G_1G_0$ and $U_\text{nG} = G_1'\resgate(\alpha)G_1'^\dagger$ (Fig.~\ref{fig:dressed_gate}c) therefore requires a quantum computer with only $n'$ qubits, and the resulting samples follow a distribution that is $\eta_{n'}$-close to the output distribution of $G_1\resgate(\alpha)G_0\ket\psi$ in total variation distance (see App.~\ref{sec:dressed_gate_truncation_app}). To construct $G_1'$, we use that the dressed gate is determined by the first four columns of $\orth[G_1]$, i.e., by the evolved Majorana operators $G_1\majo{k}G_1^\dagger$. We truncate these columns to the Majorana modes of the first $n'$ qubits and replace them by the closest orthonormal vectors (symmetric, or L\"owdin, orthonormalization~\cite{Lo50}). Completing them to an orthogonal matrix then defines $G_1'$. The details of this construction and the proof of Eq.~\eqref{eq:dressed_gate_truncation} are given in App.~\ref{sec:dressed_gate_truncation_app}, together with a straightforward generalization to many resourceful gates.

    We remark that the decomposition $U=U_\text{nG}U_\text{G}$ is reminiscent of the one derived in Ref.~\cite{Mele2025doped}. There, it was shown that the output state of a doped MGC can be written as $U\ket{\psi}=\tilde{U}_\text{G}\tilde{U}_\text{nG}\ket{0^n}$, where $\tilde{U}_\text{G}$ is a Gaussian unitary and $\tilde{U}_\text{nG}$ is supported on a number of qubits proportional to the number of resourceful gates. This was used to prove that certain non-Gaussian states can be learned efficiently. In our decomposition, the non-Gaussian part of the circuit instead comes last, which enables efficient sampling from the output state using a quantum computer of reduced width.

    In summary, the qubits outside the light cone of the resourceful gates can always be removed without error (Algorithm~\ref{alg:lightcone}), and further qubits can be removed at a controlled error whenever the evolved Majorana operators on which the resourceful gates act remain concentrated in a region smaller than the light cone. In both cases, every sample requires only a single run of the quantum computer, together with classical processing that is polynomial in $n$. If, instead, the non-Gaussianity spreads over the whole light cone, no further qubits can be removed in this way, and the resourceful gates themselves have to be addressed. In the following subsection, we show how this can be done at a sampling overhead that is exponential only in the number of removed qubits.

\subsection{Width reduction for expectation values}\label{sec:width_reduction_expectation}
    
In this subsection, we combine methods to sample from quasiprobability distributions~\cite{Pashayan2015quasiprob,Howard2017robustness} with the light-cone reduction of Algorithm~\ref{alg:lightcone} to obtain a further reduction of the width. Quasiprobability sampling is an established tool for the classical simulation of Clifford circuits with non-Clifford resources~\cite{BrSm16,Seddon2019magic} and of matchgate circuits with non-Gaussian gates~\cite{Hakkaku2022nonlinearity}. Here, we do not use it to simulate the circuit classically, but to eliminate only its earliest resourceful gates, which reduces the width of the remaining quantum computation. The method presented here directly yields estimates of expectation values, i.e., it solves task~II. As before, we start from a pure FGS $\ket\psi$ on $n$ qubits, apply the brickwork circuit of depth $d$, whose gates on the first two qubits in the odd layers are $M_i \resgate(\alpha_i)$ with $i = 1, \ldots, k$ and $k = \lceil d/2 \rceil$. We then measure all qubits in the computational basis, and estimate the expectation value $\mathbb{E}[f]$ of the function $f$ of the outcomes. Since Algorithm~\ref{alg:lightcone} already removes the qubits outside the light cone, we may assume $n = d+1$, in which case we call the circuit a \emph{square EDBC}. Further qubits can only be removed by addressing the resourceful gates themselves. Our result is the following.
    \begin{theorem}\label{thm:robustness_trading}
    Consider an edge-doped brickwork circuit of width $n$ and depth $d=n-1$, acting on an FGS. After the circuit, all qubits are measured and the function $f\colon\{0,1\}^n\to[0,1]$ is applied. The expectation value $\mathbb{E}[f]$ can be estimated up to additive error $\epsilon$, with failure probability at most $\delta$, on a quantum computer with $n' \leq n$ qubits, using circuits of the same form with depth $d' = n' - 1$. This requires at most
    \[
        K = \left\lceil \frac{2\Gamma_{n'}^2}{\epsilon^2} \ln\frac{2}{\delta} \right\rceil, \quad\text{where}\quad
        \Gamma_{n'} = \;\;\smashoperator{\prod_{i=1}^{\lceil (n-n')/2 \rceil}}\; \bigl(1 + 2\abs{\sin 2\alpha_i}\bigr),
    \]
    runs of the quantum computation, each with $\operatorname{poly}(n)$ additional classical processing.
    \end{theorem}

    To obtain this statement, we replace the state that a resourceful gate produces by a pure FGS, which is sampled from a quasiprobability distribution (see below)~\cite{Pashayan2015quasiprob,Peres2023compilation,Peres2023qudit}. If all resourceful gates are eliminated, i.e., for a purely classical simulation, the number of runs coincides with the sampling overhead of the quasiprobability simulator of Ref.~\cite{Hakkaku2022nonlinearity} for matchgate circuits with non-Gaussian gates (see also Ref.~\cite{ReOs24}), and the algorithm that we use is the fermionic counterpart of the dynamic Monte Carlo simulator of Ref.~\cite{Seddon2019magic} for Clifford circuits. The number of runs in Theorem~\ref{thm:robustness_trading} is a worst-case bound: it depends only on the angles $\alpha_i$ of the eliminated gates and holds for every input state. The overhead that is actually incurred depends on the input state and can be smaller; we determine it exactly (see below). In the following, we describe every step explicitly.

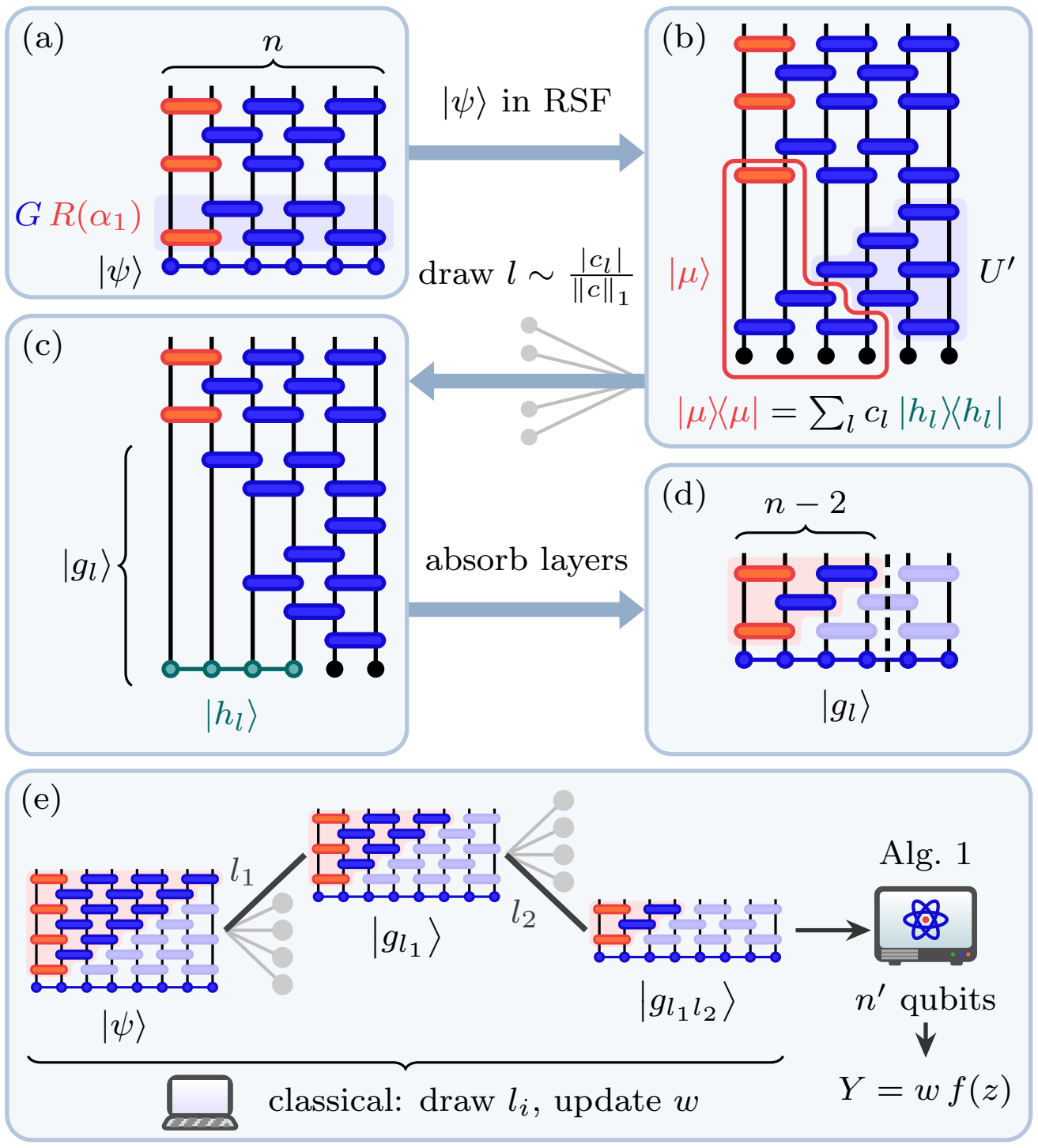
\begin{figure}
        \centering
        \begin{tikzpicture}[scale=0.78]
            \drawAlgorithmTwoFigure
        \end{tikzpicture}
        \caption{Width reduction for expectation values. \panelrange{a}{d} Elimination of the first resourceful gate. \panel{a} The first two layers $G\,\resgate(\alpha_1)$ (shaded) act on the input FGS $\ket\psi$. \panel{b} In the RSF of $\ket\psi$, $\resgate(\alpha_1)$ commutes with the MGC $U'$ (shaded) and acts only on the four-qubit state $\ket\mu$, a nonconvex mixture of five pure FGSs $\ket{h_l}$. \panel{c} With one term $\ket{h_l}$ in place of $\ket\mu$, the state after the first two layers is a pure FGS $\ket{g_l}$. \panel{d} The remaining circuit is two layers shorter, so that Algorithm~\ref{alg:lightcone} runs it on $n-2$ qubits. \panel{e} Algorithm~\ref{alg:nested} on $n=8$ qubits for $j=2$. The step shown in (a)--(d) is repeated $j$ times. In every step, a classical computer draws one of the five pure FGSs at random and updates the sampling weight $w$; the terms that are not drawn are indicated in gray. Only the circuit that remains after the last step is run on the quantum computer, on $n'=n-2j$ qubits, and yields the output $Y = w\,f(z)$. Averaging the outputs of many runs estimates the expectation value.}
        \label{fig:nested_sampling}
    \end{figure}

    We eliminate the resourceful gates iteratively, one at a time: at each step, we decompose the state that the next gate produces from the FGS sampled in the previous step. Each eliminated gate removes two qubits and two layers of the circuit. A resourceful gate can be eliminated by a decomposition in several ways. Here, we decompose the state that the gate produces, and not the gate itself. In contrast to a decomposition of the gate into Gaussian operations, as in Ref.~\cite{Hakkaku2022nonlinearity}, this is never more costly (see below). Decomposing the gate as a linear combination of Gaussian unitaries would require fewer runs, but the quantum computer would then no longer run a square EDBC on an FGS (see App.~\ref{app:unitary_decomposition}). For clarity, we first outline a single step, i.e., the case $n' = n-2$, which we also illustrate in Fig.~\ref{fig:nested_sampling}a--d. We then compute the decomposition that this step requires, state the full algorithm, and prove Theorem~\ref{thm:robustness_trading}. We conclude with several remarks.
    
    \emph{Single elimination step.}---Applying the first two layers of the circuit, which include the first resourceful gate, to the input FGS yields a non-Gaussian state $\ket\Phi$. We decompose this state into pure FGSs $\ket{g_l}$,
    \begin{equation}\label{eq:quasiprob_decomposition}
        \ketbra{\Phi} = \sum_l c_l \ketbra{g_l}, \qquad \sum_l c_l = 1,
    \end{equation}
    with real, possibly negative coefficients $c_l$. Applied to any $\ket{g_l}$, the remaining circuit is two layers shorter, so that Algorithm~\ref{alg:lightcone} requires two qubits fewer. To estimate $\mathbb{E}[f]$, we draw $l$ with probability $\abs{c_l}/\norm{c}_1$, where $\norm{c}_1 = \sum_l \abs{c_l}$, sample $z$ from the remaining circuit applied to $\ket{g_l}$, and record $\operatorname{sgn}(c_l)\, \norm{c}_1 f(z)$, whose expectation value is $\mathbb{E}[f]$. Decompositions of the form in Eq.~\eqref{eq:quasiprob_decomposition} are not unique. Since the recorded values are bounded by $\norm{c}_1$, Hoeffding's inequality shows that a number of runs proportional to $\norm{c}_1^2$ suffices for a given accuracy, and we therefore choose a decomposition with minimal 1-norm. This minimal 1-norm is $1 + 2\robustness(\ket\Phi)$, where the \emph{robustness of non-Gaussianity} $\robustness(\ket\Phi)$ is the minimal $s \geq 0$ such that $\ketbra{\Phi} = (1+s)\sigma^+ - s\sigma^-$ with convex combinations $\sigma^\pm$ of pure FGSs~\cite{ViTa99,deMelo2013power,Oszmaniec2014noisy}.\footnote{In the magic-state literature, the term robustness usually denotes the minimal 1-norm itself~\cite{Howard2017robustness}, which is $1 + 2\robustness$ in our notation. We follow the convention of Ref.~\cite{ViTa99}, since App.~\ref{sec:robustness_nongaussianity_state} relates $\robustness$ to the robustness of entanglement.}

    \emph{Decomposition.}---To compute the decomposition, we write the first two layers as $G\,\resgate(\alpha_1)$ (see Fig.~\ref{fig:nested_sampling}a), where the MGC $G$ collects all other gates, including $M_1$. Hence $\ket\Phi = G\,\resgate(\alpha_1)\ket\psi$. We write $\ket\psi$ in RSF\footnote{For illustration, we let the RSF act on $\ket{0^n}$. In general, $\ket{0^n}$ is replaced by a computational basis state $\ket{b}$. The state $\ket\mu$ below can then have even or odd parity. Both cases are treated in the same way; for simplicity, we present the even one (cf.\ App.~\ref{sec:robustness_nongaussianity_state}).}
    \[ \ket\psi = U'\, U_{23} U_{34} U_{12} \ket{0^n}, \]
    where $U_{12}$ and $U_{23}$ are the first two gates of the first diagonal, $U_{34}$ is the first gate of the second diagonal, and the MGC $U'$ contains all other gates of the RSF, which act on qubits $3, \ldots, n$ (see Fig.~\ref{fig:nested_sampling}b). Since $\resgate(\alpha_1)$ acts on the first two qubits, we obtain
    \begin{align*}
        \ket\Phi &= G\, U' \bigl(\ket\mu_{1234} \otimes \ket{0^{n-4}}_{5\ldots n}\bigr), \\
        \ket\mu &= \resgate(\alpha_1) U_{23} U_{34} U_{12} \ket{0000}.
    \end{align*} By Ref.~\cite{HeJo19}, there is a four-qubit MGC $V$ such that $V\ket\mu = \ket{\psi_\varphi} = \frac12\bigl(\ket{0000} + \ket{0011} + \ket{1100} + \ee^{\ii\varphi}\ket{1111}\bigr)$, where $V$ and $\varphi$ are efficiently computable. In App.~\ref{sec:robustness_nongaussianity_state}, we show that
    \[ \robustness(\ket{\psi_\varphi}) = \abs{\sin(\varphi/2)}, \]
    and give an explicit optimal decomposition $\ketbra{\psi_\varphi} = \sum_{l=1}^5 c_l \ketbra{h_l'}$ into five pure four-qubit FGSs $\ket{h_l'}$. The decompositions of $\ket\mu$ and $\ket\Phi$ then consist of the pure FGSs $\ket{h_l} = V^\dagger \ket{h_l'}$ and $\ket{g_l} = G\, U' \bigl(\ket{h_l} \otimes \ket{0^{n-4}}\bigr)$, respectively, with the same coefficients $c_l$.
    
    \emph{Full algorithm.}---Iterating the elimination of a single resourceful gate described above removes the resourceful gates one by one. To reach a given width $n'$, we eliminate the first $j = \lceil (n-n')/2 \rceil$ of them, which removes $2j$ qubits. To produce a single output sample $Y$, we adapt the dynamic Monte Carlo simulator of Ref.~\cite{Seddon2019magic} from stabilizer states to FGSs, using the exact decomposition derived above, and combine it with the width reduction of Algorithm~\ref{alg:lightcone}. Here, ``dynamic'' means that the decomposition at each step is computed for the state sampled so far.
    \begin{algo}[Width reduction by quasiprobability sampling]\label{alg:nested}\leavevmode
    \begin{itemize}
        \item Start from the input FGS, $\ket{g} = \ket\psi$, and initialize a variable $w = 1$ (called the sampling weight).
        \item For $i = 1, \ldots, j$ (classically): apply layers $2i-1$ and $2i$ to $\ket{g}$, compute the decomposition of the resulting state into five pure FGSs $\ket{g_l}$ with coefficients $c^{(i)}_l$ as above, and draw $l$ with probability $\abs{c^{(i)}_l}/\norm{c^{(i)}}_1$. Update $w \leftarrow \operatorname{sgn}(c^{(i)}_l)\, \norm{c^{(i)}}_1\, w$ and $\ket{g} \leftarrow \ket{g_l}$.
        \item Apply Algorithm~\ref{alg:lightcone} to the remaining $d'$ layers acting on $\ket{g}$, which uses $n'$ qubits on the quantum computer and yields the outcomes $z = (x, y)$.
        \item Output $Y = w\, f(z)$.
    \end{itemize}
    \end{algo}

    \emph{Proof of Theorem~\ref{thm:robustness_trading}.}---The analysis of the algorithm follows that of Ref.~\cite{Seddon2019magic}. Since the decomposition at each step is exact and the remaining circuit acts linearly on it, $\mathbb{E}[Y] = \mathbb{E}[f]$. In every step, there are five pure FGSs $\ket{g_l}$ with which the computation can continue, and the decomposition at step $i$ depends on the choices made at the earlier steps. We call a sequence of choices $(l_1, \ldots, l_j)$ a branch. The $5^j$ branches form a tree (Fig.~\ref{fig:nested_sampling}e). A run of Algorithm~\ref{alg:nested} follows a single branch, which is drawn step by step, and computes only the $j$ decompositions along this branch. Only the circuit at the end of the sampled branch is run on the quantum computer. By construction, this circuit is again a square EDBC acting on an FGS, of width $n-2j \leq n'$.

    We estimate $\mathbb{E}[f]$ by averaging $K$ independent outputs $Y_1, \ldots, Y_K$. On every branch, $\abs{Y} \leq \Gamma_{\max}$, where $\Gamma_{\max}$ is the maximum of $\prod_{i=1}^{j} \norm{c^{(i)}}_1$ over all branches. Hoeffding's inequality thus gives
    \[ \Pr\Bigl( \Bigl\lvert \frac1K \sum_{r=1}^K Y_r - \mathbb{E}[f] \Bigr\rvert > \epsilon \Bigr) \leq 2 \exp\Bigl( - \frac{K\epsilon^2}{2\Gamma_{\max}^2} \Bigr), \]
    so that $K = \lceil 2\Gamma_{\max}^2 \epsilon^{-2} \ln(2/\delta) \rceil$ repetitions suffice. Computing $\Gamma_{\max}$ would require enumerating all $5^j$ branches. Instead, we bound the robustness on every branch by its maximum over all pure FGSs: for every pure FGS $\ket{g}$,
    \[ \robustness\bigl(\resgate(\alpha)\ket{g}\bigr) \leq \abs{\sin 2\alpha}, \]
    as shown in App.~\ref{sec:robustness_nongaussianity_gate}. There, we determine this maximum in closed form, as well as the exact robustness for a given $\ket{g}$. The maximum is the counterpart of the magic capacity introduced in Ref.~\cite{Seddon2019magic} for Clifford circuits. Hence $\norm{c^{(i)}}_1 \leq 1 + 2\abs{\sin 2\alpha_i}$ on every branch, so that $\Gamma_{\max} \leq \Gamma_{n'}$, which yields the number of repetitions $K$ stated in Theorem~\ref{thm:robustness_trading}. Since every factor of $\Gamma_{n'}$ is at most $3$, with equality, e.g., for the CZ and the SWAP gates, $K$ grows at most exponentially in the number $n - n'$ of removed qubits. If $5^j \leq K$, however, $\Gamma_{\max}$ can be computed explicitly: enumerating the branches then costs no more than the classical processing that the $K$ runs require in any case. The number of runs is then set by $\Gamma_{\max}$ instead of its bound $\Gamma_{n'}$. The classical cost per output sample is $\mathcal{O}(n^3)$: eliminating a resourceful gate costs $\mathcal{O}(n^2)$, which is dominated by absorbing the $\mathcal{O}(n)$ gates of the two layers into the RSF~\cite{MoLa25}, and Algorithm~\ref{alg:lightcone} costs\footnote{We ignore here the cost of computing $f$.} $\mathcal{O}(n^3)$. This completes the proof of Theorem~\ref{thm:robustness_trading}.

    \emph{Remarks.}---We conclude with four remarks. First, our approach is analogous to the one of Ref.~\cite{BrSm16} in two respects: the computational model (PBCs there, square EDBCs here) is universal, and within the model, qubits can be removed at the cost of a larger number of runs. In both cases, the width that is reduced is that of the model, and not that of an arbitrary circuit that is compiled into it (see App.~\ref{app:pbc_comparison} for a detailed comparison).

    Second, a quasiprobability decomposition of the channel given by $\rho \mapsto \resgate(\alpha)\rho\resgate(\alpha)^\dagger$ into Gaussian unitary channels does not exist for $\sin 2\alpha \neq 0$. This can be seen as follows. In the Heisenberg picture, every real linear combination of Gaussian unitary channels maps $\majo{1}$ to a linear combination of single Majorana operators, whereas $\resgate(\alpha)^\dagger \majo{1} \resgate(\alpha)$ $= \cos 2\alpha\,\majo{1} - \ii \sin 2\alpha\,\majo{2}\majo{3}\majo{4}$ contains a product of three Majorana operators. Decompositions into general Gaussian operations, including projections, do exist~\cite{Hakkaku2022nonlinearity,ReOs24}, but applied to the Gaussian state on which the eliminated gate acts, any such decomposition yields a decomposition of the state with the same 1-norm. Decomposing the state directly is therefore never more costly, and it is less costly whenever the robustness of the resulting state is below the maximum $\abs{\sin 2\alpha}$ that the gate can generate from a pure FGS [see Eqs.~\eqref{eq:gate_robustness} and~\eqref{eq:gate_robustness_state}]. Fewer runs suffice if the gate itself (instead of the channel or the density matrix) is decomposed as a unitary, $\resgate(\alpha) = \cos\alpha\,\id + \ii\sin\alpha\, Z_1 Z_2$~\cite{Dias2026decompositions}. This requires modifications of the protocol that lead to circuits outside the computational model considered here. We discuss them in App.~\ref{app:unitary_decomposition}. There, the number of runs increases by a factor of at most $(1+\abs{\sin 2\alpha})^2 \leq 4$ per eliminated gate, instead of $(1+2\abs{\sin 2\alpha})^2 \leq 9$, where $1+\abs{\sin 2\alpha}$ is the \emph{Gaussian extent} of $\resgate(\alpha)$~\cite{DiKo24,ReOs24,Cudby2023gaussian,Dias2026decompositions}. This comes at the expense of an ancillary qubit and of preparing superpositions of two FGSs. 

    Third, as for Algorithm~\ref{alg:lightcone}, we work in the RSF, in which every FGS is represented by a circuit that prepares it. The reduction to a four-qubit state, on which the decomposition relies, can then be read off from the layout of this circuit (see Fig.~\ref{fig:rsf}a). Equivalently, it follows from the technique introduced in Ref.~\cite{BoRe04} (cf.\ App.~\ref{sec:robustness_nongaussianity_gate}), which does not refer to a particular representation of the FGS. After an elimination step, the gates of the next two layers are absorbed into the RSF. At every stage of the algorithm, the state at hand is thus given by a circuit that prepares it, in particular the state that is finally passed to the quantum computer.

    Fourth, since $1 + x \leq \ee^x$ and $\abs{\sin 2\alpha} \leq 2\abs{\alpha}$, we have $\Gamma_{n'}^2 \leq \exp\bigl(8 \sum_{i \leq j} \abs{\alpha_i}\bigr)$, where $j = \lceil (n-n')/2 \rceil$ is the number of eliminated resourceful gates. The bound depends only on the sum of the angles, and not on the number of gates over which this sum is distributed. For instance, for a Trotterized evolution under an impurity term $V Z_1 Z_2$, eliminating the resourceful gates of a time window $t_1$ costs at most a factor $\exp(8\abs{V} t_1)$, independently of the Trotter step (cf.\ Sec.~\ref{sec:continuous_time_simulation}). The Trotter error can thus be made arbitrarily small by decreasing the Trotter step, while the overhead in the number of runs never exceeds $\exp(8\abs{V} t_1)$. Only the classical cost grows, at most polynomially with the number of Trotter steps. A bound of the same form has been obtained for circuit cutting techniques applied to Trotterized evolutions~\cite{Harrow2025cuts}. In the present setting, the free part of the Hamiltonian generates a Gaussian evolution and does not contribute to the cost at all: the bound is set by the strength of the interaction and the length of the time window alone. We use this in Sec.~\ref{subsec:trading_early_time} to treat the early part of the evolution of an impurity model classically.

\subsection{Width reduction for local observables}\label{sec:width_reduction_local}

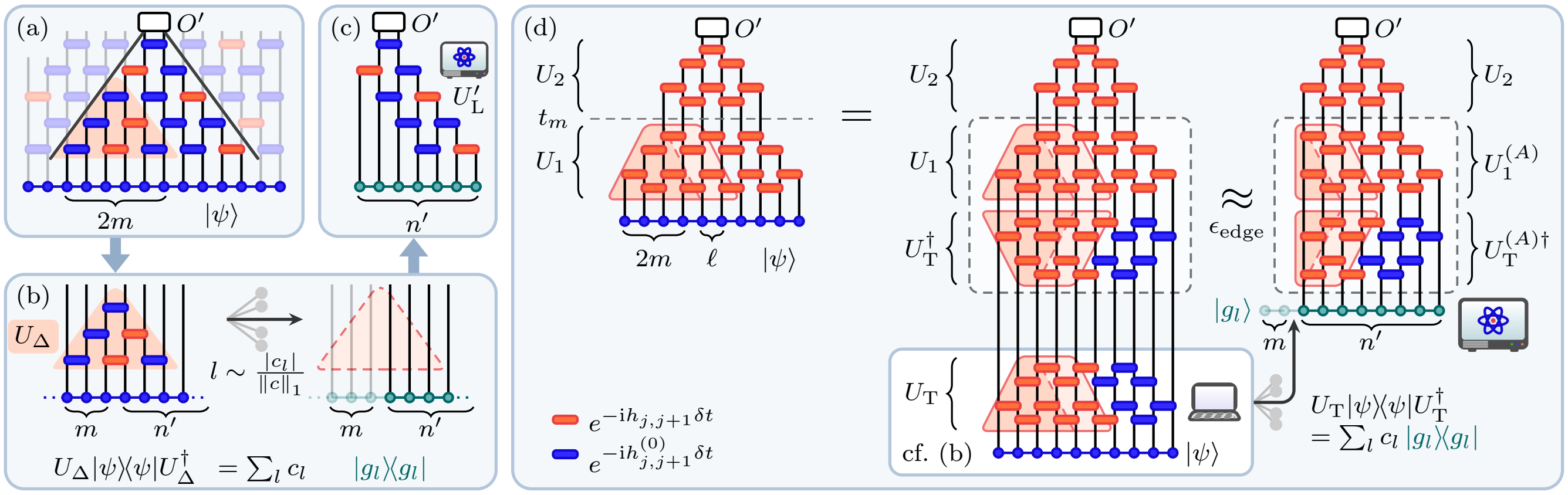
\begin{figure*}
    \centering
    \begin{tikzpicture}[scale=0.78]
        \drawLocalObservableFigure
    \end{tikzpicture}
    \caption{Width reduction for local observables. \panel{a} Resourceful gates may act anywhere in the circuit. Only the gates in the backward light cone of $O'$ (dark lines) contribute; they act on $n$ qubits. At one edge of the light cone, $2m$ input qubits span a triangle of gates (shaded). \panel{b} The gates of the triangle form the unitary $U_\Delta$. The state $U_\Delta\ket\psi$ is a nonconvex mixture of pure FGSs $\ket{g_l}$, one of which is sampled classically. \panel{c} The remaining gates of the light cone, $U'_\text{L}$, do not act on the $m$ outermost qubits. The quantum computer runs them on the reduced state of $\ket{g_l}$ on the other $n'=n-m$ qubits and measures $O'$. \panel{d} Width reduction at the edge of a physical light cone. Left: the Trotter circuit $U_\text{L}=U_2U_1$ in the backward light cone of $O'$, where every gate is the exponential of a possibly interacting local Hamiltonian term. Up to the time $t_m$, the backward light cone of all gates acting on the $m$ leftmost qubits (dark shading), enlarged by a margin of $\ell$ qubits (light shading), forms a trapezoid. Center: the same circuit with $U_\text{T}^\dagger U_\text{T}$ inserted, where $U_\text{T}$ is obtained from $U_1$ by replacing every gate that acts only on qubits outside the trapezoid with its non-interacting counterpart, which is an MG.
    As in (b), one term $\ket{g_l}$ of the nonconvex mixture $U_\text{T}\ket\psi$ is sampled classically. Right: the quantum computer prepares the reduced state of $\ket{g_l}$ on the other $n'$ qubits, applies $U_2U_1^{(\quantReg)}U_\text{T}^{(\quantReg)\dagger}$, which contains no gates on the $m$ removed qubits, and measures $O'$. For $\ell=\ell(\epsilon_\text{edge})$, 
    $U_1U_\text{T}^{\dagger}$ and $U_1^{(\quantReg)}U_\text{T}^{(\quantReg)\dagger}$ (boxed unitaries) differ by at most $\epsilon_\text{edge}$ in operator norm [Eq.~\eqref{eq:lightcone_edge_trunc_LR}].}
    \label{fig:local_observable}
\end{figure*}

In this subsection, we describe a further width-reduction scheme (see Fig.~\ref{fig:local_observable}). It applies to more general circuits, namely brickwork circuits in which any gate may be resourceful. For the output state, we estimate the expectation value of a local observable, i.e., we address task~III. The scheme builds on the core step of Sec.~\ref{sec:width_reduction_expectation}: the elimination of a single resourceful gate by decomposing the state that the gate produces from a pure FGS into a nonconvex mixture of pure FGSs. So far, we required the resourceful gates to act on the first two qubits. This, however, is not necessary, since an MGC can move a resourceful gate to any pair of neighboring qubits~\cite{Jozsa2008matchgates}. Hence, resourceful gates that act elsewhere on a pure FGS can be eliminated in the same way and at the same cost. By itself, this observation does not lead to a width reduction. However, as we show below, the width can be reduced if the measured observable is local.

We first fix the setup. We consider an arbitrary pure FGS $\ket\psi$, to which we apply a brickwork circuit $U$ in which any gate may be resourceful, and then measure a local observable $O = \id \otimes O'\otimes \id$. We decompose $U = U_\text{out} U_\text{L}$, where $U_\text{L}$ comprises the gates in the backward light cone of $O'$ and $U_\text{out}$ the remaining gates. We assume that the circuit is wide enough that this light cone does not reach its boundary. As is well known, to estimate $\bra\psi U^\dagger O\, U \ket\psi$, it suffices to prepare the reduced state $\rho$ of $\ket\psi$ on the qubits in the support of $U_\text{L}$ and to apply $U_\text{L}$ to it (see Fig.~\ref{fig:local_observable}a). Since $\rho$ is a mixed FGS, it can be prepared, for instance, by sampling its eigenstates, which are pure FGSs. In the following, $n$ denotes the number of qubits in the support of $U_\text{L}$.

Our main observation is that the width can be reduced below $n$, at the cost of a larger number of runs. To see this, we consider the $m$ outermost qubits at one edge of the light cone. The gates of $U_\text{L}$ that act on them, together with the gates in their backward light cones, form a triangle (see Fig.~\ref{fig:local_observable}a). We denote the product of these gates by $U_\Delta$ and the product of the remaining gates of $U_\text{L}$ by $U'_\text{L}$, so that $U_\text{L} = U'_\text{L} U_\Delta$. We now consider the state $U_\Delta\ket\psi$. As in Algorithm~\ref{alg:nested}, the resourceful gates of $U_\Delta$ can be eliminated one by one. Thus, we can decompose \[ U_\Delta \ketbra{\psi} U_\Delta^\dagger = \sum_l c_l \ketbra{g_l} \] into pure FGSs $\ket{g_l}$, where, for simplicity, the single index $l$ labels all branches of the elimination (see Fig.~\ref{fig:local_observable}b). By construction, $U'_\text{L}$ does not act on the $m$ outermost qubits. Hence every term $\ket{g_l}$ enters only through its reduced state on the remaining $n' = n - m$ qubits, and the quantum computer requires only $n'$ qubits: it prepares this reduced state, applies $U'_\text{L}$ and measures $O'$ (see Fig.~\ref{fig:local_observable}c). To estimate the expectation value $\bra\psi U^\dagger O\, U \ket\psi$, the states $\ket{g_l}$ are sampled as in Sec.~\ref{sec:width_reduction_expectation}. The cost analysis carries over: the number of runs is as in Theorem~\ref{thm:robustness_trading}, with $\Gamma_{n'}$ replaced by the product of $1 + 2\abs{\sin 2\alpha_i}$ over the resourceful gates in the triangle. Since the triangle contains $m(m+1)/2$ gates, the overhead depends on how many of them are resourceful, and in the worst case it is exponential in $m^2$. Note that the reduction can be applied at both edges of the light cone simultaneously. The $m$ qubits to be removed can thus be distributed between the two edges such that the overhead is minimal.

As in the case of task~I, the width-reduction scheme for task~III can be generalized so that it is not tied to light cones fixed by the circuit geometry, but rather to physical operator spreading. This is relevant, for example, when the circuit describes Trotterized dynamics under a local spin-chain Hamiltonian $H$. In continuous time, operator spreading under $H$ is subject to a Lieb--Robinson bound with some velocity $v$. This, in turn, implies that the expectation value of $O$ can be simulated, up to a controlled additive error $\epsilon_\text{LR}$, by restricting the evolution to a backward light cone of $O'$ with a slope $v$. Concretely, for a fixed simulation time $t$, we can divide $[0,t]$ into $\mathcal{O}(vt)$ time intervals and truncate $H$ in each of them according to Eq.~\eqref{eq:LocOp_LR_dist} (with $t$ replaced by the remaining evolution time, and $\epsilon$ chosen such that the errors from all truncation steps add up to $\epsilon_\text{LR}$). This restricted evolution $U_{\rm res}(t)$ can then be approximated by a product formula, such that the resulting circuit $U_\text{L}$ satisfies $\opnorm{U_\text{L}-U_{\rm res}(t)}\le\epsilon_\text{Trot}$ with a controlled Trotter error $\epsilon_\text{Trot}$. 

Let $n$ denote the number of qubits in the support of $U_\text{L}$. To show how the width can be reduced in this scenario, we use the example of a nearest-neighbor parity-preserving spin chain that maps to interacting fermions. The most general form of such a Hamiltonian is $H=\sum_jh_{j,j+1}$ with $h_{j,j+1}=h^{(0)}_{j,j+1}+V_jZ_jZ_{j+1}$, where $h^{(0)}_{j,j+1}$ is supported on qubits $j,j+1$ and is quadratic in Majorana operators. We define $J=\max_j\opnorm{h^{(0)}_{j,j+1}}$ and $V=\max_j|V_j|$, such that we can upper-bound the Lieb--Robinson velocity by $v=2\ee(J+V)$ (see Sec.~\ref{subsec:LR_bounds}).
For a first-order product formula with a time step of $\trot$, gates $e^{-\ii h_{j,j+1}\trot}$ are applied alternately at even $j$ and odd $j$. Since $h^{(0)}_{j,j+1}$ commutes with $Z_jZ_{j+1}$, each gate in $U_\text{L}$ can be written as $e^{-\ii h_{j,j+1}\trot}=e^{-\ii h^{(0)}_{j,j+1}\trot}\resgate(-V_j\trot)$, where $\resgate(\alpha)$ is defined in Eq.~\eqref{eq:def_resource_gate}.

We wish to remove $m$ qubits from an edge of the cone, assuming $m<vt$. We consider w.l.o.g.~the $m$ leftmost qubits, and denote the qubits we will keep by $\quantReg=\{m+1,\ldots,n\}$. Intuitively, we would like to decompose $U_\text{L}$ as before, by first applying all the gates that act on $\clasReg$ along with those in their backward light cones, and then applying the remaining gates in $U_\text{L}$. However, such a decomposition is no longer exact when one considers \emph{physical} light cones set by the velocity $v$. To control the approximation, we must add to the backward light cones a margin of $\ell$ qubits, such that the error is exponentially suppressed in $\ell$, as we detail below.

The circuit $U_\text{L}$ acts on $\clasReg$ only up to the time $t_m=m/v<t$, and accordingly we write $U_\text{L}=U_2U_1$, where $U_1$ contains all the layers up to time $t_m$. We define $U_\text{T}$ to be the circuit obtained from $U_1$ in the following way: at each time $\tau\le t_m$, we replace the resourceful gate $e^{-\ii h_{j,j+1}\trot}$ with the MG $e^{-\ii h^{(0)}_{j,j+1}\trot}$ at all $j>m+v(t_m-\tau)+\ell$.
In other words, all the resourceful gates in $U_\text{T}$ are contained in the trapezoid that is defined by the backward light cone of gates acting on $\clasReg$ enlarged by a margin of $\ell$ (cf.~Fig.~\ref{fig:local_observable}d). The idea underlying the protocol is that resourceful gates outside the trapezoid, when dressed by the Hamiltonian evolution, spread at a velocity of at most $v$, and thus approximately commute with all gates acting on $\clasReg$ (cf.~Eq.~\eqref{eq:LR_bound}). This, in turn, means that up to a controlled error, the gates acting on $\clasReg$ cancel out in $U_1 U_\text{T}^\dagger$, and $U_1$ can be decomposed as $U_\text{T}$ followed by a circuit acting only on $\quantReg$.

We now describe the precise width-reduction protocol. We define $U_1^{(\quantReg)}$ and $U_\text{T}^{(\quantReg)}$ to be the circuits obtained from $U_1$ and $U_\text{T}$ (respectively) by replacing all gates $e^{-\ii h_{j,j+1}\trot}$ that act on $\clasReg$ with identity gates. 
In App.~\ref{app:trotter_trunc}, we show that 
\begin{equation}\label{eq:lightcone_edge_trunc_LR}
    \opnorm{U_1 U_\text{T}^\dagger-U_1^{(\quantReg)} {U_\text{T}^{(\quantReg)}}^\dagger}\le \frac{C'Vm}{v}e^{-\ell},
\end{equation}
where $C'=(1-\ee^{-1})^{-1} < 2$. Defining $\ell(\epsilon)=\lceil\log(C'Vm/v\epsilon)\rceil$, we observe that choosing $\ell=\ell(\epsilon)$ ensures the approximation up to an error of $\epsilon$ in operator norm.

The width-reduction protocol then proceeds as before. Given the initial FGS $\ket{\psi}$ and an error bound $\epsilon_\text{edge}>0$, we define $U_\text{T}$ with $\ell=\ell(\epsilon_\text{edge})$ and write $U_\text{T} \ketbra{\psi} U_\text{T}^\dagger$ as a nonconvex mixture of pure FGSs $\ket{g_l}$, which we obtain by eliminating the resourceful gates appearing in $U_\text{T}$. For a sampled $\ket{g_l}$, we prepare its reduced state on $\quantReg$ on the quantum computer, requiring only $n'=n-m$ qubits. We then apply the circuit $U_2U_1^{(\quantReg)} {U_\text{T}^{(\quantReg)}}^\dagger$ on the quantum computer, and measure $O'$. This yields the expectation value $\bra\psi e^{\ii Ht} O\, e^{-\ii Ht} \ket\psi$ up to an error of $\epsilon_\text{LR}+2\epsilon_\text{Trot}+2\epsilon_\text{edge}$, in addition to the error of sampling from $U_\text{T} \ketbra{\psi} U_\text{T}^\dagger$. The latter is estimated according to Theorem~\ref{thm:robustness_trading}, where $\Gamma_{n'}$ is again replaced by the product of $1 + 2\abs{\sin 2\alpha_i}$ over the resourceful gates in $U_\text{T}$, which are contained in a trapezoid with a space-time area of $m(m+\ell(\epsilon_\text{edge}))/v$. Thus, the product is upper-bounded by $\exp\left[4Vm(m+\ell(\epsilon_\text{edge}))/v\right]$. Recalling that $\ell(\epsilon_\text{edge})$ is logarithmic in $m$, we observe that the runtime overhead is exponential in $Vm^2/v$, independently of the Trotter step.

It is illuminating to compare this runtime overhead to that of width reduction through circuit cutting~\cite{Peng2020circuits,Mitarai2021virtual,Piveteau2024knitting}, which would decompose the gates acting on the bond $(m,m+1)$ and simulate the first $m$ qubits separately from the rest, up to the time $t_m=m/v$. The Hamiltonian simulation scheme of Ref.~\cite{Harrow2025cuts} would achieve this with $\mathcal{O}(e^{4\zeta t_m})$ runtime overhead, where $\zeta \le J+V$ is the operator norm of the two-qubit part of $h_{m,m+1}$, whereas the overhead factor of our trading scheme is at most $e^{8V(m+\ell)t_m}$ (with $\ell$ logarithmic in $m$). These factors reflect the fact that circuit cutting eliminates gates along a line in space-time with an overhead set by the full coupling strength across the cut, while our scheme eliminates gates over an area in space-time but with an overhead that depends only on the interaction $V$. The bound on the overhead of our scheme is therefore smaller if $m+\ell\le\zeta/(2V)\le\frac{1}{2}(1+J/V)$, i.e., our scheme is suited to the weakly interacting regime $V\ll J$. Moreover, width reduction through circuit cutting requires the initial state to be a product state across the cut~\cite{Harrow2025cuts}; otherwise, the state has to be decomposed into such product states, with an additional sampling overhead. In our scheme, the entanglement of the initial FGS carries no additional sampling cost.

\section{Reducing device size in analog simulation of impurity models}\label{sec:continuous_time_simulation}

The width-reduction method of Sec.~\ref{sec:width_reduction_sampling} requires only that the unitary evolution operator can be written as $U = U_\text{nG} U_\text{G}$, where $U_\text{G}$ is Gaussian and $U_\text{nG}$ is supported on a subsystem $\quantReg$. The complement $\clasReg$ is then sampled classically, and the quantum device represents only $\quantReg$. This argument does not itself rely on the brickwork layout or on the spatial dimension. Moreover, if the unitaries $U_\text{G}$ and $U_\text{nG}$ are expressed in terms of their action on Majorana operators, then it applies directly to a subsystem $\quantReg$ of fermionic modes, without encoding them in qubits. In this section, we adapt this reduction method to the continuous-time counterpart of edge-doped circuits: the quench dynamics of impurity models, in which interactions are restricted to a small region. This extends the method to analog quantum simulation, including on platforms with native fermionic modes.

We consider a system of $n$ fermionic modes on a lattice of arbitrary spatial dimension, initially prepared in a pure FGS $\ket{\psi(0)}$. It then evolves under a Hamiltonian of the form $H=H_0+\Himp$, where $H_0$ is a local quadratic Hamiltonian, and $\Himp$ is 
an interacting impurity term, i.e., an even polynomial of degree at least four in the Majorana operators of $\mathcal{O}(1)$ adjacent modes.
Throughout this section, we assume for simplicity that $\Himp$ is time-independent. The generalization to a time-dependent impurity term is straightforward, as we show in App.~\ref{app:trunc_evolution_error}.

We show that the early-time dynamics of the system can be simulated approximately on a quantum device that represents only a subset of modes around the impurity. To achieve this, we fix the time $t$ and write $e^{-\ii Ht}=\dresgate(t)e^{-\ii H_0t}$, where the dressed evolution operator $\dresgate(\tau)=e^{-\ii H\tau}e^{\ii H_0\tau}$ satisfies
\begin{equation}\label{eq:dressed_evo_diff_eq}
    \frac{d}{d\tau}\dresgate(\tau)=-\ii\dresgate(\tau)\dHimp(\tau),
\end{equation}
with $\dHimp(\tau)=e^{-\ii H_0\tau}\Himp e^{\ii H_0\tau}$. Here, $\dHimp(\tau)$ is the impurity term dressed by the evolution under the free part of the Hamiltonian over a time $\tau$, and $\dresgate(\tau)$ is analogous to the product of dressed resourceful gates discussed in Sec.~\ref{sec:width_reduction_sampling} and App.~\ref{sec:dressed_gate_truncation_app}. Since $\dresgate(0)=\id$, Eq.~\eqref{eq:dressed_evo_diff_eq} implies that $\dresgate(t)$ acts nontrivially only on modes on which $\dHimp(\tau)$ acts for some $0\le\tau\le t$.

\begin{figure}
    \centering
    \begin{tikzpicture}[scale=0.78]
        \drawTruncatedEvolutionFigure
    \end{tikzpicture}
    \caption{Truncated evolution of an impurity model. 
    \panel{a} The evolution under $H = H_0 + \Himp$ (left) is equal to the free evolution followed by the dressed evolution $e^{-\ii Ht}e^{\ii H_0t}$ (center). Replacing $H_0$ in the dressed evolution by its truncation to the subsystem $\quantReg_t$, which yields $H_0^{(\quantReg_t)}$ and $H^{(\quantReg_t)} = H_0^{(\quantReg_t)} + \Himp$, approximates the evolution up to an error of $\epsilon$ in operator norm (right). \panel{b} By Eq.~\eqref{eq:trunc_error_bound}, the approximation error is bounded by the time integral of the operator norm of the difference between two dressed impurity terms (schematic): $\Himp$ (red sites) is dressed by the free evolution on all modes, $\dHimp(\tau)=e^{-\ii H_0\tau}\Himp e^{\ii H_0\tau}$ (left), or on $\quantReg_t$ alone (right). The two terms differ only through the tail beyond the light cone of the impurity (red line); in the first term, this tail crosses the boundary of $\quantReg_t$ (dashed). \panel{c} A classical computer samples the outcomes $y$ outside $\quantReg_t$ after the free evolution and applies the backward evolution under $H_0^{(\quantReg_t)}$ to the conditional state on $\quantReg_t$. The resulting state $\ket{\psi_y'}$ is prepared on a quantum simulator that represents only $\quantReg_t$, evolves under $H^{(\quantReg_t)}$, and yields the outcomes $x$.}
    \label{fig:truncated_evolution}
\end{figure}
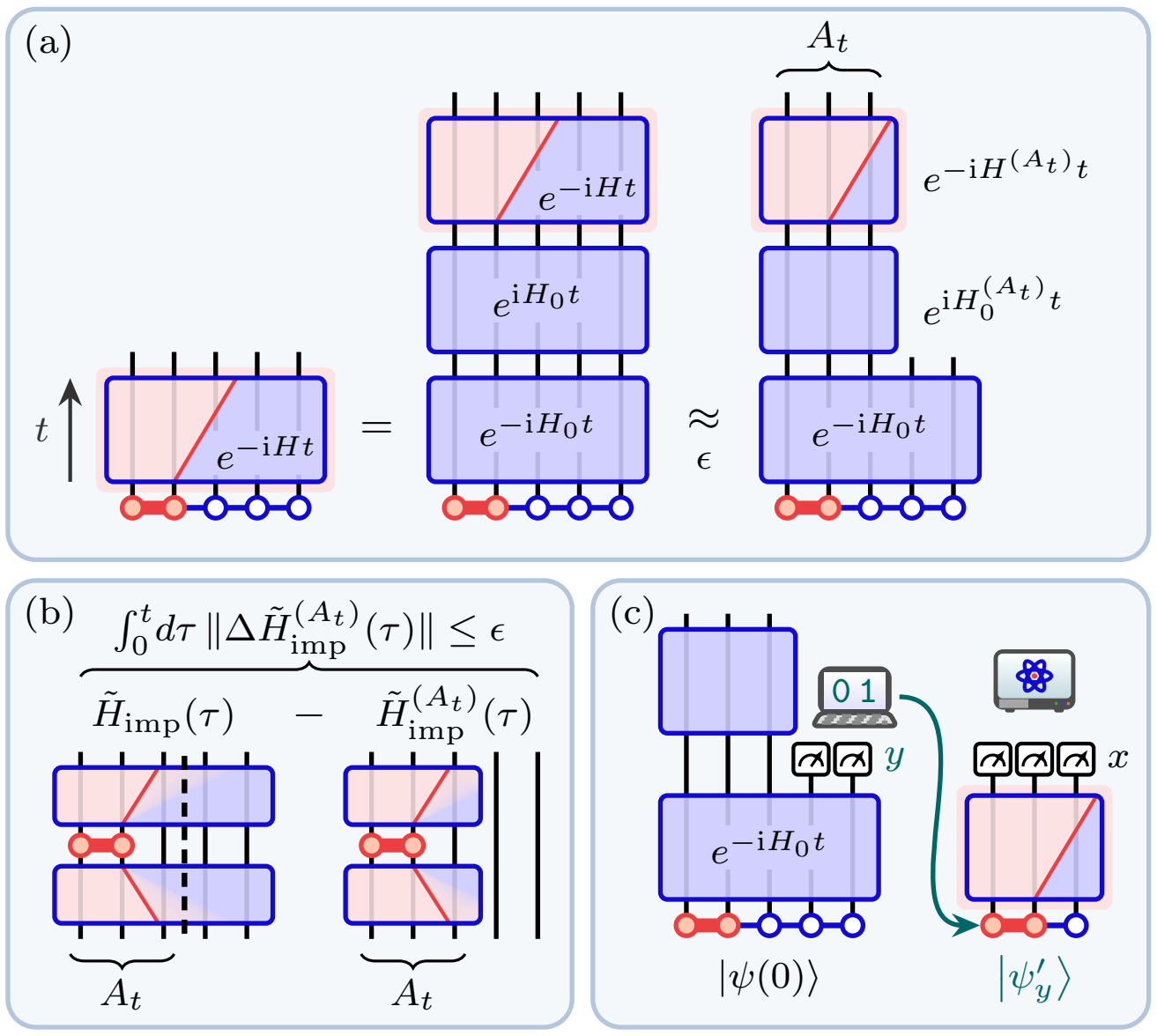

Let $\quantReg_t$ be a subsystem that contains the impurity, chosen such that $\dHimp(\tau)$ is approximately supported on $\quantReg_t$ for all $0\le\tau\le t$ (a precise criterion, which can be evaluated efficiently on a classical computer, is given in Sec.~\ref{subsec:trunc_error_bound}). Let $H_0^{(\quantReg_t)}$ denote the truncation of $H_0$ to $\quantReg_t$, i.e., the sum of its terms that involve only Majorana operators of modes in $\quantReg_t$, so that $H^{(\quantReg_t)}=H_0^{(\quantReg_t)}+\Himp$ is the Hamiltonian truncated to $\quantReg_t$. Then, as we will show, $\dresgate(t)$ is well approximated by $\dresgate^{(\quantReg_t)}(t)$, where we define
\[
    \dresgate^{(\quantReg_t)}(\tau) =  \exp\!\left[-\ii H^{(\quantReg_t)}\tau\right]\exp\!\left[\ii H_0^{(\quantReg_t)}\tau\right],
\]
a restricted dressed evolution operator that acts only on $\quantReg_t$ (Fig.~\ref{fig:truncated_evolution}a). This allows us to approximate the state of the system at time $t$ as
\begin{equation}\label{eq:approximate_state_trunc}
    \ket{\psi(t)}\approx\dresgate^{(\quantReg_t)}(t)\,e^{-\ii H_0t}\ket{\psi(0)}.
\end{equation}

Sampling the mode occupations of $\ket{\psi(t)}$ then proceeds as in Algorithm~\ref{alg:lightcone}, with $U_\text{G}=e^{-\ii H_0t}$ and $U_\text{nG}=\dresgate^{(\quantReg_t)}(t)$ (Fig.~\ref{fig:truncated_evolution}c). A classical computer samples the outcomes $y$ on $\clasReg_t$ from the FGS $e^{-\ii H_0t}\ket{\psi(0)}$, computes the conditional FGS $\ket{\psi_y}$ on $\quantReg_t$, and from it the FGS $\ket{\psi_y'}=\exp\!\left[\ii H_0^{(\quantReg_t)}t\right]\!\ket{\psi_y}$. The quantum device, which represents only $\quantReg_t$, prepares the state $\ket{\psi_y'}$, evolves it for time $t$ under $H^{(\quantReg_t)}$, and measures the occupations $x$ of the modes in $\quantReg_t$. None of these steps requires an encoding of the modes in qubits. If the simulation task is to measure an observable that is not diagonal in the occupation basis, the device may have to represent one additional mode outside $\quantReg_t$, which remains idle during the evolution (see App.~\ref{sec:extension_measurement}).

We emphasize that our simulation scheme differs in its scope from existing approaches to the dynamics of impurity models. Many classical simulation methods have been developed for this problem: some integrate out or compress the free-fermion bath to estimate observables supported on the impurity modes~\cite{Werner2009diagrammatic,Cohen2015taming,Ng2023realtime,Thoenniss2023efficient}, while others represent the state of the entire system in a suitably chosen basis or frame~\cite{Anders2005realtime,Ashida2018KondoDyn,Wu2025disentangling,Florens2025KondoDyn}. However, since such dynamics can in general encode universal quantum computation~\cite{Jiang2026impurity,Arunachalam2026impurity}, these classical methods are not expected to be efficient across all impurity models and evolution times. Hybrid quantum-classical schemes have been studied in the context of dynamical mean-field theory calculations, where the quantum device is used only to estimate the impurity Green's function~\cite{Bauer2016hybrid,Kreula2016nonlinear}, in contrast to the global sampling offered by our approach. Reference~\cite{Mele2025doped} provided numerical evidence that states generated by short-time dynamics of an impurity model can be efficiently learned on a quantum device. This learning procedure, however, relies on copies of the state of the full system, whereas our scheme samples from the state on a reduced device.

In the remainder of this section, we bound the error of the approximation in Eq.~\eqref{eq:approximate_state_trunc} (Sec.~\ref{subsec:trunc_error_bound}), and adapt our reduction method to the task of estimating expectation values of local observables (Sec.~\ref{subsec:reduction_general}). We then combine the method with the quasiprobability sampling of Sec.~\ref{sec:width_reduction_expectation} to remove additional modes from the quantum simulation at a runtime overhead (Sec.~\ref{subsec:trading_early_time}), and discuss concrete physical problems to which our scheme applies (Sec.~\ref{subsec:concrete_physical_scenarios}).

\subsection{Error bound for truncated evolution}\label{subsec:trunc_error_bound}
We now bound the error of the approximation in Eq.~\eqref{eq:approximate_state_trunc}, for a fixed time $t$ and an arbitrary subsystem $\quantReg$ that contains the impurity, with $H_0^{(\quantReg)}$, $H^{(\quantReg)}$ and $\dresgate^{(\quantReg)}(\tau)$ defined as above (with $\quantReg$ in place of $\quantReg_t$). The operator $\dresgate^{(\quantReg)}(\tau)$ satisfies Eq.~\eqref{eq:dressed_evo_diff_eq} once $\dHimp(\tau)$ is replaced with
\[
    \dHimpA(\tau)=e^{-\ii H_0^{(\quantReg)}\tau}\Himp e^{\ii H_0^{(\quantReg)}\tau},
\]
i.e., with the impurity term dressed by the evolution under the truncated free Hamiltonian.
Thus, the deviation between the two dressed evolution operators $\dresgate(\tau)$ and $\dresgate^{(\quantReg)}(\tau)$ is controlled by the difference between their generators,
\[
    \Delta\dHimpA(\tau)=\dHimp(\tau)-\dHimpA(\tau).
\]
More precisely, as we show in App.~\ref{app:trunc_evolution_error},
\begin{equation}\label{eq:trunc_error_bound}
    \opnorm{\dresgate(t)-\dresgate^{(\quantReg)}(t)}\le\int\limits_0^t d\tau\,\opnorm{\Delta\dHimpA(\tau)}.
\end{equation}
If the right-hand side is no larger than $\epsilon$, then the samples drawn from $\dresgate^{(\quantReg)}(t)\,e^{-\ii H_0t}\ket{\psi(0)}$ follow a distribution that is $\epsilon$-close, in total variation distance, to the output distribution of $\ket{\psi(t)}$ (see App.~\ref{sec:dressed_gate_truncation_app}), while expectation values of observables $O$ deviate by at most $2\epsilon\opnorm{O}$. Given $\epsilon$ and $t$, we can therefore choose $\quantReg_t$ as a minimal subsystem for which $\int_0^t d\tau\,\opnorm{\Delta\dHimpAt(\tau)}\le\epsilon$ (Fig.~\ref{fig:truncated_evolution}b).

Importantly, this choice of $\quantReg_t$ requires only efficient classical computation. To see this, let $\orth(\tau)$ and $\orth^{(\quantReg)}(\tau)$ denote the orthogonal matrices associated with the Gaussian unitaries $\exp(-\ii H_0\tau)$ and $\exp(-\ii H_0^{(\quantReg)}\tau)$, respectively.
Since $\Himp$ is a polynomial in Majorana operators, the dressed impurity terms $\dHimp(\tau)$ and $\dHimpA(\tau)$ are obtained from it by transforming these Majorana operators with $\orth(\tau)$ and $\orth^{(\quantReg)}(\tau)$, respectively.
By Lemma~\ref{lem:conjugated_majorana_product} of App.~\ref{sec:dressed_gate_truncation_app}, $\opnorm{\Delta\dHimpA(\tau)}$ is then bounded by a weighted sum of the distances between the corresponding columns of $\orth(\tau)$ and $\orth^{(\quantReg)}(\tau)$ (cf.~Eqs.~\eqref{eq:dressed_gate_truncation} and~\eqref{eq:simple_bound_involved_resourceful_gate}). To give an example, in the simple case of $\Himp = V \majo{1}\majo{2}\majo{3}\majo{4}$, the bound becomes
    \begin{equation*}
        \opnorm{\Delta\dHimpA(\tau)}\le\abs{V}\sum_{a=1}^{4}\Bigl(\sum_{l=1}^{2n}\bigl(\orth(\tau)-\orth^{(\quantReg)}(\tau)\bigr)_{la}^2\Bigr)^{1/2}.
    \end{equation*} 

In contrast to Sec.~\ref{sec:width_reduction_sampling}, where columns of the orthogonal matrix of a Gaussian unitary are truncated and orthonormalized, here the truncation is applied to the Hamiltonian $H_0$ itself. The resulting evolution is therefore again a Hamiltonian evolution. In particular, it is governed by the same local Hamiltonian as the full evolution, up to the omission of terms outside a certain region. An analog simulator can thus implement it directly.

The locality of $H_0$ guarantees that the radius of $\quantReg_t$ grows at most linearly with $t$. Indeed, applying Eq.~\eqref{eq:LR_truncation} to the evolution of $\Himp$ under $H_0$, we observe that there exist constants $v,\xi,C>0$, independent of the system size, such that
\begin{equation}\label{eq:Imp_diff_LR_bound}
    \opnorm{\Delta\dHimpA(\tau)}\le C\opnorm{\Himp}\,e^{\left(v\tau-{\rm dist}\left(X_{\rm imp},\clasReg\right)\right)/\xi},
\end{equation}
where $X_{\rm imp}$ denotes the support of $\Himp$. Integrating over $\tau$, we find that for the right-hand side of Eq.~\eqref{eq:trunc_error_bound} to be no larger than $\epsilon$, it suffices to choose $\quantReg_t$ so that
\begin{equation}\label{eq:ImpOpSpread_truncation_dist}
    {\rm dist}\left(X_{\rm imp},\clasReg_t\right)\ge vt+\xi\log\!\left(\frac{C\xi\opnorm{\Himp}}{v\epsilon}\right).
\end{equation}
The Lieb--Robinson bound that underlies Eq.~\eqref{eq:Imp_diff_LR_bound} is generally loose, meaning that the minimal $\quantReg_t$ can be much smaller. For instance, if $H_0$ is an Anderson-localized chain, we may use the fact (see Sec.~\ref{subsec:LR_bounds}) that there exist constants $C_{\rm loc},\xi_{\rm loc}>0$, independent of $\quantReg$, such that
\[
\opnorm{\Delta\dHimpA(\tau)}\le C_{\rm loc}\opnorm{\Himp}\,\tau\,e^{-{\rm dist}\left(X_{\rm imp},\clasReg\right)/\xi_{\rm loc}},
\]
on average over the disorder. We therefore deduce through Eq.~\eqref{eq:trunc_error_bound} that $\quantReg_t$ needs to grow only logarithmically with $t$ in this case (cf.~Sec.~\ref{sec:numerics}).

\subsection{Estimating expectation values of local observables}\label{subsec:reduction_general}
When the aim of the quantum simulation is to estimate expectation values of local observables evolving under a local impurity Hamiltonian on a $D$-dimensional lattice, the truncated evolution scheme of Sec.~\ref{subsec:trunc_error_bound} leads very generally to a significant reduction in the necessary number of modes implemented on the quantum simulator, as we now show. This reduction comes on top of the standard locality approximation that arises from the Lieb--Robinson bound. Throughout, we consider an observable $O_X$ supported on a local subsystem $X$, for which we want to estimate ${\left\langle O_X\right\rangle}_t=\bra{\psi(t)}O_X\ket{\psi(t)}$, where w.l.o.g.~$\opnorm{O_X}=1$,  and we fix the simulation time $t$.

\begin{figure}
    \centering
    \begin{tikzpicture}[scale=0.78]
        \drawLightConeProtocolFigure
    \end{tikzpicture}
    \caption{Estimating a local observable in an impurity model. 
    \panel{a} The forward light cone of $\Himp$ (red lines) and the backward light cone of $O_X$ (dark lines) intersect at the times $\tau_1$ and $\tau_2$ (the corrections $\ell_{\rm f}$ and $\ell_{\rm b}$ to the light-cone edges are not shown). By locality of the Hamiltonian [Eq.~\eqref{eq:LR_truncation}], ${\left\langle O_X\right\rangle}_t$ can be approximated by truncating the Hamiltonian to the subsystem $B_1$ starting from $\tau_1$, and then to the subsystem $B_2\subset B_1$ starting from $\tau_2$ [$B_1$ and $B_2$ are defined in Eq.~\eqref{eq:trunc_subsystems}]. Under this truncated evolution, the state outside $B_1$ remains approximately Gaussian up to $\tau_1$, and the same applies to the state outside $B_2$ up to $\tau_2$.
    \panel{b}~The simulation protocol. A classical computer applies $G_0$ and $G_1$ of Eq.~\eqref{eq:trunc_gaussian_unitaries} to $\ket{\psi(0)}$, traces out the modes outside $B_2$, applies $G_2^\dagger$, and samples an eigenstate $\ket{g}$ of the resulting state $\tilde{\rho}_{B_2}$. The quantum simulator represents only $B_2$: it evolves $\ket{g}$ with $H^{(B_2)} = H_0^{(B_2)} + \Himp$ for the time $t$ and measures $O_X$.}
    \label{fig:impurity_lightcones}
\end{figure}
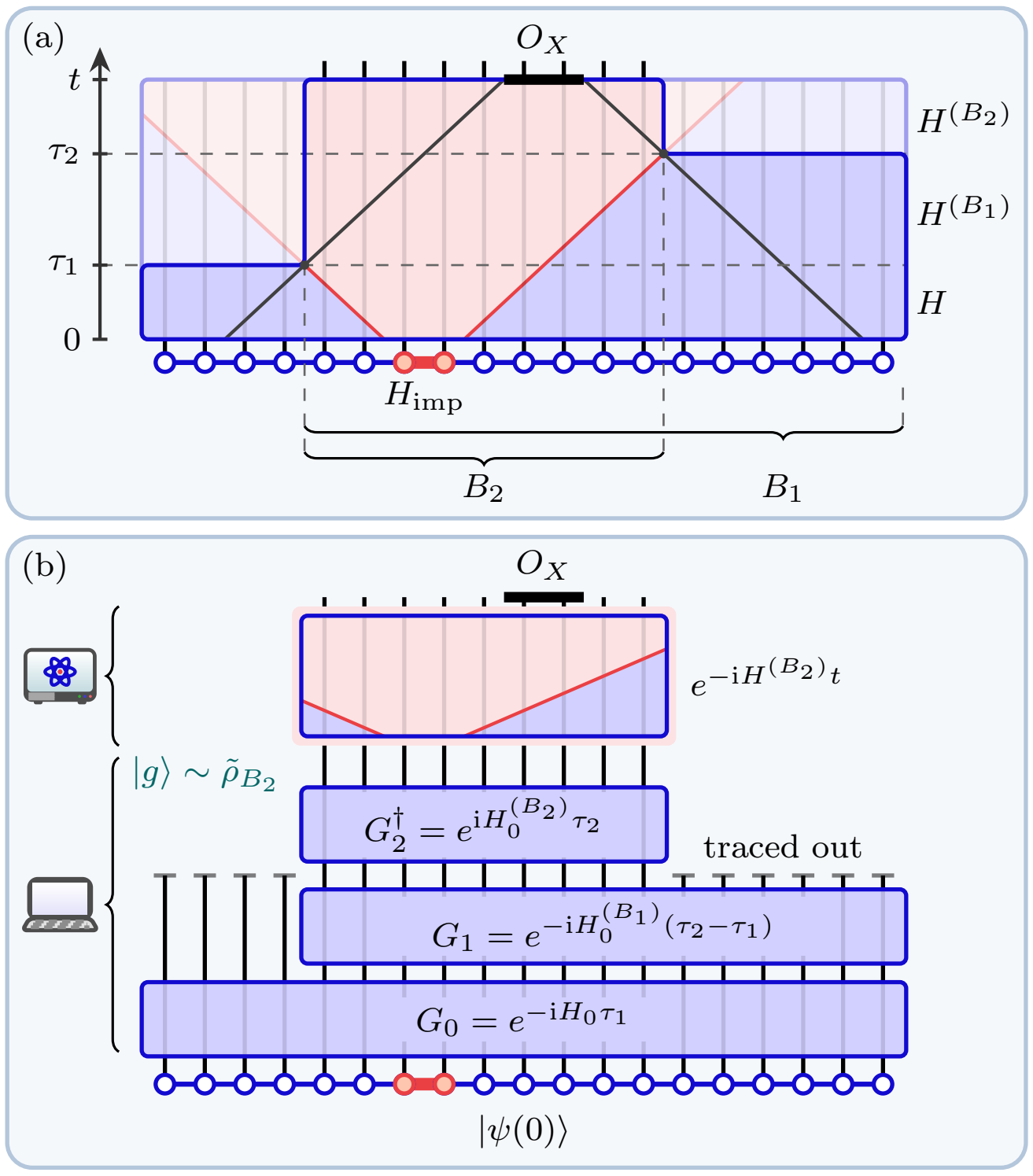

As explained in Sec.~\ref{subsec:LR_bounds}, because the Hamiltonian $H=H_0+\Himp$ is local, it can be truncated to a backward light cone of $X$ at the cost of a controlled error in ${\left\langle O_X\right\rangle}_t$. This backward light cone consists of subsystems $B_{X,t-\tau}$, for $0\le\tau\le t$, that contain $X$ and obey  Eq.~\eqref{eq:LocOp_LR_dist}. Independently, we established that the operator spreading of $\dHimp(\tau)$ under $H_0$ up to time $t$ determines a subsystem $\quantReg_t$ to which $H$ can be truncated while still allowing for an approximate simulation of $\ket{\psi(t)}$. When the evolution is restricted to the backward light cone of $X$, $\dHimp(\tau)$ can only spread within the intersection of this light cone with the forward light cone of $\Himp$ (see Fig.~\ref{fig:impurity_lightcones}a). This intersection will be generically supported on fewer modes than $B_{X,t}$, which is the subsystem that the simulator would have to represent based on locality alone. The reduction in the required number of modes depends on the location of $X$ relative to $\quantReg_t$, the size of the impurity, the spatial dimension, and the scaling of operator spreading with time.

To illustrate the power of our approach using a simple example, we now outline the simulation protocol and assess the mode-count reduction for a one-dimensional Hamiltonian with ballistic operator spreading. We consider a lattice with sites at locations $x=-L,-L+1,\ldots,L$, and assume that $\Himp$ is supported on $\mathcal{O}(1)$ sites centered around $x=0$. Let $v$ be a Lieb--Robinson velocity for $H_0$ and $H$. Then, from Eq.~\eqref{eq:ImpOpSpread_truncation_dist}, there exists a time-independent constant $\corrLRfor[\epsLRfor]$ so that we can efficiently truncate the simulation to $\quantReg_t=\left[-vt-\corrLRfor[\epsLRfor],vt+\corrLRfor[\epsLRfor]\right]$ within an error of $\epsLRfor>0$ in operator norm between the evolution operators.
For the observable of interest $O_X$, let us write $X=\left[a,b\right]$. Equation~\eqref{eq:LocOp_LR_dist} implies we can estimate ${\left\langle O_X\right\rangle}_t$ up to an error of $\epsLRback>0$ by truncating the evolution to $B_{X,t}=\left[a-vt-\corrLRback[\epsLRback],b+vt+\corrLRback[\epsLRback]\right]$, where $\corrLRback[\epsLRback]$ is again a time-independent constant.

Consider the case where $X\subset \quantReg_t$, and let $\epsLRfor,\epsLRback>0$.
We define the times $\tau_1,\tau_2$ such that $-v\tau_1-\corrLRfor[\epsLRfor]=a-v(t-\tau_1)-\corrLRback[\epsLRback]$ (i.e., the left edges of $\quantReg_{\tau_1}$ and $B_{X,t-\tau_1}$ coincide) and  $v\tau_2+\corrLRfor[\epsLRfor]=b+v(t-\tau_2)+\corrLRback[\epsLRback]$ (i.e., the right edges of $\quantReg_{\tau_2}$ and $B_{X,t-\tau_2}$ coincide). That is, $\tau_1$ and $\tau_2$ are the intersection times of the two light cones, and we assume that they lie inside $[0,t]$\footnote{If $X$ is sufficiently close to the boundary of $\quantReg_t$, $\tau_1$ or $\tau_2$ as defined above might lie outside $[0,t]$. In that case, we can replace it with the nearest boundary of $[0,t]$, and the protocol remains valid along with its error bound.}; see Fig.~\ref{fig:impurity_lightcones}a.
We assume w.l.o.g.~that $\tau_1\le\tau_2$, and define the following subsystems\footnote{If $\tau_1>\tau_2$, we define $B_1=\left[-L,v\tau_2+\corrLRfor[\epsLRfor]\right]$ instead, and the roles of $\tau_1$ and $\tau_2$ are interchanged in what follows.}:
\begin{align}\label{eq:trunc_subsystems}
    B_1&=\left[-v\tau_1-\corrLRfor[\epsLRfor],L\right],\nonumber\\
    B_2&=\left[-v\tau_1-\corrLRfor[\epsLRfor],v\tau_2+\corrLRfor[\epsLRfor]\right].
\end{align}
The idea of the simulation protocol is to break down the evolution into three stages set by the times $0\le\tau_1\le\tau_2\le t$, and within the last two stages truncate the Hamiltonian first by using the locality-guaranteed backward light cone, and then by relying on the spread of non-Gaussianity. The truncation regions that result from this procedure are the two subsystems appearing in Eq.~\eqref{eq:trunc_subsystems}.

To specify the concrete simulation protocol, we also define the following Gaussian unitaries:
\begin{equation}\label{eq:trunc_gaussian_unitaries}
    G_0 = e^{-\ii H_0\tau_1},
    \,G_1 = e^{-\ii H_0^{(B_1)}(\tau_2-\tau_1)},
    \,G_2 =  e^{-\ii H_0^{(B_2)}\tau_2}.
\end{equation}
The simulation protocol to estimate ${\left\langle O_X\right\rangle}_t$ then proceeds as follows (see Fig.~\ref{fig:impurity_lightcones}b).
\begin{algo}[Truncated evolution for local observables]\label{alg:local_observable}\leavevmode
\begin{itemize}
    \item (classically) Given the initial FGS $\ket{\psi(0)}$, compute the reduced state  $\tilde{\rho}_{B_2}=G_2^{\dagger}\Tr_{\bar{B}_2}\!\left[G_1G_0 \ket{\psi(0)}\bra{\psi(0)} G_0^{\dagger}G_1^{\dagger}\right]G_2$.
    \item (classically) Sample from $\tilde{\rho}_{B_2}$ an eigenstate $\ket{g}$, which is a pure FGS.\footnote{In contrast to Algorithm~\ref{alg:lightcone} and its continuous-time version, the modes outside the simulated region are traced out here instead of being measured, since $O_X$ is supported inside $B_2$ and their outcomes are not needed. Measuring the outside modes and conditioning on the outcomes $y$ would yield another decomposition of the same reduced state into pure FGSs, and hence the same expectation value.}
    \item (quantum) On a device representing the modes in $B_2$, prepare $\ket{g}$ and evolve with the Hamiltonian $H_0^{(B_2)}+\Himp$ for time $t$, then measure $O_X$.
\end{itemize}
\end{algo}
Instead of the second step, one can alternatively prepare the mixed state $\tilde{\rho}_{B_2}$ directly on the quantum device. Upon repeated sampling, this protocol yields ${\left\langle O_X\right\rangle}_t$ within an error of $2\epsLRfor+\epsLRback$ (up to statistical uncertainty). The derivation of Algorithm~\ref{alg:local_observable} and the proof of the error bound appear in App.~\ref{app:trunc_local_observable}.

To estimate ${\left\langle O_X\right\rangle}_t$ within an error of $\epsilon$, this protocol thus requires a device with a number of modes that is equal to $|B_2|=vt+\frac{1}{2}(b-a)+\corrLRfor[\epsLRfor]+\corrLRback[\epsLRback]$, such that $2\epsLRfor+\epsLRback\le\epsilon$. This is to be contrasted with $|B_{X,t}|=2vt+b-a+2\corrLRback[\epsilon]$, the number of modes that is necessary if one relies on locality alone. As the corrections $\ell_{\rm f}$ and $\ell_{\rm b}$ depend logarithmically on the error bounds and can be assumed to be small relative to $vt$, we observe that our protocol amounts to reducing the number of necessary modes by a multiplicative factor that is close to $2$. This reduction factor can be derived simply from the intersection points of the idealized forward and backward light cones. More generally, in $D$ dimensions, the same geometric argument reveals a reduction by a multiplicative factor close to $2^D$. If $X$ is supported also outside the forward light cone of $\Himp$, then the reduction factor becomes even larger (though one might need to keep one additional mode if $O_X$ is not diagonal in the occupation basis; see App.~\ref{sec:extension_measurement}).

We remark that the expected mode-count reduction stated above assumes a scenario of a \textit{global} quench, i.e., that the initial state $\ket{\psi(0)}$ is not a stationary state of $H_0$. In the case of a \textit{local} quench, the state of the system remains approximately constant outside the forward light cone of $\Himp$, meaning that the truncation of the evolution to the intersection between the forward light cone of $\Himp$ and the backward light cone of $X$ already stems directly from the Lieb--Robinson bound. Thus, for estimating expectation values in local quenches, our method reduces the necessary mode count only if the observable of interest is supported outside the forward light cone of $\Himp$.

\subsection{Trading mode count for runtime}\label{subsec:trading_early_time}

In this subsection, we combine the truncated evolution with the quasiprobability method of Sec.~\ref{sec:width_reduction_expectation}, which removes an initial time window from the quantum simulation altogether. We consider the task of estimating the expectation value of a function $f$ of the measurement outcomes at time $t = t_1 + t_2$, where $f$ takes values in $[0,1]$. We illustrate the scheme for the impurity term $\Himp = -V Z_1 Z_2$, for which $e^{-\ii\Himp\tau}$ is the resourceful gate $\resgate(V\tau)$. We show that the quantum simulator then only has to represent the region $\quantReg_{t_2}$ and to evolve for the time $t_2$, instead of $\quantReg_t$ and $t$, if the number of runs is increased by a factor of at most $e^{8\abs{V}t_1}$.

\begin{figure}
    \centering
    \begin{tikzpicture}[scale=0.78]
        \drawTradingEarlyTimeFigure
    \end{tikzpicture}
    \caption{Trading mode count for runtime in an impurity model. Left: the evolution under $H$ for the time $t=t_1+t_2$. Center: up to $t_1$, the evolution is approximated by a product formula, i.e., a circuit that alternates free evolution and resourceful gates (white box), followed by the evolution for $t_2$ (dashed box). Right: a classical computer eliminates the resourceful gates with Algorithm~\ref{alg:nested}, and samples a pure FGS $\ket{g}$ (see Fig.~\ref{fig:nested_sampling}e). The evolution for $t_2$ is then replaced by its truncation to $\quantReg_{t_2}$, which the quantum simulator applies to an input state $\ket{\psi_y'}$ computed from $\ket{g}$ (cf.~Fig.~\ref{fig:truncated_evolution}). The quantum simulator thus represents only $\quantReg_{t_2}$ and evolves only for the time $t_2$, while the evolution up to $t_1$ is treated classically, at the cost of more runs. The product formula, the truncation and the finite number of runs each contribute an error of at most $\epsilon$.}
    \label{fig:trading_early_time}
\end{figure}
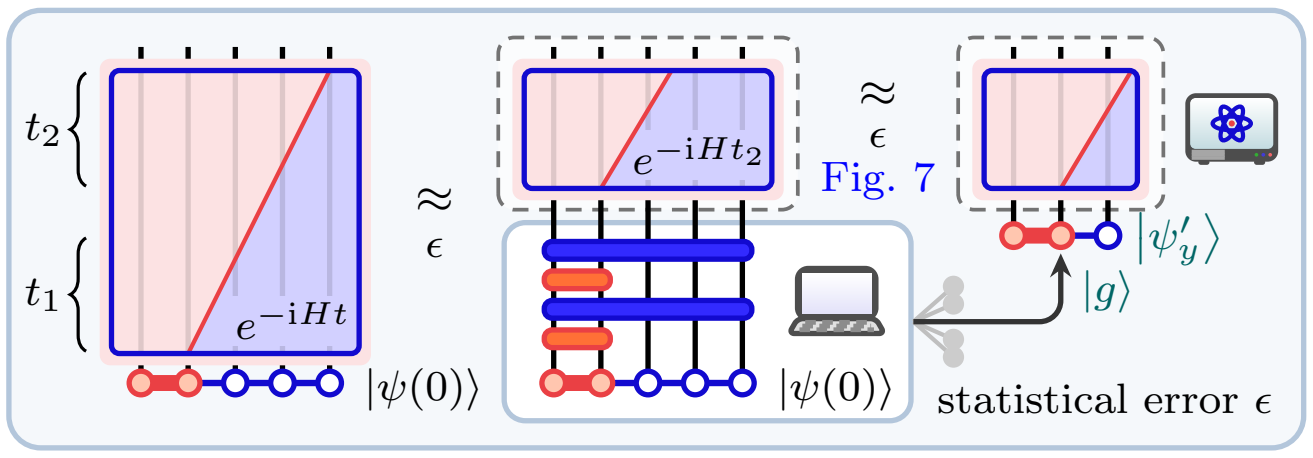

The protocol is as follows (see Fig.~\ref{fig:trading_early_time}). We approximate the evolution up to time $t_1$ by a product formula with $N$ steps, e.g., $\bigl(e^{-\ii H_0t_1/N}\,\resgate(Vt_1/N)\bigr)^N$, and denote the resulting state by $\ket{\Phi}$. As in Algorithm~\ref{alg:nested}, we eliminate all $N$ resourceful gates of this circuit classically\footnote{Algorithm~\ref{alg:nested} uses the RSF and assumes that the resourceful gates act on the first two qubits. For an impurity located elsewhere, the modes are relabeled accordingly, which is unproblematic since this step is entirely classical.}, at a cost of $\mathcal{O}(Nn^3)$ per run. For a single branch, this yields a pure FGS $\ket{g}$ and a sampling weight $w$ with $\abs{w} \le \Gamma$, where $\Gamma = \bigl(1+2\abs{\sin(2Vt_1/N)}\bigr)^N \le e^{4\abs{V}t_1}$. The state $\ket{g}$ then serves as the initial state for the remaining evolution $U = e^{-\ii Ht_2}$, which is simulated as described above, i.e., $U$ is replaced by $U' = \dresgate^{(\quantReg_{t_2})}(t_2)\,e^{-\ii H_0t_2}$. The output of a single run is $Y = w f(z)$, where $z$ denotes the measurement outcomes.

We now bound the error of the estimate $\bar{Y}$, i.e., of the average of $K$ outputs. We denote by $\mathbb{E}_{\ket{\phi}}[f] = \sum_z f(z)\abs{\braket{z}{\phi}}^2$ the expectation value of $f$ for the measurement outcomes of a state $\ket{\phi}$. The quasiprobability decomposition reproduces $\ketbra{\Phi}$ exactly, and the same unitary $U'$ is applied in every branch, so that by linearity $\mathbb{E}[Y] = \mathbb{E}_{U'\ket{\Phi}}[f]$. Hence
\begin{equation}\label{eq:combined_error}
\begin{split}
    \abs{\bar{Y} - \mathbb{E}_{\ket{\psi(t)}}[f]} \le{}& \abs{\bar{Y} - \mathbb{E}_{U'\ket{\Phi}}[f]} \\
    &+ \abs{\mathbb{E}_{U'\ket{\Phi}}[f] - \mathbb{E}_{U\ket{\Phi}}[f]} \\
    &+ \abs{\mathbb{E}_{U\ket{\Phi}}[f] - \mathbb{E}_{\ket{\psi(t)}}[f]} ,
\end{split}
\end{equation}
where the three terms are the statistical error, the truncation error and the error of the product formula. Each of them is at most $\epsilon$ under the following conditions. For the first term, this holds with probability at least $1-\delta$ if $K = \lceil 2\Gamma^2\epsilon^{-2}\ln(2/\delta) \rceil$, by Hoeffding's inequality as in Theorem~\ref{thm:robustness_trading}. For the second term, it holds if $\quantReg_{t_2}$ is chosen such that $\int_0^{t_2}d\tau\opnorm{\Delta\dHimpA(\tau)}\le\epsilon$, since then $\opnorm{U-U'}\le\epsilon$ by Eq.~\eqref{eq:trunc_error_bound}. For the third term, it holds if the number of Trotter steps $N$ is chosen such that the product formula deviates from $e^{-\ii Ht_1}$ by at most $\epsilon$ in operator norm (see Sec.~\ref{sec:numerics}). In the last two cases, we used that the operator-norm distance of two unitaries bounds the total variation distance of their output distributions. The total error is thus at most $3\epsilon$, with $K = \mathcal{O}\bigl(e^{8\abs{V}t_1}\epsilon^{-2}\log(1/\delta)\bigr)$ runs. Since the bound on $\Gamma$ holds for every $N$, a finer product formula increases only the classical cost, not the number of runs.

\subsection{Relevant physical problems}\label{subsec:concrete_physical_scenarios}

So far, we have described the general advantages our truncation method offers for quantum simulation of impurity quenches. To demonstrate the power of this approach in more concrete terms, we now relate it to potential experiments that would probe pertinent quantum many-body nonequilibrium phenomena, which are connected to long-studied questions in condensed matter theory. In all of the examples we survey, our method extends the effective scale of the simulated system, following the reasoning of the preceding subsections.

Various global quench experiments corresponding to our setup can shed light on how free-fermion far-from-equilibrium dynamics is modified by local interacting perturbations. A natural object to study in this context is the Loschmidt amplitude~\cite{Peres1984Loschmidt,Gorin2006Loschmidt}, i.e., the overlap between the state evolving under the impurity Hamiltonian and the state evolving in the absence of the impurity:
\[
    {\cal L}(t)=\bra{\psi(0)}e^{\ii H_0t}e^{-\ii Ht}\ket{\psi(0)}.
\]
The overlap ${\cal L}(t)$ typically decays with $t$, an effect that can be seen as a generalization of the Anderson orthogonality catastrophe scenario~\cite{Anderson1967ortho}. In the traditional formulation of the orthogonality catastrophe, the initial state is assumed to be the Fermi-sea ground state of $H_0$; this local quench leads to a universal power-law decay of ${\cal L}(t)$~\cite{Nozieres1969singularities}, which encodes the low-energy response of the system to a local perturbation. In contrast, the decay of ${\cal L}(t)$ following a global quench captures the inherent sensitivity of the dynamics to such perturbations~\cite{Schiro2014ortho,Lupo2017Loschmidt}. For instance, its functional dependence on $t$ may distinguish between extended and localized phases of the many-body system~\cite{Vardhan2017Loschmidt}.

The Loschmidt amplitude experiment can be implemented by adapting the Ramsey interferometry approach of Ref.~\cite{Knap2012ortho}, which originally considered a local quench with a non-interacting impurity potential. This can be done by adding two fermionic ancilla modes to the system, with their associated Majorana operators denoted by $\gamma_1^a,\gamma_2^a,\gamma_3^a,\gamma_4^a$. The ancilla modes are initialized in the state $\frac{1}{\sqrt{2}}\left(\ket{00}+\ket{11}\right)$ (so that the total initial state is still Gaussian), and we replace the original impurity term $\Himp$ in the Hamiltonian with $\frac{1}{2}(1-\ii\gamma_1^a\gamma_2^a)\Himp$ (enlarging its support by a single mode). Evolving the system under the resulting Hamiltonian for a time $t$, the desired overlap can be directly obtained from the expectation values of local observables:
\[
    {\rm Re}{\cal L}(t) = -\left\langle \ii\gamma_2^a\gamma_3^a\right\rangle,\quad{\rm Im}{\cal L}(t)=-\left\langle \ii \gamma_1^a\gamma_3^a\right\rangle.
\]
The approach of Sec.~\ref{subsec:reduction_general} can then be used to reduce the number of modes required for the simulation.

Furthermore, by sampling from the state $e^{-\ii Ht}\ket{\psi(0)}$, one can study subsystem and global properties that trace the thermalization induced by the interacting impurity. Early-time relaxation in the vicinity of the impurity can be probed by sampling a subsystem containing it, for which entanglement dynamics can be extracted through randomized measurement techniques~\cite{Elben2018renyi,Brydges2019probing,Elben2019statistical,Elben2023randomized}. The global sampling facilitated by our approach can also be used to study the local projected ensemble of the subsystem, illuminating stronger notions of thermalization~\cite{Ho2022ProjectedEnsemble,Cotler2023ProjectedEnsemble,Bejan2025DeepThermalization}. By measuring two-point correlation functions, 
one may also characterize the deviation of the system from free-fermion dynamics through quantities that depend on the covariance matrix and capture fermionic non-Gaussianity~\cite{Sierant2026nongaussianity,Tarabunga2026nongaussianity}.

A remarkable feature of impurities in critical fermionic systems is the establishment of long-range (algebraically decaying) correlations with the free-fermion bath, which typically also exhibit Friedel oscillations~\cite{Barzykin1996Kondo,Borda2007Kondo,Affleck2008Kondo}. Past theoretical studies have looked into the temporal buildup of these correlations following a local impurity quench, particularly focusing on the emergence of the Kondo screening cloud~\cite{Medvedyeva2013KondoDyn,Lechtenberg2014KondoDyn,Nuss2015KondoDyn,Ashida2018KondoDyn,Florens2025KondoDyn,Sarma2025KondoDyn}. Due to long-range correlations in the initial state (typically assumed to be a critical Fermi sea), impurity-bath correlations also form beyond the Lieb--Robinson light cone of the impurity~\cite{Medvedyeva2013KondoDyn,Lechtenberg2014KondoDyn,Nuss2015KondoDyn,Ashida2018KondoDyn,Florens2025KondoDyn}. These ``superluminal'' correlations, though originating in a Gaussian state, are subsequently modified by the interacting dynamics at the impurity; the joint state of the impurity and the distant sites generally becomes non-Gaussian, and the correlations thus carry signatures of the interaction. Our truncation scheme enables the characterization of these long-range correlations without the need to realize in practice the sites outside the light cone of the impurity.

\section{Numerical simulations}\label{sec:numerics}

In this section, we investigate numerically how many qubits can be removed with the truncation of dressed resourceful gates described in Sec.~\ref{sec:width_reduction_sampling}. The bound in Eq.~\eqref{eq:dressed_gate_truncation} depends only on how far the Majorana operators on which the resourceful gates act spread under the Gaussian evolution. We therefore compare three models in which this spreading is ballistic, localized, and diffusive, respectively. We dress an impurity
\[
    \Himp = -V Z_{n/2} Z_{n/2+1}
\]
under the free evolution. To compute the bound in Eq.~\eqref{eq:dressed_gate_truncation}, we have to classically simulate only the evolution of the four Majorana operators $\majo{n-1}, \ldots, \majo{n+2}$ on which $\Himp$ acts.

\begin{figure*}
    \centering
    \includegraphics[width=\textwidth]{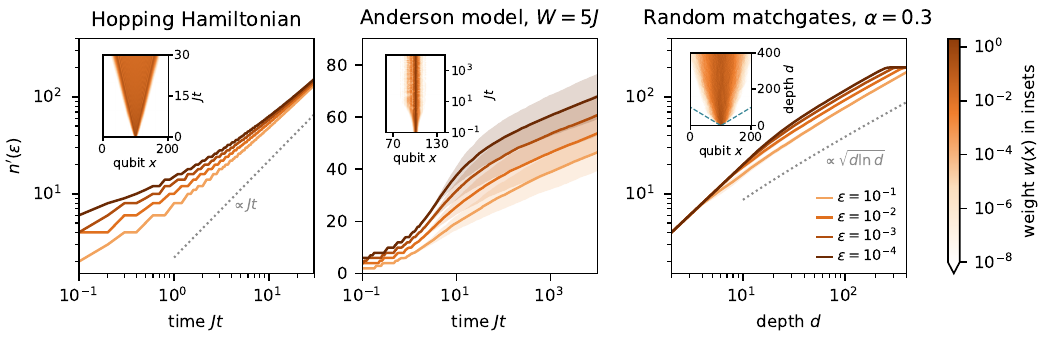}
    \caption{Number of qubits required on the quantum computer. Shown is the minimal number of qubits $n'$ that have to be retained such that the total error bound $\eta(l,r)$ of Eq.~\eqref{eq:numerics_eta} is below a given error budget $\epsilon$. The simulation target is the time evolution of an impurity on the two central qubits of a chain of $n = 202$ qubits that otherwise evolves freely, under the hopping Hamiltonian (left), the Anderson model (center), or a random brickwork MG circuit (right). Solid lines show the mean over $100$ realizations (center, right), and the standard deviation is indicated by the shaded region. Insets: weight $w(x)$ of Eq.~\eqref{eq:numerics_weight} for a single realization. The dashed lines in the right inset mark the light cone of the circuit.}
    \label{fig:numerics_width}
\end{figure*}

In contrast to Secs.~\ref{sec:width_reduction_sampling} and~\ref{sec:width_reduction_expectation}, where the resourceful gates act on the first two qubits, we place the impurity $\Himp$ in the center of a chain of $n = 202$ qubits, i.e., in the bulk of the system, as in the example of Sec.~\ref{subsec:reduction_general}. For a circuit $U = G_k \resgate(\alpha) \cdots G_1 \resgate(\alpha)$ with Gaussian unitaries $G_i$ and $k$ resourceful gates, the total error in operator norm of retaining only the qubits $l, \ldots, r$, where $l \leq n/2$ and $r \geq n/2+1$, is bounded by (cf.\ Eq.~\eqref{eq:dressed_gate_truncation} and App.~\ref{sec:dressed_gate_truncation_app})
\begin{equation}\label{eq:numerics_eta}
    \eta(l,r) = \sqrt{2}\,\abs{\sin\alpha} \sum_{i=1}^{k} \sum_{a=n-1}^{n+2} \Bigl( \sum_{\substack{m < 2l-1 \\ \text{or } m > 2r}} (\orth[{\Gafter[i]}])_{ma}^2 \Bigr)^{1/2} ,
\end{equation}
where $\Gafter[i] = G_k \cdots G_i$. We then compute the minimal $n' = r-l+1$ such that $\eta(l,r) \leq \epsilon$ for $\epsilon \in \{10^{-1}, 10^{-2}, 10^{-3}, 10^{-4}\}$. In addition, we compute the weight
\begin{equation}\label{eq:numerics_weight}
    w(x) = \sum_{a=n-1}^{n+2} \Bigl[ (\orth[{\Gafter[1]}])_{2x-1,a}^2 + (\orth[{\Gafter[1]}])_{2x,a}^2 \Bigr]
\end{equation}
on qubit $x$ of the four evolved Majorana operators $\Gafter[1]\majo{a}\Gafter[1]^\dagger$, $a = n-1, \ldots, n+2$.\footnote{With $\majo{a}(t) = \Gafter[1]\majo{a}\Gafter[1]^\dagger$, where $t$ denotes the evolution time or the circuit depth, the weight is a sum of squared commutators, $w(x)\,\id = \frac14 \sum_{a=n-1}^{n+2} [\majo{a}(t), Z_x]^\dagger [\majo{a}(t), Z_x]$, i.e., an out-of-time-order correlator~\cite{Xu2024scrambling}. It is proportional to the identity, and hence independent of the state, since the evolution is Gaussian.} Since the first resourceful gate is dressed by the entire Gaussian evolution, $w(x)$ shows how far the dressed resourceful gates spread.

We consider the following three models. The first is the hopping Hamiltonian
\[
    H_\text{hop} = -J \sum_{j=1}^{n-1} \bigl( c_j^\dagger c_{j+1} + c_{j+1}^\dagger c_j \bigr) ,
\]
where $c_j = (\majo{2j-1} + \ii\majo{2j})/2$ is the fermionic annihilation operator of site $j$. Under $H_\text{hop}$, Majorana operators spread ballistically~\cite{Lin2018OTOC,Khemani2018velocity,Xu2020scrambling}. The second is the Anderson model~\cite{Anderson1958absence}
\[
    H_\text{And} = H_\text{hop} + \sum_{j=1}^{n} \mu_j\, c_j^\dagger c_j ,
\]
where the on-site potentials $\mu_j$ are drawn independently from the uniform distribution on $[-W, W]$ with $W = 5J$. Its dynamics is localized~\cite{Hamza2012localization,Swingle2017slow}. The third is a brickwork circuit of Haar-random MGs, i.e., the orthogonal matrix $\orth$ of every MG is drawn independently from the Haar measure on $SO(4)$, with a resourceful gate $\resgate(\alpha)$ on the two central qubits in every second layer. Under random MG circuits, Majorana operators spread diffusively~\cite{Dias2021diffusive}.

To treat continuous-time and discrete-time evolution with the same bound, Eq.~\eqref{eq:dressed_gate_truncation}, we consider second-order Trotterized dynamics for the first two models, with the Trotter step $\ee^{-\ii \delta t H_0/2}\, \resgate(V\delta t)\, \ee^{-\ii \delta t H_0/2}$, where $\resgate(V\delta t) = \ee^{-\ii \delta t \Himp}$ and $H_0$ is $H_\text{hop}$ or $H_\text{And}$, up to a total time $t = N\delta t$. The product formula separates only $H_0$ from $\Himp$ and does not decompose $\ee^{-\ii \delta t H_0}$ further. Every resourceful gate is thus dressed by the exact free evolution over the remaining time. The impurity strength is $V = J$. By Prop.~10 of Ref.~\cite{Childs2021trotter}, the Trotter error in operator norm satisfies
\begin{equation}\label{eq:numerics_trotter}
    \begin{split}
        \epsilon_\text{Trot} \leq t\,\delta t^2 \Bigl( & \tfrac{1}{12} \opnorm{[\Himp, [\Himp, H_0]]} \\
        & {} + \tfrac{1}{24} \opnorm{[H_0, [H_0, \Himp]]} \Bigr) ,
    \end{split}
\end{equation}
which is independent of the system size. We evaluate this bound, for the Anderson model in the worst case over all disorder realizations, and choose the Trotter step $\delta t$ such that $\epsilon_\text{Trot} \leq 10^{-4}$. The total error of the truncated circuit with respect to $\ee^{-\ii (H_0 + \Himp) t}$ is thus at most $\epsilon + \epsilon_\text{Trot}$. For the third model, we instead consider depths up to $400$ and the impurity strength $\alpha = 0.3$. Since the second and the third model involve randomness, we sample $100$ realizations in each case.

Figure~\ref{fig:numerics_width} shows $n'$ as a function of the evolution time for the first two models and of the circuit depth for the third. The insets show the weight $w(x)$. For the hopping Hamiltonian and the Anderson model, the number of Trotter steps, $N \approx 1.9 \times 10^4$ and $N \approx 1.6 \times 10^8$, respectively, far exceeds $n$, whereas $n'$ remains below $n$. The number of qubits $n'$ thus depends on the physical light cone of the free evolution rather than on the light cone of the circuit, whose depth is set by the Trotter step. Accordingly, $n'$ grows linearly in time for the hopping Hamiltonian at late times, in line with the ballistic spreading seen in the inset. Similarly, for the random MG circuit, $n'$ grows more slowly than the circuit light cone (dashed lines in the inset). For $30 \lesssim d \lesssim 200$, before $n'$ saturates at $n$, its growth is close to $\sqrt{d \ln d}$. For the Anderson model, $n'$ is much smaller, since the dressed resourceful gates stay localized (see inset). At late times, $n'$ grows only logarithmically in time. Heuristically, we attribute the logarithmic growth for the Anderson model, as well as the factor $\sqrt{\ln d}$ for random MGs, to the accumulation of the bound~\eqref{eq:numerics_eta} over the resourceful gates: for a fixed region, $\eta$ grows linearly in $t$ and in $d$, respectively, since every gate contributes. As the dressed gates decay with the distance from the impurity exponentially for the Anderson model and approximately as a Gaussian for random MGs, compensating this growth requires only a region that is larger by $\mathcal{O}(\ln t)$ and by a factor $\mathcal{O}(\sqrt{\ln d})$, respectively. Finally, since $n'$ is obtained from an upper bound on the error in operator norm, fewer qubits may suffice in practice.

\section{Conclusions}\label{sec:conclusions}

In this paper, we introduced two methods that allow a quantum device of a given size to perform larger fermionic computations and simulations, with the assistance of efficient classical processing. For matchgate circuits doped with resourceful (non-Gaussian) gates, we showed that only the qubits inside the light cones of these gates have to be represented on the quantum device, while the others can be sampled classically. If the operators on which the resourceful gates act spread more slowly than the circuit layout allows, additional qubits can be omitted at a bounded error. The numerical examples we studied confirmed that the size of the retained region is set by whether operators spread ballistically, diffusively, or remain localized under the free part of the dynamics, rather than by the circuit depth.

Our second method removes further qubits at the price of additional circuit runs, if the task is to estimate expectation values rather than to draw samples. Resourceful gates at the beginning of the circuit can be eliminated by expressing the states they generate as nonconvex mixtures of Gaussian states. The resulting sampling cost is quantified by the robustness of non-Gaussianity of the states that arise. In edge-doped brickwork circuits (EDBCs), every eliminated gate removes two qubits, while increasing the number of runs by at most a constant factor. A variant that decomposes the gates themselves lowers the worst-case overhead, at the expense of leaving the EDBC model. For expectation values of local observables, the same procedure applies to circuits that are doped everywhere, where removing $m$ qubits incurs a runtime overhead of at most $e^{\mathcal{O}(m^2)}$. For Trotterized Hamiltonian dynamics, the overhead is at most exponential in the interaction strength accumulated over the eliminated space-time region.

Our reduction scheme carries over to the continuous-time evolution of a fermionic impurity model quenched from a Gaussian state. There, up to a controlled error, the quantum device needs to represent only the region to which the impurity term spreads under the free evolution. The modes in this region evolve according to the original Hamiltonian, restricted to the region. The scheme therefore suits analog simulators in any spatial dimension, provided they can prepare Gaussian states. For estimating local observables after a global quench, the resulting reduction in device size goes beyond what the Lieb--Robinson bound provides. Further modes can be discarded by absorbing an initial part of the evolution into the classical processing, at an overhead that is at most exponential in the duration of this part.

In principle, both methods carry over to other classically simulable gate sets that are supplemented with resourceful gates. The first method requires only that the measurement outcomes of free states (the counterparts of Gaussian states) can be sampled classically, and that the post-measurement states are again free. The second method requires some decomposition of the resources into free gates or states. What distinguishes matchgates is that every circuit of matchgates and resourceful gates can be compiled into an EDBC, with the circuit depth set by the number of resourceful gates, and that Trotterized impurity dynamics has this form.

In the future, it would be interesting to explore the generalization of our scheme to non-unitary evolution. In the circuit model, this requires understanding how mid-circuit measurements affect the spreading of non-Gaussianity, and how non-unitary channels are best decomposed into Gaussian operations. In continuous time, the corresponding setting is dissipative evolution under a Liouvillian that is Gaussian except for an interacting impurity~\cite{GonzalezGarcia2025dynamical}. Such a generalization could also clarify how robust the scheme presented here is to experimental noise~\cite{Trivedi2024stability}.

The runtime overhead of our scheme could potentially be lowered by a refined statistical analysis, since the number of runs in Theorem~\ref{thm:robustness_trading} rests on a worst-case estimate. It is also an open question whether eliminating several resourceful gates jointly, rather than one at a time, lowers the overhead~\cite{Dias2026decompositions}. Furthermore, it could be worthwhile to combine our scheme with other techniques, such as circuit cutting~\cite{Peng2020circuits,Mitarai2021virtual,Piveteau2024knitting} or classical simulation methods based on operator truncation~\cite{Miller2025majorana,Chapman2018localization,Chapman2018mbl} or on natural orbitals~\cite{Florens2025KondoDyn}. Conversely, our scheme may have implications for the fully classical simulation of fermionic many-body dynamics. For instance, for an impurity model with an Anderson-localized bulk, the region that has to be retained grows only logarithmically in time, which suggests that our scheme offers an alternative, classically efficient approach to this problem. Finally, the overhead of the second reduction method is set by the robustness of non-Gaussianity. It would be interesting to relate this overhead to the non-Gaussianity of the full many-body state, as quantified by measures whose numerical or experimental estimation scales more favorably with the system size~\cite{Sierant2026nongaussianity,Tarabunga2026nongaussianity}.

\begin{acknowledgments}
We thank Bernhard Jobst, Richard Jozsa, Michael Knap, Johannes Knolle, Sheng-Hsuan Lin, Ra\'ul Morral-Yepes, Filipa Peres, Benjamin Sappler, and Poetri Sonya Tarabunga for fruitful discussions. M.L., S.F., and B.K.~acknowledge funding from the BMW Endowment Fund and from the European Union's Horizon Europe research and innovation programme under the call HORIZON-CL4-2021-DIGITAL-EMERGING-02-10 via Grant Agreement No.~101080085 (QCFD). F.P. acknowledges support from the Deutsche Forschungsgemeinschaft (DFG, German Research Foundation) under Germany's Excellence Strategy -- EXC-2111 -- 390814868. This research is part of the Munich Quantum Valley, which is supported by the Bavarian state government with funds from the Hightech Agenda Bayern Plus.
\end{acknowledgments}

\section*{Data availability}
The code and data underlying the numerical results are available on Zenodo~\cite{Langer2026zenodo}.

\section*{AI Use Disclosure}
The first algorithms for trading qubits for runtime with MGs were derived without AI. More precisely, this comprises the reduction to the light cone (Algorithm~\ref{alg:lightcone}), the width reduction by quasiprobability sampling (Algorithm~\ref{alg:nested} and Theorem~\ref{thm:robustness_trading}) together with the robustness of non-Gaussianity on which it relies, and their counterparts for impurity models in continuous time.

Large language models were then used increasingly, always interactively: Claude (Anthropic; Opus models up to version 5.5 and Fable models up to version 5.2) and, for checks, ChatGPT (OpenAI; Astra models up to version 6.3). The models served as partners in discussing our ideas. In the later derivations, they carried out technical steps under our instructions, and they contributed to refinements throughout. Claude produced the numerical code and assisted in parsing the literature, writing the text and producing the figures.

\appendix

\section{Expectation values of arbitrary Pauli strings}\label{sec:extension_measurement}

    In this appendix, we show that the expectation value of any Pauli string $P$ in the output state $U\ket\psi$ can be estimated with the methods of Sec.~\ref{sec:fewer_qubits}, at the cost of enlarging the non-Gaussian region by at most a single qubit. The argument has three steps: we map $P$ to a string of $Z$ operators by an MGC $W$, show that the non-Gaussian region grows by at most one qubit if $W$ has a certain form, and construct a $W$ of this form.
    
    Up to a phase, $P$ is a product of Majorana operators, $P \propto \majo{\mu_1}\cdots\majo{\mu_k}$ with $\mu_1 < \cdots < \mu_k$. For odd $k$, the expectation value vanishes, since all states considered here have definite parity. We therefore take $k = 2m$ even. We append to $U$ an MG circuit $W$ such that
    \begin{equation}\label{eq:pauli_to_z}
        W P W^\dagger \propto Z_{j_1} \cdots Z_{j_m} \propto \majo{2j_1-1}\majo{2j_1} \cdots \majo{2j_m-1}\majo{2j_m}
    \end{equation}
    for some qubits $j_1, \ldots, j_m$. Then $\bra\psi U^\dagger P U \ket\psi$ can be estimated by measuring $WU\ket\psi$ in the computational basis.

    It is easy to construct $W$ as a \emph{braid gate circuit}~\cite{Bravyi2006ising}. These are the intersection of MG and Clifford circuits, and their orthogonal matrices are signed permutation matrices. Choosing $W$ to permute the Majorana operators of $P$ onto pairs $\majo{2j-1}, \majo{2j}$ yields Eq.~\eqref{eq:pauli_to_z}. In addition, we require that appending $W$ enlarges the non-Gaussian region by at most one qubit. Recall from Sec.~\ref{sec:width_reduction_sampling} that $U = U_\text{nG} U_\text{G}$, where $U_\text{nG}$ acts nontrivially only on $\quantReg = \{1,\ldots,n'\}$ and $U_\text{G}$ is Gaussian, and let $\clasReg = \{n'+1,\ldots,n\}$. The requirement is met if $W$ is of the form
    \begin{equation}\label{eq:pauli_circuit_form}
        W = W_b\, W_{\quantReg}\, W_{\clasReg},
    \end{equation}
    where $W_{\quantReg}$, $W_{\clasReg}$ and $W_b$ are braid gate circuits acting on $\quantReg$, on $\clasReg$ and on the two boundary qubits $n'$ and $n'+1$, respectively. Indeed, since $W_{\clasReg}$ commutes with $U_\text{nG}$, we have $WU = U'_\text{nG} U'_\text{G}$ with $U'_\text{nG} = W_b W_{\quantReg} U_\text{nG}$ and $U'_\text{G} = W_{\clasReg} U_\text{G}$, where $U'_\text{G}$ is Gaussian and $U'_\text{nG}$ acts nontrivially only on $\{1,\ldots,n'+1\}$.

    It remains to construct $W$ of the form in Eq.~\eqref{eq:pauli_circuit_form}. We call $\majo{1}, \ldots, \majo{2n'}$ the Majorana operators of $\quantReg$ and the remaining ones those of $\clasReg$. Since $k$ is even, $P$ contains either an even number of Majorana operators of both $\quantReg$ and $\clasReg$, or an odd number of both. In the even case, $W_{\quantReg}$ and $W_{\clasReg}$ pair up the Majorana operators of $P$ within $\quantReg$ and $\clasReg$, respectively, such that the product of each pair is mapped to a single $Z$ operator, and $W_b = \id$. In the odd case, $W_{\quantReg}$ and $W_{\clasReg}$ pair up all but one Majorana operator each and move the two remaining ones to the boundary qubits, where $W_b$ pairs them up.

    This construction applies to all algorithms of Sec.~\ref{sec:fewer_qubits}, each at the cost of at most one additional qubit. It applies as well to fermionic systems in higher spatial dimensions, where the non-Gaussian region is enlarged by a single fermionic mode.

\section{Measurements in the RSF}\label{sec:rsf_implementation}

Throughout this work, the RSF serves as a convenient representation of pure FGSs. Every FGS is described by a circuit that prepares it on the quantum computer, and the structure used in Algorithms~\ref{alg:lightcone} and~\ref{alg:nested}, e.g., the reduction to a four-qubit state, can be read off from the layout of this circuit. The classical algorithms that these two algorithms require for states in RSF have been introduced in Refs.~\cite{MoLa25,LaMo26}, with one exception: the measurement of a qubit in the computational basis, including the update of the RSF to the post-measurement state.\footnote{Reference~\cite{LaMo26} notes that measurement outcomes can be sampled via inner products of FGSs, which does not yield the RSF of the post-measurement state.} In this appendix, we present such a measurement algorithm. If the measured qubit is subsequently removed, i.e., traced out, it has to be specified whether the partial trace is that of fermionic modes~\cite{Friis13trace} or that of qubits, as the two differ in general. We first present the algorithm for the partial trace of fermionic modes, and then explain the modification required for the partial trace of qubits.

Throughout, $\ket\psi = U\ket{b}$ is a pure FGS on $n$ qubits, where $\ket{b} = \ket{b_1 \ldots b_n}$ is a computational basis state and $U$ is an MGC in RSF. The algorithm applies to every RSF layout~\cite{MoLa25}, including non-maximal ones, in which the diagonals are fewer or shorter.\footnote{The reason is that the following algorithm uses the RSF only in two ways: gates are absorbed into it, which yields an RSF for every layout~\cite{MoLa25}, and at most one gate acts on the first qubit.} For simplicity, we outline the steps only for the maximal RSF $U = D_1 \cdots D_{\lfloor n/2 \rfloor}$ with gates $U^{(i)}_{q,q+1}$.

\begin{figure}
    \centering
    \begin{tikzpicture}[scale=0.78]
        \drawRSFMeasurementFigure
    \end{tikzpicture}
    \caption{Measurement of the qubit $q=3$ of an FGS in RSF on $n=5$ qubits. \panel{a} The qubit $q$ is to be measured. \panel{b} The fermionic swaps $F$ (light blocks) move it to the position $1$. \panel{c} After $F$ is absorbed, a single gate (shaded) acts on the first qubit and determines the distribution of the outcome $z$. \panel{d} After the measurement, the first qubit is in the state $\ket{z}$, and the remaining gates of the first diagonal (shaded) are absorbed. \panel{e} The other qubits are again in RSF. The measured qubit is then either \panel{f} removed or \panel{g} moved back by $F^\dagger$, which is absorbed as well. The removal in (f) corresponds to the partial trace of fermionic modes.}
    \label{fig:rsf_measurement}
\end{figure}
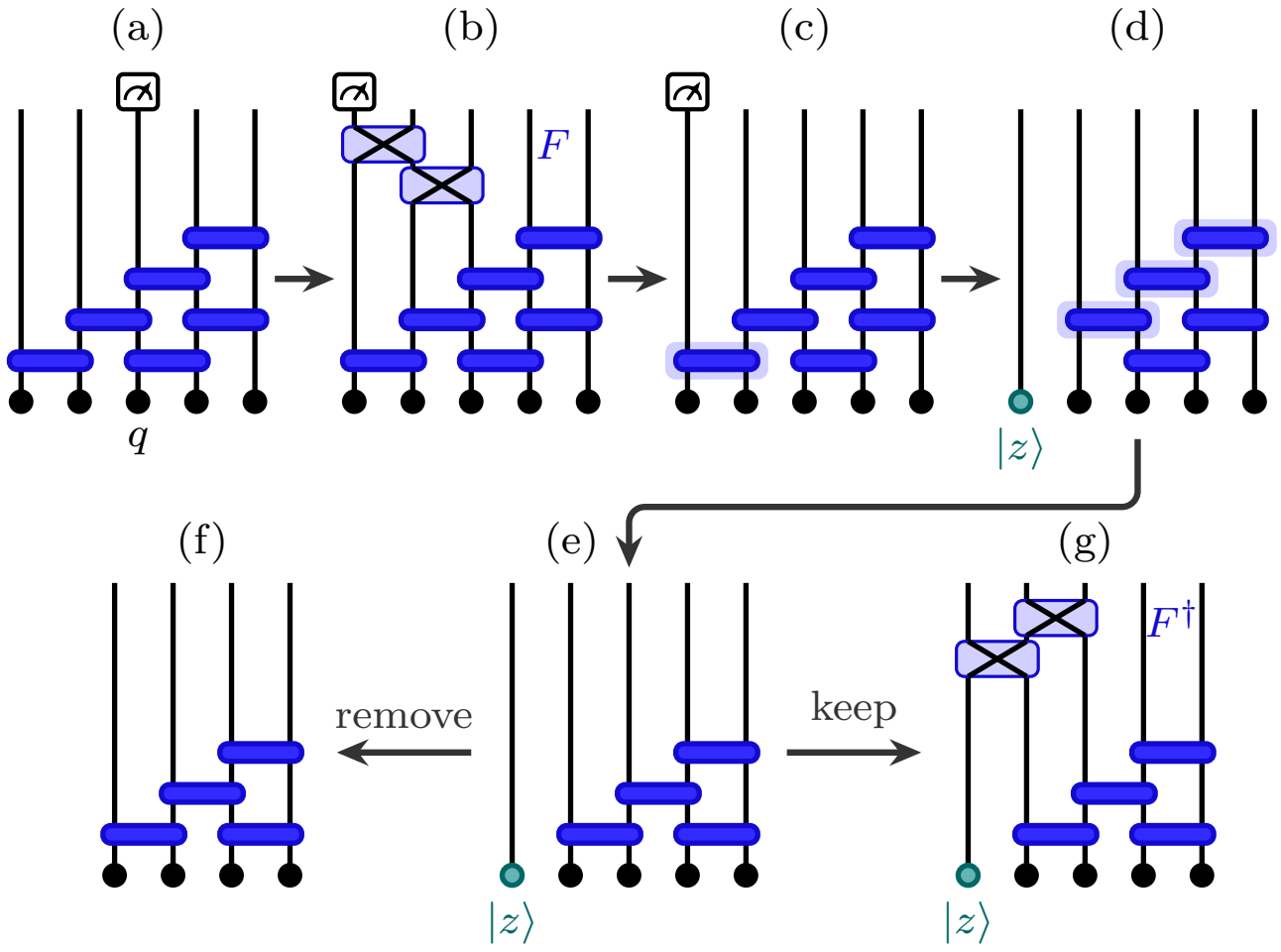

We consider the measurement of $Z_q$ on the qubit $q$. The task is to sample the outcome $z \in \{0,1\}$, which corresponds to the eigenvalue $(-1)^z$ of $Z_q$, and to compute the RSF of the post-measurement state. Both are obtained at cost $\mathcal{O}(n^2)$ by the following steps, which are illustrated in Fig.~\ref{fig:rsf_measurement}.
\begin{algo}[Measurement of a qubit in the RSF]\label{alg:rsf_measurement}\leavevmode
\begin{itemize}
    \item Absorb the $q-1$ fermionic swap gates of
    \[ F = \mathrm{fSWAP}_{12}\, \mathrm{fSWAP}_{23} \cdots \mathrm{fSWAP}_{q-1,q} \]
    into the RSF, where $\mathrm{fSWAP} = G(Z,X)$. We denote the result again by $U\ket{b}$.
    \item Compute the amplitudes $a_0$ and $a_1$ in
    \[ U^{(1)}_{12} \ket{b_1 b_2} = a_0 \ket{0, c} + a_1 \ket{1, c \oplus 1}, \qquad c = b_1 \oplus b_2, \]
    and draw $z$ with probability $\abs{a_z}^2$.
    \item Replace $U^{(1)}_{12}$ by the identity and $\ket{b_1 b_2}$ by $\ket{z, c \oplus z}$. Absorb the remaining gates $U^{(1)}_{23}, \ldots, U^{(1)}_{n-1,n}$ of the first diagonal, in this order, into the RSF formed by the other diagonals.
    \item Absorb the gates of $F^\dagger$ into the RSF.
\end{itemize}
\end{algo}
The first step moves the qubit $q$ to the position $1$ and the qubits $1, \ldots, q-1$ to the positions $2, \ldots, q$. Since $F Z_q F^\dagger = Z_1$, measuring $Z_1$ on $F\ket\psi$ is equivalent to measuring $Z_q$ on $\ket\psi$. In the RSF, $U^{(1)}_{12}$ is the only gate that acts on the first qubit, and it acts directly on $\ket{b_1 b_2}$. All other gates commute with $Z_1$. Hence the outcome $z$ occurs with probability $\abs{a_z}^2$, and the post-measurement state is obtained by replacing $U^{(1)}_{12}\ket{b_1 b_2}$ with $\ket{z, c \oplus z}$, up to a global phase. After this replacement, the first diagonal starts on the qubit $2$ and the second one on the qubit $3$, so that the circuit is no longer in RSF, which the third step restores. The last step moves the measured qubit back to the position $q$. The steps absorb at most $2(q-1) + n-2$ gates in total, at cost $\mathcal{O}(n)$ each.

Alternatively, the measured qubit can be removed. After the third step, it is in the state $\ket{z}$ at the position $1$, and the remaining $n-1$ qubits are in a pure FGS in RSF, in their original order. Hence the fourth step is omitted. In this way, Algorithm~\ref{alg:lightcone} measures the qubits of $\clasReg$ one after another, at total cost $\mathcal{O}\bigl((n-n')\,n^2\bigr)$. The outcomes form the sample $y$, and the remaining RSF is a circuit of depth at most $n'-1$ that prepares the conditional state $\ket{\psi_y}$ on $\quantReg$.

The procedure described above implements the partial trace of fermionic modes~\cite{Friis13trace}: the remaining RSF represents the state of the remaining modes conditioned on the outcome $z$. In general, this state differs from the conditional state $\bra{z}_q \ket\psi$ of the remaining qubits, which corresponds to the partial trace of qubits. In Algorithm~\ref{alg:lightcone}, the two coincide, since the measured qubit is always at the end of the chain. For completeness, we briefly explain the modification that the partial trace of qubits requires in general. For $z=1$, every fermionic swap of $F$ contributes a sign if the qubit that it passes is in the state $\ket1$. To remove the measured qubit in the sense of the partial trace of qubits, it is first moved back by $F^\dagger$, and then moved to the position $1$ again by gates that act as swaps without such signs. Since the measured qubit is in the state $\ket{z}$, these gates are the MGs $G(Z,X)$ for $z=0$ and $G(-Z,X)$ for $z=1$. For $z=0$, the two steps cancel. For $z=1$, we denote by $F'$ the circuit obtained from $F$ by replacing every gate $G(Z,X)$ with $G(-Z,X)$, and find
\[ F' F^\dagger = (-Z_1)^{q-1}\, Z_2 \cdots Z_q, \]
which acts on the state $\ket1$ of the first qubit as $Z_2 \cdots Z_q$. Hence, instead of the two steps, it suffices for $z=1$ to absorb a gate $Z$ on each of the $q-1$ qubits that preceded the measured qubit, where $Z \otimes \id = G(Z,Z)$ is an MG. The measured qubit is then at the position $1$, where the two partial traces coincide, and is removed.

\section{Truncation of dressed resourceful gates}\label{sec:dressed_gate_truncation_app}

    In this appendix, we consider circuits on $n$ qubits that consist of Gaussian unitaries and resourceful gates. Since our construction does not rely on the specific form of the two-qubit gates $\resgate(\alpha)$ of the main text, we allow for resourceful gates acting on the first $r \geq 2$ qubits, which covers, e.g., multi-qubit interactions such as $\exp(\ii\alpha Z_1\cdots Z_r)$. As in Sec.~\ref{sec:width_reduction_sampling}, each resourceful gate is dressed by the subsequent Gaussian evolution, and our aim is to replace every dressed gate by one that acts only on the first $n'$ qubits, so that Algorithm~\ref{alg:lightcone} requires only $n'$ qubits on the quantum computer. We bound the error of this truncation in operator norm. By a standard argument, this controls the sampling error: if two unitaries $U$ and $U'$ satisfy $\opnorm{U - U'} \leq \eta$, then $\tfrac12\norm{U\rho U^\dagger - U'\rho U'^\dagger}_1 \leq \eta$ for every input state $\rho$. This follows from $U\rho U^\dagger - U'\rho U'^\dagger = (U-U')\rho\, U^\dagger + U'\rho\,(U-U')^\dagger$, since the trace norm of each term is at most $\opnorm{U-U'}$ by H\"older's inequality. By data processing, the output distributions $p$ and $p'$ of a measurement in the computational basis then satisfy $\tfrac12\sum_z \abs{p(z) - p'(z)} \leq \eta$. Sampling from $U'$ instead of $U$ thus solves tasks I and II up to an additional error $\eta$.

    This appendix is structured as follows. In App.~\ref{sec:single_resourceful_gate}, we construct the truncation of a single dressed resourceful gate and bound its error. In App.~\ref{sec:several_resourceful_gates}, we then combine these bounds for circuits with several resourceful gates.

\subsection{Single resourceful gate}\label{sec:single_resourceful_gate}

    Here, we prove a generalization of Eq.~\eqref{eq:dressed_gate_truncation}. For any $r\geq 2$, we consider a resourceful gate $\resgate(\alpha) = \exp(\ii\alpha Z_1\cdots Z_r)$ acting on the first $r$ qubits. For any Gaussian unitary $G$ and any $n' \geq r$, we show that there exists a Gaussian unitary $G'$ acting nontrivially only on the first $n'$ qubits such that
    \begin{equation}\label{eq:dressed_gate_truncation_general}
    \begin{split}
        &\opnorm*{G\resgate(\alpha)G^\dagger - G'\resgate(\alpha)G'^\dagger} \\
        &\qquad\qquad \leq \sqrt{2}\,\abs{\sin\alpha} \sum_{a=1}^{2r} \Bigl( \sum_{l=2n'+1}^{2n} (\orth[G])_{la}^2 \Bigr)^{1/2} .
    \end{split}
    \end{equation}
    Equation~\eqref{eq:dressed_gate_truncation} follows as the special case $r = 2$. The remainder of this subsection is structured as follows. First, in Lemma~\ref{lem:conjugated_majorana_product}, we bound the distance between two Gaussian conjugations of a product of Majorana operators. This allows us to bound the distance between $G\resgate(\alpha)G^\dagger$ and $G'\resgate(\alpha)G'^\dagger$ for any $G'$. To construct a $G'$ satisfying Eq.~\eqref{eq:dressed_gate_truncation_general}, we truncate and orthonormalize (using L\"owdin orthonormalization~\cite{Lo50}, see below) the first $2r$ columns of $\orth[G]$. Completing them to an orthonormal basis defines the orthogonal matrix $\orth'$ of a Gaussian unitary $G'$ acting only on the first $n'$ qubits. In Lemma~\ref{lem:lowdin_columns}, we then bound the distance between the original and the truncated columns and obtain Eq.~\eqref{eq:dressed_gate_truncation_general}. Finally, we comment on how general resourceful multi-qubit gates can be treated.

    Throughout this appendix, $\sbvec{a}$ denotes the $a$-th standard basis vector of $\mathbb{R}^{2n}$, so that $\orth[G]\, \sbvec{a}$ is the $a$-th column of $\orth[G]$, i.e., the coefficient vector of the evolved Majorana operator $G\majo{a}G^\dagger$. In terms of these columns, we now bound the distance between two Gaussian conjugations of a product of Majorana operators.

    \begin{lemma}\label{lem:conjugated_majorana_product}
    Let $G$ and $G'$ be Gaussian unitaries on $n$ qubits, and let $\Gamma = \majo{a_1}\majo{a_2}\cdots\majo{a_p}$ be a product of $p$ Majorana operators. Then,
    \begin{equation}\label{eq:conjugated_majorana_product}
        \opnorm*{G\Gamma G^\dagger - G'\Gamma G'^\dagger} \leq \sum_{j=1}^{p} \norm*{(\orth[G] - \orth[G'])\, \sbvec{a_j}}_2 .
    \end{equation}
    \end{lemma}
    That is, two Gaussian conjugations of a product of Majorana operators differ by at most the sum of the distances between the evolved factors $G\majo{a_j}G^\dagger$ and $G'\majo{a_j}G'^\dagger$, measured by the Euclidean distance of their coefficient vectors.

    \begin{proof}
    For a real vector $v \in \mathbb{R}^{2n}$, the operator $\sum_l v_l \majo{l}$ is Hermitian, and by the canonical anticommutation relations $\{\majo{k}, \majo{l}\} = 2\delta_{kl}\id$ its square is $\norm{v}_2^2\,\id$. Its eigenvalues are therefore $\pm\norm{v}_2$, and
    \begin{equation}\label{eq:linear_majorana_norm}
        \opnorm*{\textstyle\sum_l v_l \majo{l}} = \norm{v}_2 .
    \end{equation}
    Inserting $G^\dagger G = \id$ between the factors of $\Gamma$, we obtain $G\Gamma G^\dagger = c_1 c_2 \cdots c_p$ with $c_j = G\majo{a_j}G^\dagger = \sum_l (\orth[G])_{l a_j}\majo{l}$, and analogously $G'\Gamma G'^\dagger = c'_1 c'_2 \cdots c'_p$. Since the columns of an orthogonal matrix are unit vectors, Eq.~\eqref{eq:linear_majorana_norm} shows that all $c_j$ and $c'_j$ have unit operator norm. The telescoping identity
    \[ c_1 \cdots c_p - c'_1 \cdots c'_p = \sum_{j=1}^{p} c_1 \cdots c_{j-1}\, (c_j - c'_j)\, c'_{j+1} \cdots c'_p, \]
    together with the triangle inequality and the submultiplicativity of the operator norm, yields
    \[ \opnorm*{G\Gamma G^\dagger - G'\Gamma G'^\dagger} \leq \sum_{j=1}^{p} \opnorm{c_j - c'_j}. \]
    Finally, $c_j - c'_j = \sum_l \bigl((\orth[G] - \orth[G'])\, \sbvec{a_j}\bigr)_l \majo{l}$, so that Eq.~\eqref{eq:linear_majorana_norm} gives $\opnorm{c_j - c'_j} = \norm{(\orth[G] - \orth[G'])\, \sbvec{a_j}}_2$, which proves Eq.~\eqref{eq:conjugated_majorana_product}.
    \end{proof}

    We now apply Lemma~\ref{lem:conjugated_majorana_product} to the resourceful gate $\resgate(\alpha) = \cos\alpha\,\id + \ii\sin\alpha\,Z_1\cdots Z_r$. For any two Gaussian unitaries $G$ and $G'$, the identity parts cancel in the difference of the conjugations, and Lemma~\ref{lem:conjugated_majorana_product} with $\Gamma = \majo{1}\majo{2}\cdots\majo{2r} = \ii^r Z_1\cdots Z_r$ yields 
    \begin{equation}\label{eq:dressed_gate_columns}
    \begin{split}
        &\opnorm*{G\resgate(\alpha)G^\dagger - G'\resgate(\alpha)G'^\dagger} \\
        &\qquad\qquad \leq \abs{\sin\alpha} \sum_{a=1}^{2r} \norm*{(\orth[G] - \orth[G'])\, \sbvec{a}}_2 .
    \end{split}
    \end{equation}
    It therefore suffices to construct a Gaussian unitary $G'$ acting only on the first $n' \geq r$ qubits whose first $2r$ columns $\orth[G']\sbvec{a}$ are close to the columns $q_a = \orth[G]\sbvec{a}$, $a = 1, \ldots, 2r$.

    We first construct an orthogonal matrix $\orth'$ whose first $2r$ columns are obtained by truncating the first $2r$ columns of $\orth[G]$ to the first $2n'$ coordinates and orthonormalizing them symmetrically, following L\"owdin~\cite{Lo50}. Among all orthonormal vectors supported on the first $2n'$ coordinates, the resulting vectors are closest to the original columns in Frobenius norm~\cite{CaKe57}. For the explicit construction, let $P$ be the orthogonal projector onto the first $2n'$ coordinates of $\mathbb{R}^{2n}$, and $P^\perp = \id - P$. We collect the first $2n'$ entries of the columns $q_1, \ldots, q_{2r}$ in the real $2n'\times2r$ matrix $X$, i.e., $X_{la} = (\orth[G])_{la}$ for $l \leq 2n'$. Next, we take a real singular value decomposition $X = V\Sigma W^\intercal$, where $V \in O(2n')$, $W \in O(2r)$, and $\Sigma \in \mathbb{R}^{2n'\times2r}$ has the singular values $\sigma_1, \ldots, \sigma_{2r} \geq 0$ on its diagonal and zeros elsewhere. We define the orthogonal matrix
    \begin{equation}\label{eq:lowdin_def}
        \orth' = \begin{pmatrix} V\,(W^\intercal \oplus \id_{2n'-2r}) & 0 \\ 0 & \id_{2n-2n'} \end{pmatrix} \in O(2n)
    \end{equation}
    and denote its first $2r$ columns by $u_a = \orth'\sbvec{a}$, $a = 1, \ldots, 2r$. The first $2n'$ entries of $(u_1, \ldots, u_{2r})$ form the matrix $V(W^\intercal \oplus \id_{2n'-2r})J = VJW^\intercal$, where
    \[ J = \begin{pmatrix} \id_{2r} \\ 0 \end{pmatrix} \in \mathbb{R}^{2n'\times2r} \]
    is $\Sigma$ with all singular values replaced by $1$. In the following lemma, we bound the distance between the vectors $u_a$ and the columns $q_a$ of $\orth[G]$.

    \begin{lemma}\label{lem:lowdin_columns}
    For $a = 1, \ldots, 2r$, the columns $u_a = \orth'\sbvec{a}$ of the matrix defined in Eq.~\eqref{eq:lowdin_def} satisfy
    \begin{equation}\label{eq:lowdin_columns}
        \norm{q_a - u_a}_2 \leq \sqrt{2}\,\norm{P^\perp q_a}_2 .
    \end{equation}
    \end{lemma}

    \begin{proof}
    For $a \leq 2r$, the first $2n'$ entries of $q_a$ and $u_a$ are $X\sbvec{a}$ and $VJW^\intercal \sbvec{a}$, respectively, where $\sbvec{a}$ here denotes the $a$-th standard basis vector of $\mathbb{R}^{2r}$, and the remaining entries of $u_a$ vanish. Pythagoras therefore gives
    \[ \norm{q_a - u_a}_2^2 = \norm{(X - VJW^\intercal)\sbvec{a}}_2^2 + \norm{P^\perp q_a}_2^2 . \]
    For the first term, $X - VJW^\intercal = V(\Sigma - J)W^\intercal$, and since $V$ is orthogonal and $\Sigma - J$ is diagonal with entries $\sigma_j - 1$,
    \[ \norm{(X - VJW^\intercal)\sbvec{a}}_2^2 = \sum_{j=1}^{2r} W_{aj}^2\,(1-\sigma_j)^2 . \]
    For the second term, we collect the remaining $2n-2n'$ entries of $q_1, \ldots, q_{2r}$ in the matrix $Y$, so that $P^\perp q_a = \bigl(\begin{smallmatrix} 0 \\ Y\sbvec{a} \end{smallmatrix}\bigr)$. Since the $q_a$ are orthonormal, we have $X^\intercal X + Y^\intercal Y = (q_1, \ldots, q_{2r})^\intercal (q_1, \ldots, q_{2r}) = \id$, i.e., $Y^\intercal Y = W(\id - \Sigma^\intercal\Sigma)W^\intercal$ with $\Sigma^\intercal\Sigma = \operatorname{diag}(\sigma_1^2, \ldots, \sigma_{2r}^2)$. This shows $\sigma_j \leq 1$, and the $a$-th diagonal element of $Y^\intercal Y$ reads
    \[ \norm{P^\perp q_a}_2^2 = \sum_{j=1}^{2r} W_{aj}^2\,(1-\sigma_j^2) . \]
    Adding both terms and using $(1-\sigma)^2 + (1-\sigma^2) = 2(1-\sigma)$, we obtain
    \[ \norm{q_a - u_a}_2^2 = 2\sum_{j=1}^{2r} W_{aj}^2\,(1-\sigma_j) . \]
    Since $1-\sigma \leq (1-\sigma)(1+\sigma) = 1-\sigma^2$ for $\sigma \in [0,1]$, this gives
    \[ \norm{q_a - u_a}_2^2 \leq 2\sum_{j=1}^{2r} W_{aj}^2\,(1-\sigma_j^2) = 2\,\norm{P^\perp q_a}_2^2 , \]
    which proves Eq.~\eqref{eq:lowdin_columns}.
    \end{proof}

    The matrix $\orth'$ defines a Gaussian unitary $G'$ via $\orth[G'] =\orth'$, which acts nontrivially only on the first $n'$ qubits (a slight modification is necessary in case $\det V \det W = -1$\footnote{In this case, one first has to replace the lower-right block $\id_{2n-2n'}$ in $\orth'$ with $-\id_{2n-2n'}$. The Gaussian unitary $G'$ obtained this way is parity exchanging (i.e., of the form $G' = G'' X_1$ for some parity-preserving Gaussian unitary $G''$) and acts nontrivially only on the first $n'$ qubits. Note that the Gaussian unitary corresponding to $\orth'$ acts with a string of Pauli $Z$ operators on the last $n-n'$ qubits. Changing these signs does not cause a problem, since only the first $2r$ columns $\orth[G']\sbvec{a} = u_a$ enter the bound. For $n' > r$, this case can be avoided by replacing the last column of $V$ by its negative, which leaves $u_1, \ldots, u_{2r}$ unchanged.}), and by construction $\orth[G']\sbvec{a} = u_a$ for $a = 1, \ldots, 2r$. Inserting Eq.~\eqref{eq:lowdin_columns} into Eq.~\eqref{eq:dressed_gate_columns}, and using $\norm{P^\perp q_a}_2^2 = \sum_{l=2n'+1}^{2n} (\orth[G])_{la}^2$, we find that $G'$ satisfies Eq.~\eqref{eq:dressed_gate_truncation_general} for every $n' \geq r$.

    Finally, we describe a simple way to treat general resourceful gates $\resgate$ acting on the first $r$ qubits. Since the construction of $G'$ depends only on $\orth[G]$ and not on the gate, we can expand $\resgate = \sum_S c_S\majo{S}$, where $\majo{S}$ is the product of the Majorana operators $\majo{a}$ with $a \in S \subseteq \{1, \ldots, 2r\}$ in increasing order, apply the triangle inequality,
        \begin{equation} \label{eq:simple_bound_involved_resourceful_gate}
            \opnorm{G\resgate G^\dagger - G'\resgate G'^\dagger} \leq \sum_S \abs{c_S}\, \opnorm{G\majo{S}G^\dagger - G'\majo{S}G'^\dagger},
        \end{equation}
        and bound every term with Lemmas~\ref{lem:conjugated_majorana_product} and~\ref{lem:lowdin_columns}. Extending, in each term, the sum over $a \in S$ from Lemma~\ref{lem:conjugated_majorana_product} to all $a \in \{1, \ldots, 2r\}$, one arrives at Eq.~\eqref{eq:dressed_gate_truncation_general} with $\abs{\sin\alpha}$ replaced by $\sum_{S \neq \emptyset}\abs{c_S}$. Although this bound can clearly be improved, it shows that such gates can be addressed in the same way.

\subsection{Several resourceful gates}\label{sec:several_resourceful_gates}

    In the previous subsection, we bounded the error of truncating a single dressed resourceful gate. This extends straightforwardly to circuits $U = G_t \resgate[t] \cdots G_1 \resgate[1] G_0$ with Gaussian unitaries $G_i$ and resourceful gates $\resgate[i]$ on the first $r$ qubits. Recall that the truncation replaces a dressed gate by one acting only on the first $n' \geq r$ qubits, at an error bounded by Eq.~\eqref{eq:dressed_gate_truncation_general}; this bound is non-increasing in $n'$ and vanishes once the first $n'$ qubits contain the light cone of the resourceful gate. Since $n'$ is the number of qubits required on the quantum computer, it should be chosen to give a good trade-off between the available number of qubits and the total error, which we derive next.

    With $\Gafter[i] = G_t \cdots G_i$, we write $U = \dresgate[t] \cdots \dresgate[1] \Gafter[0]$ in terms of the dressed gates $\dresgate[i] = \Gafter[i]\resgate[i]\Gafter[i]^\dagger$, and replace every $\dresgate[i]$ by its truncation $\truncgate[i] = G'_{\geq i}\resgate[i]G_{\geq i}'^\dagger$ from App.~\ref{sec:single_resourceful_gate}, constructed for $G = \Gafter[i]$. By a telescoping sum, the triangle inequality and the unitary invariance of the operator norm, the circuit $U' = \truncgate[t] \cdots \truncgate[1] \Gafter[0]$ satisfies
    \[ \opnorm{U - U'} \leq \sum_{i=1}^{t} \opnorm{\dresgate[i] - \truncgate[i]} , \]
    where every term is bounded as in App.~\ref{sec:single_resourceful_gate}.

    Algorithm~\ref{alg:lightcone} with $U_\text{G} = \Gafter[0]$ and $U_\text{nG} = \truncgate[t] \cdots \truncgate[1]$ therefore samples on $n'$ qubits up to this error. On the quantum computer, $U_\text{nG}$ consists of the $t$ resourceful gates, the Gaussian unitaries $G_{\geq i+1}'^\dagger G'_{\geq i}$ on the first $n'$ qubits between them, and $G_{\geq 1}'^\dagger$ and $G'_{\geq t}$ at the beginning and the end. The factor $G_{\geq 1}'^\dagger$ can be absorbed into the preparation of the input state, and compilation techniques~\cite{LaMo26} may be used to reduce the depth of the resulting circuit. Altogether, the width of the quantum computer can be reduced to $n'$ qubits whenever the Majorana operators on which the resourceful gates act, evolved by the subsequent Gaussian unitaries $\Gafter[i]$, have small weight outside the first $n'$ qubits.

\section{Robustness of non-Gaussianity of four-qubit pure states}\label{sec:robustness_nongaussianity_state}

In this appendix, we compute the robustness of non-Gaussianity $\robustness(\ket\psi)$ of an arbitrary\footnote{W.l.o.g., we consider here states of even parity. The odd-parity case can be analyzed analogously.} pure four-qubit fermionic state $\ket\psi$. Recall that $\robustness(\ket\psi)$ is the minimal value of $s \geq 0$ such that
    \begin{equation}\label{eq:appendix_def_robustness_decomposition}
        \ketbra{\psi} = (1+s) \sigma^+ - s \sigma^-,
    \end{equation}
    where $\sigma^\pm$ are convex combinations of pure FGSs~\cite{deMelo2013power,Oszmaniec2014noisy}. By Ref.~\cite{HeJo19}, there is an MGC $U$ such that
    \[ U \ket\psi = \ket{\psi_\varphi} = \tfrac12\bigl(\ket{0000} + \ket{0011} + \ket{1100} + \ee^{\ii\varphi}\ket{1111}\bigr) \]
    for some $\varphi \in [0, 2\pi)$. Since $\robustness$ is invariant under Gaussian unitaries, $\robustness(\ket\psi) = \robustness(\ket{\psi_\varphi})$. We will show that
    \[ \robustness(\ket\psi) = \abs{\sin(\varphi/2)}, \]
    and also give an explicit optimal decomposition of the form in Eq.~\eqref{eq:appendix_def_robustness_decomposition}, in which $\sigma^+$ is a mixture of three and $\sigma^-$ a mixture of two pure FGSs. To this end, we relate $\robustness(\ket{\psi_\varphi})$ to the robustness of entanglement of an encoded two-qubit state~\cite{Jozsa2008matchgates,Brod2011extending}, which is defined via Eq.~\eqref{eq:appendix_def_robustness_decomposition} with convex Gaussian states replaced by separable states~\cite{ViTa99}. The optimal decomposition for the latter~\cite{ViTa99} yields the upper bound, and a witness yields the matching lower bound. We first set up the encoding and then prove the upper and the lower bound in turn.

    We use the logical encoding $\ket{0_\enclogical} = \ket{00}$, $\ket{1_\enclogical} = \ket{11}$ on each of the pairs of qubits $(1,2)$ and $(3,4)$. For any $A \in U(2)$, the MG $G(A, A)$ acts on $\operatorname{span}\{\ket{0_\enclogical}, \ket{1_\enclogical}\}$ as the logical unitary $A_\enclogical$. Hence every logical product state $A_\enclogical\ket{0_\enclogical} \otimes B_\enclogical\ket{0_\enclogical}$ is encoded as the pure FGS $G(A,A)_{12}\, G(B,B)_{34} \ket{0000}$, and every separable two-qubit state as a convex Gaussian state. In the logical space, $\ket{\psi_\varphi}$ becomes the two-qubit state
    \[ \ket{\psi_{\varphi,\enclogical}} = \tfrac12\bigl(\ket{00} + \ket{01} + \ket{10} + \ee^{\ii\varphi}\ket{11}\bigr). \]
    Next, we bring the logical state into Schmidt form by logical unitaries, i.e., there are MGs $U_{12}$ and $U_{34}$ of the form $G(A,A)$, acting on qubits $1,2$ and $3,4$, respectively, such that
    \[ \ket{\psi_{a,b}} = U_{12} U_{34} \ket{\psi_\varphi} = a\ket{0000} + b\ket{1111}, \]
    with Schmidt coefficients~\cite{HeJo19}
    \[ a = \sqrt{\tfrac12\bigl(1 + \abs{\cos(\varphi/2)}\bigr)}, \qquad b = \sqrt{\tfrac12\bigl(1 - \abs{\cos(\varphi/2)}\bigr)}. \]
    In particular, $a^2 + b^2 = 1$ and $2ab = \abs{\sin(\varphi/2)}$. In the following, we work with $\ket{\psi_{a,b}}$ and denote its logical state, defined analogously to $\ket{\psi_{\varphi,\enclogical}}$, by $\ket{\psi_{a,b,\enclogical}} = a\ket{00} + b\ket{11}$.

    Since separable states are encoded as convex Gaussian states, any decomposition of $\ketbra{\psi_{a,b,\enclogical}}$ into separable states yields a feasible decomposition~\eqref{eq:appendix_def_robustness_decomposition} of $\ketbra{\psi_{a,b}}$. We use the optimal one of Ref.~\cite{ViTa99}, which we reproduce here for completeness. With $\omega = \ee^{2\pi\ii/3}$, we define the two-qubit states
    \[ \ket{e_r} = \frac{1}{\sqrt{a+b}} \bigl( \sqrt{a}\ket{00} + \omega^r \sqrt{b}\ket{11} \bigr), \qquad r = 0,1,2, \]
    and the convex Gaussian states
    \begin{align*}
        \sigma^+ &= \frac13 \sum_{r=0}^{2} \ketbra{e_r} \otimes \ketbra{e_{-r}}, \\
        \sigma^- &= \frac12 \bigl( \ketbra{0011} + \ketbra{1100} \bigr).
    \end{align*}
    Since $\sum_{r=0}^{2} \omega^{kr} = 0$ for $k = \pm1, \pm2$, all terms of $\ketbra{e_r} \otimes \ketbra{e_{-r}}$ that carry a phase average out, so that $(a+b)^2 \sigma^+ = \ketbra{\psi_{a,b}} + 2ab\, \sigma^-$. Hence Eq.~\eqref{eq:appendix_def_robustness_decomposition} holds with $s = (a+b)^2 - 1 = 2ab$, which shows that $\robustness(\ket{\psi_{a,b}}) \leq 2ab$. The value $2ab$ coincides with the robustness of entanglement of $\ket{\psi_{a,b,\enclogical}}$~\cite{ViTa99}. Since, however, the encoded separable states form a strict subset of the convex Gaussian states, the reverse inequality does not immediately follow.

    Instead, for the lower bound, we use a witness approach~\cite{Brandao2005witness}: we call a Hermitian operator $W$ a normalized witness if $0 \leq \Tr(W\sigma) \leq 1$ for all convex Gaussian states $\sigma$. Inserting any feasible decomposition~\eqref{eq:appendix_def_robustness_decomposition} and using $\Tr(W\sigma^+) \geq 0$ and $\Tr(W\sigma^-) \leq 1$ gives $\bra\psi W \ket\psi = (1+s)\Tr(W\sigma^+) - s\Tr(W\sigma^-) \geq -s$, and hence
    \[ \robustness(\ket\psi) \geq -\bra\psi W \ket\psi. \]
    We take $W = \id - \ketbra{\Omega}$ with the unnormalized vector $\ket\Omega = \ket{0000} + \ket{1111} = \sqrt2\,\ket{\mathrm{GHZ}_4}$. Then $\bra{\psi_{a,b}} W \ket{\psi_{a,b}} = 1 - (a+b)^2 = -2ab$, which matches the upper bound.

    It remains to prove that $W$ is a normalized witness. For a pure FGS $\ket{g}$, we have $\bra{g} W \ket{g} = 1 - 2\abs{\braket{\mathrm{GHZ}_4}{g}}^2$. It therefore suffices to show that the Gaussian fidelity of $\ket{\mathrm{GHZ}_4}$, i.e., $\max_{\ket{g}} \abs{\braket{\mathrm{GHZ}_4}{g}}^2$ with the maximum over all pure FGSs $\ket{g}$, is at most $1/2$. This bound is known~\cite{Oszmaniec2014noisy,DiKo24,ReOs24}. We provide here an additional short proof that extends to GHZ states on more qubits and could therefore be of independent interest. First, note that odd FGSs have zero overlap with $\ket{\mathrm{GHZ}_4}$. Next, we use that every even pure FGS can be written as $\ket{g} = \ee^{\ii\theta} K A \ket{0000}$, where $K$ is a passive (particle-number-preserving) Gaussian unitary and $A = \exp(\lambda_1 \majo{1}\majo{3}) \exp(\lambda_2 \majo{5}\majo{7})$~\cite{ReOs24}, such that $A\ket{0000} = (\cos\lambda_1\ket{00} + \sin\lambda_1\ket{11}) \otimes (\cos\lambda_2\ket{00} + \sin\lambda_2\ket{11})$. Since $K$ acts on $\ket{0000}$ and $\ket{1111}$ only by phases, the triangle and Cauchy--Schwarz inequalities give
    \[ \abs{\braket{\mathrm{GHZ}_4}{g}} \leq \tfrac{1}{\sqrt2} \bigl( \abs{\cos\lambda_1 \cos\lambda_2} + \abs{\sin\lambda_1 \sin\lambda_2} \bigr) \leq \tfrac{1}{\sqrt2}. \]
    Hence $0 \leq \bra{g} W \ket{g} \leq 1$ for all pure FGSs, and by linearity for all convex Gaussian states. This shows that $W$ is indeed a normalized witness, and establishes the lower bound. Together with the upper bound, we have $\robustness(\ket\psi) = 2ab = \abs{\sin(\varphi/2)}$.

\section{Non-Gaussianity capacity of resourceful gates}\label{sec:robustness_nongaussianity_gate}

In this appendix, we compute the maximal robustness of non-Gaussianity that a resourceful gate $\resgate(\alpha) = \exp(\ii\alpha Z_1 Z_2)$ acting on the first two qubits can create when applied to a pure FGS. We denote this maximum by
    \[ \robustness_{\max}\bigl(\resgate(\alpha)\bigr) = \max_{\ket{g}} \robustness\bigl(\resgate(\alpha)\ket{g}\bigr), \]
    where the maximum is over all pure $n$-qubit FGSs $\ket{g}$, with $n \geq 4$. We show that
    \begin{equation}\label{eq:gate_robustness}
        \robustness_{\max}\bigl(\resgate(\alpha)\bigr) = \abs{\sin 2\alpha}.
    \end{equation}
    This maximum is the counterpart of the magic capacity of Ref.~\cite{Seddon2019magic}, which is the maximal robustness of magic that a channel generates from a stabilizer state. In the convention of that work, where the robustness denotes the minimal 1-norm, the capacity of $\resgate(\alpha)$ is $1 + 2\robustness_{\max}\bigl(\resgate(\alpha)\bigr) = 1 + 2\abs{\sin 2\alpha}$.

    To prove Eq.~\eqref{eq:gate_robustness}, we first reduce the problem to four qubits. Then, we bring the FGS into the normal form of Botero and Reznik~\cite{BoRe04}, in which the gate acts as an entangling gate between the two logical qubits of App.~\ref{sec:robustness_nongaussianity_state}, and read off the robustness from the Schmidt coefficients of the encoded state.

    We now show that it suffices to consider $n = 4$. Indeed, as in Sec.~\ref{sec:width_reduction_expectation}, writing $\ket{g}$ in RSF gives $\ket{g} = U' \bigl(\ket{g'} \otimes \ket{0^{n-4}}\bigr)$ with a pure four-qubit FGS $\ket{g'} = U_{23} U_{34} U_{12} \ket{0000}$ and an MGC $U'$ acting on qubits $3,\ldots,n$ and hence commuting with $\resgate(\alpha)$. Since $\robustness$ is invariant under Gaussian unitaries, and since tensoring with $\ket{0^{n-4}}$ and tracing it out both map convex Gaussian states to convex Gaussian states, we obtain $\robustness\bigl(\resgate(\alpha)\ket{g}\bigr) = \robustness\bigl(\resgate(\alpha)\ket{g'}\bigr)$.
    Thus, we have to determine $\robustness\bigl(\resgate(\alpha)\ket{g}\bigr)$ for every pure four-qubit FGS $\ket{g}$. By the result of Botero and Reznik~\cite{BoRe04}, every pure four-qubit FGS can be written as
    \begin{equation}\label{eq:botero_reznik_form}
        \ket{g} = W_{12} W_{34}\, \mathrm{fSWAP}_{23} \bigl( \ket{p_1}_{12} \otimes \ket{p_2}_{34} \bigr),
    \end{equation}
    with two pairs $\ket{p_i} = \cos\theta_i\ket{00} + \sin\theta_i\ket{11}$. Here, $W_{12}$ and $W_{34}$ are Gaussian unitaries acting on qubits $1,2$ and on qubits $3,4$, respectively, and $\mathrm{fSWAP}_{23}$ is the fermionic swap $G(Z,X)$ acting on qubits $2,3$. We show that
    \begin{equation}\label{eq:gate_robustness_state}
        \robustness\bigl(\resgate(\alpha)\ket{g}\bigr) = \abs{\sin 2\alpha}\, \abs{\sin 2\theta_1 \sin 2\theta_2}.
    \end{equation}
    We now move the Gaussian unitaries in Eq.~\eqref{eq:botero_reznik_form} past the gate. The operator $W_{34}$ commutes with $\resgate(\alpha)$ trivially since it acts on different qubits. The operator $W_{12}$ commutes with $Z_1 Z_2$ if it is parity preserving. Otherwise, it anticommutes with $Z_1 Z_2$, so that $\resgate(\alpha) W_{12} = W_{12} \resgate(-\alpha)$. The fermionic swap satisfies $\mathrm{fSWAP}_{23}^\dagger = \mathrm{fSWAP}_{23}$ and exchanges $Z_2$ and $Z_3$, so that $\resgate(\alpha)\, \mathrm{fSWAP}_{23} = \mathrm{fSWAP}_{23} \exp(\ii\alpha Z_1 Z_3)$. Hence
    \[ \resgate(\alpha)\ket{g} = W_{12} W_{34}\, \mathrm{fSWAP}_{23}\, \ee^{\pm\ii\alpha Z_1 Z_3} \bigl( \ket{p_1}_{12} \otimes \ket{p_2}_{34} \bigr). \]
    Using again the invariance of $\robustness$ under Gaussian unitaries, it follows that
    \[ \robustness\bigl(\resgate(\alpha)\ket{g}\bigr) = \robustness\bigl(\ee^{\pm\ii\alpha Z_1 Z_3} \ket{p_1}_{12} \ket{p_2}_{34}\bigr). \]

    We now use the logical encoding $\ket{0_\enclogical} = \ket{00}$, $\ket{1_\enclogical} = \ket{11}$ of App.~\ref{sec:robustness_nongaussianity_state} on the pairs of qubits $(1,2)$ and $(3,4)$. The pairs become the logical states $\ket{p_{i,\enclogical}} = \cos\theta_i\ket{0} + \sin\theta_i\ket{1}$, and $Z_1$ and $Z_3$ act as the logical $Z$ on the first and the second logical qubit, respectively. In the logical basis, the state $\ee^{\ii\alpha Z_1 Z_3} \ket{p_1}_{12} \ket{p_2}_{34}$ thus becomes
    \[ \ee^{\ii\alpha Z \otimes Z} \bigl( \ket{p_{1,\enclogical}} \otimes \ket{p_{2,\enclogical}} \bigr) = \sum_{j,k} \Psi_{jk} \ket{j}\ket{k}, \]
    with the coefficient matrix
    \[ \Psi = \begin{pmatrix} \ee^{\ii\alpha}\cos\theta_1\cos\theta_2 & \ee^{-\ii\alpha}\cos\theta_1\sin\theta_2 \\ \ee^{-\ii\alpha}\sin\theta_1\cos\theta_2 & \ee^{\ii\alpha}\sin\theta_1\sin\theta_2 \end{pmatrix}. \]

    From the discussion in App.~\ref{sec:robustness_nongaussianity_state}, it follows that $\robustness\bigl(\resgate(\alpha)\ket{g}\bigr) = 2ab$, where $a, b \geq 0$ are the Schmidt coefficients of this logical state. These are the singular values of $\Psi$, so that $ab = \abs{\det\Psi} = \frac12 \abs{\sin 2\alpha}\, \abs{\sin 2\theta_1 \sin 2\theta_2}$. Hence
    \[ \robustness\bigl(\resgate(\alpha)\ket{g}\bigr) = 2ab = \abs{\sin 2\alpha}\, \abs{\sin 2\theta_1 \sin 2\theta_2}, \]
    which is Eq.~\eqref{eq:gate_robustness_state}. Maximizing over $\theta_1$ and $\theta_2$ gives Eq.~\eqref{eq:gate_robustness}.

    With the maximal robustness $\robustness_{\max}\bigl(\resgate(\alpha)\bigr)$ derived here, the 1-norm of the optimal decomposition at every elimination step of Algorithm~\ref{alg:nested} is at most $1 + 2\abs{\sin 2\alpha}$, uniformly over all branches. This bounds the sampling overhead in Theorem~\ref{thm:robustness_trading}.

\section{Relation to other approaches}\label{app:related_approaches}

In this appendix, we relate the width reduction of Sec.~\ref{sec:width_reduction_expectation} to two other approaches. In App.~\ref{app:pbc_comparison}, we compare it with Pauli-based computation and specify in which sense both are universal models that admit a width reduction. In App.~\ref{app:unitary_decomposition}, we describe a variant of Algorithm~\ref{alg:nested} in which the resourceful gates are decomposed as unitaries, instead of the states that they generate. This variant requires fewer runs, but the circuits obtained deviate from the ones considered in the main text.

\subsection{Pauli-based computation}\label{app:pbc_comparison}

Here, we compare the width reduction of Sec.~\ref{sec:width_reduction_expectation} with Pauli-based computation (PBC)~\cite{BrSm16} (cf.\ Sec.~\ref{subsec:prelim_pbc}). In both cases, two statements have to be kept apart. (i) The computational model is universal, i.e., every polynomial-size quantum circuit can be simulated within the model at polynomial overhead. (ii) Within the model, qubits can be removed at the cost of a larger number of runs. As we explain below, the statements do not imply that the width of an arbitrary circuit can be reduced below its original width.

We first recall the two statements for PBC. (i) A circuit on $n$ qubits that consists of Clifford gates and $m_\text{T}$ $T$ gates can be simulated by a PBC on $m_\text{T}$ qubits~\cite{BrSm16}. (ii) A PBC on $m_\text{T}$ qubits can be simulated by PBCs on $m_\text{T}-k$ qubits, with a number of runs that is exponential in $k$~\cite{BrSm16}. The width that is reduced in (ii) is the width of the PBC, i.e., the number of $T$ gates, and not the width $n$ of the original circuit.

The same two statements hold in our case. Here, the computational model consists of the circuits considered in Sec.~\ref{sec:width_reduction_expectation}, i.e., brickwork circuits whose width exceeds their depth by one and whose resourceful gates act only on the first two qubits (square EDBCs). (i) This model is universal: a circuit on $n$ qubits that comprises MGs and $m_\text{R} = \operatorname{poly}(n)$ resourceful gates, applied to a pure FGS, can be compiled into a generalized RSF~\cite{LaMo26} (see Fig.~\ref{fig:rsf}b), in which every resourceful gate acts on the first two qubits and is followed by two diagonals of MGs. This is a brickwork circuit of depth $4m_\text{R}+n-3$ and width $n$. After padding with $4m_\text{R}-2$ idle qubits, its width exceeds its depth by one, so that it is a square EDBC and thus belongs to our model. The width of the padded circuit is thus $n+4m_\text{R}-2$. (ii) In the generalized RSF, resourceful gates occur only in every fourth layer (cf.~Fig.~\ref{fig:rsf}), so that each elimination step of Algorithm~\ref{alg:nested} can apply four layers at once and removes four qubits. By Theorem~\ref{thm:robustness_trading}, eliminating $j$ resourceful gates therefore reduces the width of the model to $n+4(m_\text{R}-j)-2$, and increases the number of runs by a factor of at most $9^j$.

The two constructions differ in the width of the model: it is $m_\text{T}$ for PBC and $n+4m_\text{R}-2$ in our case. The contribution $4m_\text{R}$ corresponds to the width $m_\text{T}$ of a PBC, since it accounts for the qubits that carry the resource: implementing the resourceful gates via gadgets, with all magic states provided at the beginning as in PBC, would likewise require about $4m_\text{R}$ additional qubits, since fermionic magic states are supported on at least four qubits~\cite{HeJo19}. The contribution $n$ has no counterpart in PBC, where the $n$ qubits of the original circuit are removed entirely. It does not change the order of the width if $m_\text{R} \geq n$, as is the case for generic circuits with polynomially many gates. Note that circuits that belong to our model from the outset, such as those that arise from Trotterized impurity dynamics (see Sec.~\ref{sec:continuous_time_simulation}), need not be compiled. No qubits are added in this case, and Theorem~\ref{thm:robustness_trading} reduces the width of the given circuit.

For $m_\text{R}<n$, the contribution $n$ can be avoided if only a single qubit is measured at the output, as is customary for decision problems. Without loss of generality, this is the first qubit, since fermionic swap gates can move any $Z$ measurement to the first position~\cite{Jozsa2008matchgates} (cf.\ App.~\ref{sec:rsf_implementation}). The outcome then depends only on the gates in the backward light cone of the first qubit. Of these, the MGs outside the forward light cone of the resourceful gates can be applied classically to the input FGS (cf.\ Algorithm~\ref{alg:lightcone}). The quantum computer then requires only the reduced state of the resulting FGS on the qubits on which the remaining gates act. In the generalized RSF, these are at most the first $2m_\text{R}+1$ qubits, independently of $n$ (see Fig.~\ref{fig:rsf}b), or the first $m_\text{R}+1$ qubits for a circuit in which every gate on the first two qubits is resourceful. The width is then determined by the number of resourceful gates alone, as in PBC. This restriction is the circuit counterpart of Sec.~\ref{subsec:reduction_general}, where the simulation is restricted to the intersection of the backward light cone of a local observable with the forward light cone of the impurity. Eliminating the first $j$ resourceful gates leaves a generalized RSF with $m_\text{R}-j$ resourceful gates, once the MGs outside the forward light cone of the remaining resourceful gates have been applied classically to the input FGS. Every eliminated resourceful gate thus removes two qubits. As long as $2(m_\text{R}-j)+1 \geq n$, however, the light cone contains all $n$ qubits of the original circuit. Beyond them, it contains only idle qubits of the padding, which can be ignored. The width then remains $n$, and our procedure simply reduces the depth of the circuit. The same observation holds if all qubits are measured.

\subsection{Decomposition of the resourceful gates as unitaries}\label{app:unitary_decomposition}

Recall that the computational model of the main text consists of brickwork circuits whose resourceful gates act only on the first two qubits, applied to a pure FGS. Within this model, Algorithm~\ref{alg:nested} decomposes the states that the resourceful gates generate into pure FGSs, which increases the number of runs by a factor of at most $(1+2\abs{\sin 2\alpha})^2 \leq 9$ per eliminated gate. For classical simulations, a smaller overhead is obtained by decomposing state vectors or gates, instead of density matrices or channels: a state is written as a superposition of pure FGSs~\cite{DiKo24,ReOs24,Cudby2023gaussian}, or a gate as a linear combination of Gaussian unitaries~\cite{Dias2026decompositions}. The overhead is then controlled by the \emph{Gaussian extent}~\cite{DiKo24,ReOs24,Cudby2023gaussian}, i.e., by the minimal squared 1-norm of the coefficients of such a decomposition, rather than by the robustness. Here, we describe how the decomposition of the gates can be used for the width reduction of Sec.~\ref{sec:width_reduction_expectation}. The number of runs then increases by a factor of at most $(1+\abs{\sin 2\alpha})^2 \leq 4$ per eliminated gate. In return, the quantum computer requires an ancillary qubit and has to prepare superpositions of two FGSs, which are in general not FGSs. We thus leave the model of the main text.

We use the setting of Sec.~\ref{sec:width_reduction_expectation}: a brickwork circuit of depth $d$ is applied to a pure FGS $\ket\psi$ on $n = d+1$ qubits. All qubits are then measured in the computational basis, and the task is to estimate the expectation value $\mathbb{E}[f]$ of a function $f$ of the outcomes $z$. Here, we eliminate the first $j$ resourceful gates. We write the layers $2i-1$ and $2i$ as $G_i\,\resgate(\alpha_i)$, where the MGC $G_i$ collects all other gates of these two layers. Since $\resgate(\alpha) = \cos\alpha\,\id + \ii\sin\alpha\, Z_1 Z_2$ and $Z_1 Z_2$ is a Gaussian unitary, the state $\ket{\psi_j}$ after the first $2j$ layers is a superposition of pure FGSs,
\begin{equation}\label{eq:unitary_decomposition}
    \ket{\psi_j} = G_j\,\resgate(\alpha_j) \cdots G_1\,\resgate(\alpha_1) \ket\psi = \sum_{l \in \{0,1\}^j} a_l \ket{g_l},
\end{equation}
with FGSs $\ket{g_l} = G_j (Z_1 Z_2)^{l_j} \cdots G_1 (Z_1 Z_2)^{l_1} \ket\psi$ and $a_l = \prod_{i=1}^{j} (\cos\alpha_i)^{1-l_i} (\ii\sin\alpha_i)^{l_i}$. The squared 1-norm of its coefficients is
\begin{equation}\label{eq:unitary_decomposition_norm}
    \xi_j = \Bigl( \sum_l \abs{a_l} \Bigr)^2 = \prod_{i=1}^{j} \bigl( 1 + \abs{\sin 2\alpha_i} \bigr).
\end{equation}
Each factor $1+\abs{\sin 2\alpha_i}$ is the Gaussian extent of $\resgate(\alpha_i)$, i.e., the minimal squared 1-norm over all decompositions of this gate into Gaussian unitaries~\cite{Dias2026decompositions}. Hence, no other decomposition of the individual gates into Gaussian unitaries leads to a smaller value of $\xi_j$.

The expectation value is then a sum over pairs of terms,
\begin{equation}\label{eq:unitary_decomposition_pairs}
    \mathbb{E}[f] = \bra{\psi_j} W \ket{\psi_j} = \sum_{l,l'} a_l^*\, a_{l'} \bra{g_l} W \ket{g_{l'}},
\end{equation}
where $W = U_\text{r}^\dagger F\, U_\text{r}$, $U_\text{r}$ denotes the remaining $d-2j$ layers of the circuit and $F = \sum_z f(z) \ketbra{z}$. The terms with $l \neq l'$ are not expectation values in a state. They can be estimated with a Hadamard test, as in circuit cutting~\cite{BrSm16,Harrow2025cuts}. A single output sample $Y$ is produced by the following algorithm.
\begin{algo}[Sampling with gates decomposed as unitaries]\label{alg:unitary_decomposition}\leavevmode
\begin{itemize}
    \item (classically) Draw $l$ and $l'$ independently, with the probabilities $\abs{a_l}/\sqrt{\xi_j}$ and $\abs{a_{l'}}/\sqrt{\xi_j}$, respectively.\footnote{Since $\abs{a_l}$ is a product over the gates, every bit $l_i$ is drawn independently and equals $1$ with probability $\abs{\sin\alpha_i}/(\abs{\cos\alpha_i}+\abs{\sin\alpha_i})$. Sampling the $j$ bits of $l$ thus requires only $\mathcal{O}(j)$ operations.}
    \item (quantum) Prepare an ancillary qubit and the $n$ qubits in the state
    \begin{equation}\label{eq:hadamard_state}
        \ket{\chi_{ll'}} = \frac{1}{\sqrt2} \bigl( \ket0 \ket{g_l} + \omega_{ll'} \ket1 \ket{g_{l'}} \bigr), \quad \omega_{ll'} = \frac{a_l^*\, a_{l'}}{\abs{a_l a_{l'}}}.
    \end{equation}
    \item (quantum) Apply $U_\text{r}$ to the $n$ qubits and measure them in the computational basis, with the outcomes $z$. Measure the ancillary qubit in the $X$ basis, with the outcome $s = \pm 1$.
    \item Output $Y = \xi_j\, s\, f(z)$.
\end{itemize}
\end{algo}

For given $l$ and $l'$, the expectation value of $s f(z)$ is $\bra{\chi_{ll'}} X \otimes W \ket{\chi_{ll'}} = \operatorname{Re}\bigl( \omega_{ll'} \bra{g_l} W \ket{g_{l'}} \bigr)$. Averaging over $l$ and $l'$, we obtain
\begin{align}\label{eq:hadamard_average}
    \mathbb{E}[Y] &= \xi_j \sum_{l,l'} \frac{\abs{a_l a_{l'}}}{\xi_j} \operatorname{Re}\bigl( \omega_{ll'} \bra{g_l} W \ket{g_{l'}} \bigr) \nonumber \\
    &= \operatorname{Re} \sum_{l,l'} a_l^*\, a_{l'} \bra{g_l} W \ket{g_{l'}} = \mathbb{E}[f],
\end{align}
where we used $\abs{a_l a_{l'}}\, \omega_{ll'} = a_l^*\, a_{l'}$ and Eq.~\eqref{eq:unitary_decomposition_pairs}. Moreover, $\abs{Y} \leq \xi_j$. As in Sec.~\ref{sec:width_reduction_expectation}, Hoeffding's inequality then shows that $K = \lceil 2\xi_j^2 \epsilon^{-2} \ln(2/\delta) \rceil$ runs suffice to estimate $\mathbb{E}[f]$ up to additive error $\epsilon$ with failure probability at most $\delta$. Compared with Theorem~\ref{thm:robustness_trading}, every factor $1 + 2\abs{\sin 2\alpha_i}$ of $\Gamma_{n'}$ is replaced by $1 + \abs{\sin 2\alpha_i}$. So far, the quantum computer acts on all $n$ qubits and the ancillary qubit. The counterpart of Theorem~\ref{thm:robustness_trading} is obtained once the width is reduced as well, which we describe next.

To reduce the width, we proceed as in Algorithm~\ref{alg:lightcone}. Since $\ket{\chi_{ll'}}$ is not an FGS, this requires two modifications of the algorithm. As in Sec.~\ref{sec:width_reduction_sampling}, we decompose $U_\text{r} = U_\text{nG} U_\text{G}$, where $U_\text{nG}$ acts only on the first $n' = n-2j$ qubits in $\quantReg = \{1,\ldots,n'\}$, so that the outcomes $y$ on the remaining qubits $\clasReg$ can be drawn first. The first modification concerns the sampling of $y$. The two terms of $\ket{\chi_{ll'}}$ in Eq.~\eqref{eq:hadamard_state} are entangled with orthogonal states of the ancillary qubit. Since neither $U_\text{nG}$ nor $U_\text{G}$ acts on that qubit, $y$ can be sampled instead from the equal mixture $\tfrac12 [p_l(y) + p_{l'}(y)]$ of the outcome distributions $p_l$ and $p_{l'}$ of the FGSs $U_\text{G}\ket{g_l}$ and $U_\text{G}\ket{g_{l'}}$. The second modification concerns the state conditioned on $y$. Instead of a single FGS on $\quantReg$, it is the state
\begin{equation}\label{eq:hadamard_conditional_state}
    \ket{\chi_{ll'}(y)} \propto \ket0\, \bra{y}_{\clasReg} U_\text{G} \ket{g_l} + \omega_{ll'} \ket1\, \bra{y}_{\clasReg} U_\text{G} \ket{g_{l'}}
\end{equation}
of the ancillary qubit and the qubits of $\quantReg$, i.e., a superposition of two pure FGSs on $\quantReg$ with the weights $\sqrt{p_l(y)}$ and $\sqrt{p_{l'}(y)}$. The relative phase of the two terms is required as well. It is not contained in the CMs of the two FGSs, so that a phase-sensitive representation of FGSs has to be used~\cite{DiKo24,ReOs24,LaMo26}. The quantum computer prepares $\ket{\chi_{ll'}(y)}$ on $n'+1$ qubits, applies $U_\text{nG}$ and measures as in Algorithm~\ref{alg:unitary_decomposition}.

The state $\ket{\chi_{ll'}(y)}$ can be prepared by bringing the ancillary qubit into a superposition and applying controlled MGs.\footnote{To compile a controlled MGC, we write (for example) the MGC as a product of rotations $\exp(\theta\majo{k}\majo{l})$~\cite{Kivlichan2018linear,DallaireDemers2019lowdepth,Oszmaniec2022fermion,ReOs24,DiKo24}. Controlled on an ancillary qubit with the Majorana operators $\gamma_1^a$ and $\gamma_2^a$, each rotation becomes $\exp(\tfrac{\theta}{2}\majo{k}\majo{l})\exp(\tfrac{\ii\theta}{2}\gamma_1^a\gamma_2^a\majo{k}\majo{l})$, i.e., a Gaussian rotation and the gate $\resgate(\pm\theta/2)$ conjugated by an MGC. If only MGs and the gates $\resgate(\alpha)$ are available, one may instead prepare two ancillary qubits in the state $(\ket{00}+\ket{11})/\sqrt2$ (cf.\ the construction in Sec.~\ref{subsec:concrete_physical_scenarios}).} Since the state that the quantum computer prepares is in general not an FGS, the computation on the $n'+1$ qubits is not a circuit of the model considered in the main text. The analogy with PBC discussed in App.~\ref{app:pbc_comparison} is thus lost. There, the computation on fewer qubits belongs to the same model as the original one. A PBC on $m_\text{T}$ qubits is replaced by PBCs on $m_\text{T}-k$ qubits, and, by Theorem~\ref{thm:robustness_trading}, a circuit of width $n$ is replaced by circuits of the same form of width $n'$. Nevertheless, the width is reduced in this variant as well: the quantum computer requires $n'+1$ instead of $n$ qubits, with a number of runs set by $\xi_j$ instead of $\Gamma_{n'}$.

\section{Truncated Trotter evolution for local observables in a spin chain}\label{app:trotter_trunc}
Here, we prove Eq.~\eqref{eq:lightcone_edge_trunc_LR}, using the notation of Sec.~\ref{sec:width_reduction_local}.
Equation~\eqref{eq:lightcone_edge_trunc_LR} states that the circuit $U_1U_\text{T}^{\dagger}$ can be approximated by the circuit $U_1^{(\quantReg)} {U_\text{T}^{(\quantReg)}}^\dagger$, in which all gates that act on the $m$ leftmost qubits have been replaced by identity gates, up to an operator-norm error that decays exponentially with the margin $\ell$.
The brickwork circuits $U_1$ and $U_\text{T}$ arise from a Trotter approximation for continuous-time dynamics up to a time $t_m$. Writing $t_m=N\trot$ for an integer $N$, 
both $U_1$ and $U_\text{T}$ comprise $2N$ layers, which can be labeled such that layer $k$ corresponds to the time $\tau_k=(\lceil k/2\rceil-1)\trot$. 

Recall that the circuit $U_\text{T}$ is obtained from $U_1$ by replacing, within each layer $k$, the gate $e^{-\ii h_{j,j+1}\trot}=e^{-\ii h^{(0)}_{j,j+1}\trot}\resgate(-V_j\trot)$ with the gate $e^{-\ii h^{(0)}_{j,j+1}\trot}$ for all qubit pairs $(j,j+1)$ with $j>m+v(t_m-\tau_k)+\ell$. We let $S_k$ denote the set of indices $j$ to which this applies in layer $k$. Let us write $U_\text{T}=L_{2N}L_{2N-1}\cdots L_1$, where $L_k$ represents layer $k$, and $W_k=\prod_{j\in S_k}\resgate(-V_j\trot)$. Then we can write $U_1=L_{2N}W_{2N}\cdots L_1W_1$. Defining $L_{> k}=L_{2N}\cdots L_{k+1}$ as well as the dressed gates $D_k=L_{> k}W_kL_{> k}^{\dagger}$, we thus observe that the unitary $U_1 U_\text{T}^{\dagger}$ appearing in Eq.~\eqref{eq:lightcone_edge_trunc_LR} can be written as
\[
    U_1 U_\text{T}^{\dagger}=D_{2N}\cdots D_1,
\]
where we used the fact that $L_kW_k=W_kL_k$.
Additionally, we define $L_k^{(\quantReg)}$ by restricting $L_k$ to the subsystem $\quantReg=\{m+1,\ldots,n\}$, i.e., by replacing with identity gates all gates in $L_k$ that act on $\clasReg=\{1,\ldots,m\}$. We can then similarly define $L^{(\quantReg)}_{> k}=L_{2N}^{(\quantReg)}\cdots L_{k+1}^{(\quantReg)}$ and $D_k^{(\quantReg)}=L_{> k}^{(\quantReg)}W_k{L_{> k}^{(\quantReg)}}^{\dagger}$ (note that $W_k$ acts only on $\quantReg$), so that
\[
    U_1^{(\quantReg)} {U_\text{T}^{(\quantReg)}}^{\dagger}=D_{2N}^{(\quantReg)}\cdots D_1^{(\quantReg)}.
\]
Overall, this amounts to
\begin{equation}\label{eq:LR_trotter_external_sum}
    \opnorm{U_1 U_\text{T}^{\dagger}-U_1^{(\quantReg)} {U_\text{T}^{(\quantReg)}}^{\dagger}}\le\sum_{k=1}^{2N}\opnorm{D_k-D_k^{(\quantReg)}}.
\end{equation}

We therefore proceed by deriving a bound on $\opnorm{D_k-D_k^{(\quantReg)}}$. For this purpose, we write, for each $k$, $L_k=L_k^{(\quantReg)}L_k'$, where $L_k'$ groups all the gates in $L_k$ that act nontrivially on $\clasReg$, including the gate acting on the qubit pair $(m,m+1)$ at the boundary between $\quantReg$ and $\clasReg$, which appears every second layer. For convenience, we also introduce for each $k$ and $q\ge k+1$ a superoperator $\mathcal{D}_{k,q}^{(\quantReg)}$, defined so that $\mathcal{D}_{k,q}^{(\quantReg)}(O)=L_{q-1}^{(\quantReg)}\cdots L_{k+1}^{(\quantReg)}O {L_{k+1}^{(\quantReg)}}^{\dagger}\cdots {L_{q-1}^{(\quantReg)}}^{\dagger}$, which corresponds to conjugating the operator $O$ by $q-k-1$ layers of $U_\text{T}^{(\quantReg)}$ (we set $\mathcal{D}_{k,k+1}^{(\quantReg)}(O)=O$). Using a telescoping sum, we then have
\[
\begin{split}
   & D_k-D_k^{(\quantReg)}\nonumber\\
   & = \!\!\!\sum_{q=k+1}^{2N}\!\! L_{> q}L_q^{(\quantReg)}\!\left(L_q' \mathcal{D}_{k,q}^{(\quantReg)}(W_k){L_q'}^{\dagger}- \mathcal{D}_{k,q}^{(\quantReg)}(W_k) \right)\! {L_q^{(\quantReg)}}^{\dagger}\! L_{> q}^{\dagger}.
\end{split}
\]
We observe that $L_q'$ contains at most one gate that acts on $\quantReg$, which is the one acting on qubits $m$ and $m+1$; this gate appears only every second layer, and we assume that these are the layers with even $q$ (the other case yields a bound that is no larger). This implies that
\begin{equation}\label{eq:LR_trotter_mid_sum}
    \opnorm{D_k-D_k^{(\quantReg)}}\le \sum_{s=\lfloor k/2\rfloor+1}^{N}\,\opnorm{[e^{-\ii h_{m,m+1}\trot},\mathcal{D}_{k,2s}^{(\quantReg)}(W_k)]}.
\end{equation}

Recall now that each $W_k$ is a product of gates $\resgate(-V_j\trot)=\cos(V_j\trot)\id-\ii\sin(V_j\trot)Z_jZ_{j+1}$, and note that $\mathcal{D}_{k,q}^{(\quantReg)}$ 
satisfies $\mathcal{D}_{k,q}^{(\quantReg)}(O_1O_2)=\mathcal{D}_{k,q}^{(\quantReg)}(O_1)\,\mathcal{D}_{k,q}^{(\quantReg)}(O_2)$. Accordingly, each term in the last sum can be bounded as follows:
\[
\begin{split}
    &\opnorm{[e^{-\ii h_{m,m+1}\trot},\mathcal{D}_{k,2s}^{(\quantReg)}(W_k)]}\nonumber\\
    &\quad\le\sum_{j\in S_k}|\sin (V_j\trot)|\cdot\opnorm{[e^{-\ii h_{m,m+1}\trot},\mathcal{D}_{k,2s}^{(\quantReg)}(Z_jZ_{j+1})]}.
\end{split}
\]
Furthermore, for a Hermitian operator $\eta$ and any operator $O$, we have
\begin{equation}\label{eq:small_exp_commutator}
    O-\ee^{-\ii\trot\, \eta}O\ee^{\ii\trot \,\eta}=\ii\int_0^{\trot} d\tau \ee^{-\ii\tau\eta}[\eta,O]\ee^{\ii\tau\eta},
\end{equation}
hence $\opnorm{[\ee^{-\ii\trot \eta},O]}\le\trot\opnorm{[\eta,O]}$. This entails that
\begin{align}\label{eq:LR_trotter_internal_sum}
    &\opnorm{[e^{-\ii h_{m,m+1}\trot},\mathcal{D}_{k,2s}^{(\quantReg)}(W_k)]}\nonumber\\
    &\le\trot\sum_{j\in S_k}|\sin (V_j\trot)|\cdot\opnorm{[ h_{m,m+1},\mathcal{D}_{k,2s}^{(\quantReg)}(Z_jZ_{j+1})]}.
\end{align}
To bound each term in this sum, we need a Lieb--Robinson bound similar to Eq.~\eqref{eq:LR_bound} that applies to the Trotter circuit $U_\text{T}^{(\quantReg)}$ rather than to the continuous-time dynamics. We now show that such a bound holds with the same Lieb--Robinson velocity as that of the original Hamiltonian\footnote{The Trotter circuit $U_\text{T}^{(\quantReg)}$ can be seen as generated by a time-dependent (piecewise-constant) Hamiltonian. For a time-dependent nearest-neighbor Hamiltonian, a Lieb--Robinson bound with $v=2\ee h$ is known to hold if $\opnorm{h_{j,j+1}(t)}\le h$ for all $t$~\cite{Chen2021concentration}.
However, naively applying this bound will yield for the circuit a Lieb--Robinson velocity that is larger by a factor of 2 relative to the velocity associated with the original Hamiltonian (reflecting the doubling of the evolution time). Lemma~\ref{lem:LR_trotter} shows that Eq.~\eqref{eq:LR_bound} in fact holds for the circuit with the same $v$.}, $v=2\ee(J+V)$.

To this end, we consider more generally a brickwork circuit in which every gate is of the form $\ee^{-\ii\trot\,\eta}$, where $\eta$ is a Hermitian operator that acts on two neighboring qubits and satisfies $\opnorm{\eta}\le h$. The operators $\eta$ may differ from gate to gate, including for two gates that act on the same pair of qubits in different layers, but the bound $h$ is uniform. We let $\mathcal{L}_k$ denote the layers of the circuit, and let $\mathcal{L}_{\le k}=\mathcal{L}_k\mathcal{L}_{k-1}\cdots\mathcal{L}_1$ denote the product of its first $k$ layers (we set $\mathcal{L}_{\le 0}=\id$).

\begin{lemma}\label{lem:LR_trotter}
    For a brickwork circuit of the above form with the bound $h$,
    let $v=2\ee h$, and let $O_1$ and $O_2$ be operators supported on qubits $j\le j_0$ and $j\ge j_0+r$, respectively, for some $j_0$ and $r\ge0$. Then, for every $k\ge0$, 
    \begin{equation}\label{eq:LR_bound_trotter}
        \opnorm{[\mathcal{L}_{\le k}O_1\mathcal{L}_{\le k}^{\dagger},O_2]}\le 2\opnorm{O_1}\opnorm{O_2}\ee^{vk\trot/2-r}.
    \end{equation}
\end{lemma}
\begin{proof}
    Suppose w.l.o.g.~that $\opnorm{O_1}=\opnorm{O_2}=1$. For $r=0$, Eq.~\eqref{eq:LR_bound_trotter} holds trivially, so we go on to prove it for all $r>0$ by induction on $k$ (we include the case $r=0$ in the lemma because the induction step below uses the bound at distance $r-1$). For $k=0$, the statement again holds trivially, since $[O_1,O_2]=0$. Suppose that it holds up to a certain $k$. We write     
    \begin{align}\label{eq:LR_bound_trotter_induction}
        &[\mathcal{L}_{\le k+1}O_1\mathcal{L}_{\le k+1}^{\dagger},O_2]\nonumber\\
        &\quad=\mathcal{L}_{k+1}[\mathcal{L}_{\le k}O_1\mathcal{L}_{\le k}^{\dagger},\mathcal{L}_{k+1}^{\dagger}O_2\mathcal{L}_{k+1}]\mathcal{L}_{k+1}^{\dagger}.
    \end{align}
    The layer $\mathcal{L}_{k+1}$ contains mutually commuting gates of at most three types: gates that act only on qubits $j<j_0+r$, and therefore commute with $O_2$; gates that act only on qubits $j\ge j_0+r$, and therefore, when applied to $O_2$, yield an operator $O_2'$ with $\opnorm{O_2'}=1$ that is supported on qubits $j\ge j_0+r$; and, in every other layer, a gate $\ee^{-\ii\trot\,\eta}$ that acts on the qubit pair $(j_0+r-1,j_0+r)$. We may thus write $\mathcal{L}_{k+1}^{\dagger}O_2\mathcal{L}_{k+1}=\ee^{\ii\trot\,\eta}O_2'\ee^{-\ii\trot\,\eta}$, where $\eta=0$ if $\mathcal{L}_{k+1}$ does not contain a gate of the latter type.

    We thus need to prove that Eq.~\eqref{eq:LR_bound_trotter} holds for $k+1$ in two cases. In the case where $\mathcal{L}_{k+1}$ does not act on the pair $(j_0+r-1,j_0+r)$, we have
    \[
       \opnorm{[\mathcal{L}_{\le k+1}O_1\mathcal{L}_{\le k+1}^{\dagger},O_2]}\le 2\ee^{vk\trot/2-r},
    \]
    which means that Eq.~\eqref{eq:LR_bound_trotter} holds also for $k+1$, with the bound reduced by $\ee^{v\trot/2}$. If $\mathcal{L}_{k+1}$ does act on this pair, it implies that $\mathcal{L}_{k}$ does not act on it, and by the same logic 
    $\opnorm{[\mathcal{L}_{\le k}O_1\mathcal{L}_{\le k}^{\dagger},O_2']}\le 2\ee^{v(k-1)\trot/2-r}$ (this holds also for $k=0$, since the commutator then vanishes).
    We may then use Eq.~\eqref{eq:small_exp_commutator} to see that $\ee^{\ii\trot\,\eta}O_2'\ee^{-\ii\trot\,\eta}-O_2'$ is supported on qubits $j\ge j_0+r-1$ and bounded by $2h\trot$ in operator norm. Plugging this into Eq.~\eqref{eq:LR_bound_trotter_induction} and using Eq.~\eqref{eq:LR_bound_trotter} for $k$ (note that the distance between the operators is now $r-1$ instead of $r$), we then obtain
    \[
    \begin{split}
        &\opnorm{[\mathcal{L}_{\le k+1}O_1\mathcal{L}_{\le k+1}^{\dagger},O_2]}\nonumber\\
        &\qquad\le 2\left(\ee^{v(k-1)\trot/2-r}+2h\trot\ee^{vk\trot/2-r+1}\right)\nonumber\\
        &\qquad=2\ee^{v(k-1)\trot/2-r}(1+v\trot\ee^{v\trot/2}).
    \end{split}
    \]
    Noting that $1+v\trot\ee^{v\trot/2}\le \ee^{v\trot}$ (which is equivalent to $v\trot/2\le\sinh(v\trot/2)$) concludes the proof.  
\end{proof}

Finally, to derive Eq.~\eqref{eq:lightcone_edge_trunc_LR}, we apply Lemma~\ref{lem:LR_trotter} with $h=J+V$ (which holds for $U_\text{T}^{(\quantReg)}$) and $r=j-m-1$ to Eq.~\eqref{eq:LR_trotter_internal_sum}. We use the fact that $\mathcal{D}_{k,2s}^{(\quantReg)}$ corresponds to conjugation by $2s-k-1$ layers of $U_\text{T}^{(\quantReg)}$, along with $\opnorm{h_{m,m+1}}\le v/(2\ee)$, to write
\begin{equation}\label{eq:LR_trotter_lemma_application}
    \opnorm{[ h_{m,m+1},\mathcal{D}_{k,2s}^{(\quantReg)}(Z_jZ_{j+1})]}\le v\ee^{v(2s-k-1)\trot/2-(j-m)}.
\end{equation}
Recall that, for each $k$, $s$ runs between $\lfloor k/2\rfloor+1$ and $N$, so $\sum_s\ee^{vs\trot}\le \ee^{v(t_m+\trot)}/(v\trot)$, where we used $v\trot\le\ee^{v\trot}-1$. Together with $\tau_k\le (k-1)\trot/2$ and $|\sin(V_j\trot)|\le V\trot$, we may combine Eqs.~\eqref{eq:LR_trotter_mid_sum}, \eqref{eq:LR_trotter_internal_sum} and \eqref{eq:LR_trotter_lemma_application} to obtain
\[
    \opnorm{D_k-D_k^{(\quantReg)}}\le V\trot\ee^{v(t_m-\tau_k)}\sum_{j\in S_k}\ee^{-(j-m)}.
\]
Furthermore, each time $\tau_k$ corresponds to two layers, and summing over their sets $S_k$ is equivalent to summing over all indices $j$ with $j>m+v(t_m-\tau_k)+\ell$, which yields $\ee^{v(t_m-\tau_k)}\sum_j\ee^{-(j-m)}\le \ee^{-\ell}/(1-\ee^{-1})$. 
We thus have, for the sum appearing in Eq.~\eqref{eq:LR_trotter_external_sum},
\[
    \sum_{k=1}^{2N}\opnorm{D_k-D_k^{(\quantReg)}} \le \frac{V m}{(1-\ee^{-1})v}\ee^{-\ell},
\]
where we used $N\trot=t_m=m/v$. This establishes Eq.~\eqref{eq:lightcone_edge_trunc_LR}.

\section{Error bound for the evolution under a truncated impurity Hamiltonian}\label{app:trunc_evolution_error}

In this appendix, we prove the bound in Eq.~\eqref{eq:trunc_error_bound} on the approximation error due to the truncation of the dressed evolution operator; namely, we prove that $\opnorm{\dresgate(t)-\dresgate^{(\quantReg)}(t)}$ is upper-bounded by the time integral of $\opnorm{\Delta\dHimpA(\tau)}$ (App.~\ref{app:trunc_error_proof}). We then show that this bound, together with the device-size reduction method of Sec.~\ref{sec:continuous_time_simulation}, can be generalized straightforwardly to the case where the impurity term is time-dependent (App.~\ref{app:time_dependent_impurity}).

\subsection{Proof of the approximation error bound}\label{app:trunc_error_proof}
We use the notation of Sec.~\ref{subsec:trunc_error_bound}, where the simulation time $t$ is fixed and $\quantReg$ is a subsystem that contains the impurity. As noted there, the truncated dressed evolution operator satisfies
\begin{equation}\label{eq:trunc_dressed_evo_diff_eq}
    \frac{d}{d\tau}\dresgate^{(\quantReg)}(\tau)=-\ii\dresgate^{(\quantReg)}(\tau)\dHimpA(\tau).
\end{equation}
Combining this with Eq.~\eqref{eq:dressed_evo_diff_eq}, we then obtain
\[
\frac{d}{d\tau}\!\left[\dresgate(\tau)\,\dresgate^{(\quantReg)}(\tau)^{\dagger}\right]=-\ii\,\dresgate(\tau)\,\Delta\dHimpA(\tau)\,\dresgate^{(\quantReg)}(\tau)^{\dagger}.
\]
Integrating over $\tau$, using the fact that $\dresgate(\tau)$ and $\dresgate^{(\quantReg)}(\tau)$ are equal to $\id$ at $\tau=0$, we thus find
\[\dresgate(t)=\dresgate^{(\quantReg)}(t)\,-\,\ii\!\int\limits_0^t \!d\tau\,\dresgate(\tau)\,\Delta\dHimpA(\tau)\,\dresgate^{(\quantReg)}(\tau)^{\dagger}\dresgate^{(\quantReg)}(t).\]
Since $\dresgate(\tau)$ and $\dresgate^{(\quantReg)}(\tau)$ are unitary, the norm of the integrand is $\opnorm{\Delta\dHimpA(\tau)}$ for all $0\le\tau\le t$, and it follows from the triangle inequality that
\[
\opnorm{\dresgate(t)-\dresgate^{(\quantReg)}(t)}\le\int\limits_0^t d\tau\,\opnorm{\Delta\dHimpA(\tau)},
\]
which is Eq.~\eqref{eq:trunc_error_bound}.

\subsection{Extension to a time-dependent impurity term}\label{app:time_dependent_impurity}
We now let the impurity term depend on time, so that the Hamiltonian is of the form $H(t)=H_0+\Himp(t)$. We let $U(t_2,t_1)$ denote the evolution operator from the time $t_1$ to the time $t_2$, i.e., the solution of $\partial_{t_2}U(t_2,t_1)=-\ii H(t_2)U(t_2,t_1)$ with $U(t_1,t_1)=\id$, so that the state of the system evolves as $\ket{\psi(t)}=U(t,0)\ket{\psi(0)}$. For a subsystem $\quantReg$ that contains the impurity, we define $U^{(\quantReg)}(t_2,t_1)$ to be the evolution operator that is generated in the same way by the Hamiltonian truncated to $\quantReg$, $H^{(\quantReg)}(t)=H_0^{(\quantReg)}+\Himp(t)$.

Next, as in the main text, we fix the simulation time $t$. For $0\le\tau\le t$, we define the dressed evolution operator over the time interval $[t-\tau,t]$, along with its truncation to $\quantReg$, as
\[
\begin{split}
    \dresgate(\tau)&=U(t,t-\tau)\,e^{\ii H_0\tau},\\
    \dresgate^{(\quantReg)}(\tau)&=U^{(\quantReg)}(t,t-\tau)\,e^{\ii H_0^{(\quantReg)}\tau},
\end{split}
\]
where we suppress their dependence on $t$. Both operators are unitary and are equal to $\id$ at $\tau=0$, and both reduce to the definitions of Sec.~\ref{sec:continuous_time_simulation} if $\Himp$ is time-independent.
Furthermore, using $\partial_{s}U(t,s)=\ii\,U(t,s)H(s)$, we find that $\dresgate(\tau)$ and $\dresgate^{(\quantReg)}(\tau)$ satisfy Eqs.~\eqref{eq:dressed_evo_diff_eq} and~\eqref{eq:trunc_dressed_evo_diff_eq}, respectively, with the dressed impurity terms
\begin{equation}\label{eq:dressed_imp_time_dep_def}
\begin{split}
    \dHimp(\tau)&=e^{-\ii H_0\tau}\Himp(t-\tau)\,e^{\ii H_0\tau},\\
    \dHimpA(\tau)&=e^{-\ii H_0^{(\quantReg)}\tau}\Himp(t-\tau)\,e^{\ii H_0^{(\quantReg)}\tau}.
\end{split}
\end{equation}
The proof of App.~\ref{app:trunc_error_proof} therefore applies without change, and Eq.~\eqref{eq:trunc_error_bound} holds with $\Delta\dHimpA(\tau)=\dHimp(\tau)-\dHimpA(\tau)$, using the modified definitions appearing in Eq.~\eqref{eq:dressed_imp_time_dep_def}.

Consequently, the reduction method of Sec.~\ref{sec:continuous_time_simulation} carries over to a Hamiltonian with a time-dependent impurity term, assuming that $\Himp(\tau)$ is supported on the same $\mathcal{O}(1)$ adjacent modes for all $0\le\tau\le t$. The subsystem $\quantReg_t$ to which the Hamiltonian is truncated, and which the quantum simulator represents, can again be chosen using efficient classical computation as described in Sec.~\ref{subsec:trunc_error_bound}, since here too the dressed impurity terms of Eq.~\eqref{eq:dressed_imp_time_dep_def} are obtained from $\Himp(t-\tau)$ through Gaussian unitary transformations.

\section{Truncated continuous-time evolution for local observables}\label{app:trunc_local_observable}
Here, we derive Algorithm~\ref{alg:local_observable} presented in Sec.~\ref{subsec:reduction_general}, which estimates the expectation value of a local observable $O_X$ by truncating the evolution to the support of the intersection between the backward light cone of $X$ (the subsystem supporting $O_X$) and the forward light cone of $\Himp$. We rely on the notation defined in Sec.~\ref{subsec:reduction_general} throughout.

First, we define the following unitary evolution operators:
\[
    U_0=e^{-\ii H\tau_1},\,U_1=e^{-\ii H^{(B_1)}(\tau_2-\tau_1)},\,U_2=e^{-\ii H^{(B_2)}(t-\tau_2)}.
\]
Recall that the subsystems $B_1=\left[-v\tau_1-\corrLRfor[\epsLRfor],L\right]$ and $B_2=\left[-v\tau_1-\corrLRfor[\epsLRfor],v\tau_2+\corrLRfor[\epsLRfor]\right]$ were defined in Eq.~\eqref{eq:trunc_subsystems}, and that $H^{(B_i)}$ denotes the Hamiltonian truncated to $B_i$. The times $\tau_1$ and $\tau_2$ were defined in Sec.~\ref{subsec:reduction_general}, and we provide their explicit values here:
\[\begin{split}
    \tau_1&=\frac{vt-a-\corrLRfor[\epsLRfor]+\corrLRback[\epsLRback]}{2v},\\ \tau_2&=\frac{vt+b-\corrLRfor[\epsLRfor]+\corrLRback[\epsLRback]}{2v}.
\end{split}\]
Recall also the definition of $B_{X,\tau}=\left[a-v\tau-\corrLRback[\epsLRback],b+v\tau+\corrLRback[\epsLRback]\right]$, such that the backward evolution of $O_X$ for time $\tau$ can be approximated by the evolution under $H^{(B_{X,\tau})}$ up to an error of $\epsLRback$ in operator norm. Here, the left edge of $B_1$ coincides with that of $B_{X,t-\tau_1}$, and the right edge of $B_2$ coincides with that of $B_{X,t-\tau_2}$. Since $B_1$ has only one boundary point (relative to the full system) while $B_{X,t-\tau_1}$ has two, Eq.~\eqref{eq:LR_truncation} implies that the truncation from $[-L,L]$ to $B_1$ will incur only an error of $\epsLRback/2$. The same is true for the truncation from $B_1$ to $B_2$. Thus, we may conclude that
\begin{equation}\label{eq:backward_lightcone_trunc}
    \opnorm{e^{\ii Ht}O_X e^{-\ii Ht}-U_0^{\dagger}U_1^{\dagger}U_2^{\dagger}O_XU_2U_1U_0}\le\epsLRback.
\end{equation}

Next, we apply the truncation that relies on the spread of non-Gaussianity. We have defined $\quantReg_{\tau}=\left[-v\tau-\corrLRfor[\epsLRfor],v\tau+\corrLRfor[\epsLRfor]\right]$ such that, for any $0\le\tau\le t$, the truncation of the dressed evolution operator $\dresgate(\tau)$ to $\quantReg_\tau$ carries an error of at most $\epsLRfor$ in operator norm. Note that the left edge of $B_1$ coincides with that of $\quantReg_{\tau_1}$, and the right edge of $B_2$ coincides with that of $\quantReg_{\tau_2}$. We deduce that $\opnorm{\dresgate(\tau_1)-\dresgate^{(B_1)}(\tau_1)}\le\epsLRfor/2$ and $\opnorm{\dresgate^{(B_1)}(\tau_2)-\dresgate^{(B_2)}(\tau_2)}\le\epsLRfor/2$; as before, the fact that each truncation occurs at a single boundary point (instead of two) entails that the truncation error is halved. 

Recall now the Gaussian unitaries $G_i$ defined in Eq.~\eqref{eq:trunc_gaussian_unitaries}. We observe that $U_1U_0=U_1\dresgate(\tau_1)G_0$ and $U_1\dresgate^{(B_1)}(\tau_1)G_0=\dresgate^{(B_1)}(\tau_2)G_1G_0$, and so 
\[
    \opnorm{U_1U_0-\dresgate^{(B_1)}(\tau_2)G_1G_0}\le\epsLRfor/2.
\] 
Furthermore, we define $\tilde{U}=e^{-\ii H^{(B_2)}t}G_2^{\dagger}G_1G_0$ and observe that $\tilde{U}=U_2\dresgate^{(B_2)}(\tau_2)G_1G_0$, which implies 
\[
    \opnorm{U_2U_1U_0-\tilde{U}}\le\epsLRfor.
\]
We thus obtain
\begin{equation}\label{eq:forward_lightcone_trunc}    \opnorm{U_0^{\dagger}U_1^{\dagger}U_2^{\dagger}O_XU_2U_1U_0-\tilde{U}^{\dagger}O_X\tilde{U}}\le2\epsLRfor.
\end{equation}

Finally, combining Eqs.~\eqref{eq:backward_lightcone_trunc} and \eqref{eq:forward_lightcone_trunc}, we obtain
\[
    \opnorm{e^{\ii Ht}O_X e^{-\ii Ht}-\tilde{U}^{\dagger}O_X\tilde{U}}\le2\epsLRfor+\epsLRback,
\]
and thus
\[
   \left|\bra{\psi(t)}O_X\ket{\psi(t)} - \bra{\psi(0)}\tilde{U}^{\dagger}O_X\tilde{U} \ket{\psi(0)} \right| \le 2\epsLRfor+\epsLRback.
\]
The operator sequence $\tilde{U}=e^{-\ii H^{(B_2)}t}G_2^{\dagger}G_1G_0$, which approximates the evolution, directly gives rise to Algorithm~\ref{alg:local_observable}: the FGS $G_2^{\dagger}G_1G_0\ket{\psi(0)}$ can be simulated efficiently on a classical computer, and so can its reduced state on $B_2$; the simulation then proceeds by classically sampling an FGS from this reduced state, and evolving it with the truncated Hamiltonian on the quantum simulator.

\bibliography{main_refs}

\end{document}